%% file: main.tex
\RequirePackage{rotating}
\PassOptionsToPackage{dvipsnames}{xcolor}
\PassOptionsToPackage{colorlinks=true, linkcolor=blue}{hyperref}
\documentclass[acmsmall,screen,authorversion]{acmart}

\AtBeginDocument{%
  }

\setcopyright{acmlicensed}
\copyrightyear{2018}
\acmYear{2018}
\acmDOI{XXXXXXX.XXXXXXX}

\acmJournal{TOSEM}

\acmISBN{978-1-4503-XXXX-X/18/06}

\usepackage{graphicx}
\usepackage{threeparttable}
\usepackage{pifont}
\usepackage{bbding}
\usepackage{graphicx}
\usepackage{makecell}
\usepackage{amsmath}
\usepackage{lipsum}
\usepackage{balance}
\usepackage{booktabs}
\usepackage{colortbl}
\usepackage{tabularx}
\usepackage{adjustbox}
\usepackage{multicol}
\usepackage{multirow}
\usepackage{longtable}
\usepackage{algorithmic}
\usepackage{algorithm}
\usepackage{subcaption}
\usepackage{tcolorbox}

\tcbset{
 top=1pt,
 left=2pt,
 right=2pt,
 bottom=1pt,
 toprule=1pt,
 titlerule=1pt,
 bottomrule=1pt,
 leftrule=1pt,
 rightrule=1pt}

\usepackage{xcolor}

\newcommand{\rev}[1]{#1} 
\newcommand{\rerev}[1]{#1} 

\usepackage[shortlabels]{enumitem}
\setlist[itemize]{align=parleft,left=1em..2em}
\setlist[enumerate]{align=parleft,left=1em..2.4em}

\begin{document}

\title
[Reinforcement Learning for Software Engineering]
{The State of RL4SE: A Task-Oriented Review of Research on Reinforcement Learning for Software Engineering}

\author{Yujia Fan}
\email{12431253@mail.sustech.edu.cn}
\orcid{0009-0001-8722-3367}
\affiliation{%
  \department{Research Institute of Trustworthy Autonomous Systems, Department of Computer Science and Engineering}
  \institution{Southern University of Science and Technology}
  \city{Shenzhen}
  \country{China}
}

\author{Zhengdong Huang}
\email{12212230@mail.sustech.edu.cn}
\orcid{0009-0001-4093-7784}
\affiliation{%
  \department{Department of Computer Science and Engineering}
  \institution{Southern University of Science and Technology}
  \city{Shenzhen}
  \country{China}
}

\author{Jieming Zheng}
\email{12432728@mail.sustech.edu.cn}
\orcid{0009-0001-9044-8196}
\affiliation{%
  \department{Research Institute of Trustworthy Autonomous Systems, Department of Computer Science and Engineering}
  \institution{Southern University of Science and Technology}
  \city{Shenzhen}
  \country{China}
}

\author{Xiangyu Yan}
\email{yanxy2022@mail.sustech.edu.cn}
\orcid{0009-0006-4039-6056}
\affiliation{%
  \department{Department of Computer Science and Engineering}
  \institution{Southern University of Science and Technology}
  \city{Shenzhen}
  \country{China}
}

\author{Sinan Wang}
\email{wangsn@mail.sustech.edu.cn}
\orcid{0000-0002-8557-4681}
\affiliation{%
  \department{Research Institute of Trustworthy Autonomous Systems}
  \institution{Southern University of Science and Technology}
  \city{Shenzhen}
  \country{China}
}

\author{Jie Zhang}
\email{jie.zhang@kcl.ac.uk}
\orcid{0000-0003-0481-7264}
\affiliation{%
  \department{Department of Informatics}
  \institution{King's College London}
  \city{London}
  \country{United Kingdom}
}

\author{Yepang Liu}
\email{liuyp1@sustech.edu.cn}
\orcid{0000-0001-8147-8126}
\affiliation{%
  \department{Research Institute of Trustworthy Autonomous Systems, Department of Computer Science and Engineering, Guangdong Provincial Research Center of Trusted Intelligent Computing Engineering Technology}
  \institution{Southern University of Science and Technology}
  \city{Shenzhen}
  \country{China}
}
\authornote{Yepang Liu is the corresponding author of the paper.}

\date{March 2026}

\input{content/00-abstract}

\ccsdesc[500]{Software and its engineering}
\ccsdesc[500]{Computing methodologies~Reinforcement learning}


\maketitle

\input{content/01-introduction}

\input{content/02-background}

\input{content/03-methodology}

\input{content/04-overview}

\input{content/05-gui}

\input{content/Functionality}

\input{content/TCP_v2}

\input{content/Robustness}

\input{content/other_task}

\input{content/conclusion}

\begin{acks}
This work was supported in part by the National Natural Science Foundation of China (Grant No. 62372219). The authors would like to thank the TOSEM editors and anonymous reviewers for their constructive comments and suggestions.
\end{acks}

\bibliographystyle{acm}
\bibliography{ref}

\end{document}

%% file: content/00-abstract.tex
\begin{abstract}

Reinforcement Learning (RL) has emerged as a promising paradigm for addressing complex decision-making challenges in software engineering (SE). 
As RL is increasingly applied to SE tasks, existing RL4SE studies exhibit substantial diversity in problem formulations, algorithm usage, and MDP modeling.
In response, this systematic literature review surveys and synthesizes \rev{146} studies published between 2006 and June 2025 on RL for SE, providing a task-oriented perspective on how RL techniques have been applied across SE domains.
We categorize existing work according to core SE tasks and analyze their distribution across the software lifecycle, revealing a strong concentration on quality assurance tasks, particularly GUI exploration and testing, test generation, test case prioritization, and robustness testing.
We further examine how SE problems are formulated as RL tasks, focusing on state, action, and reward design as well as the adoption 
of RL algorithms.
In addition, we identify persistent challenges shared across SE subtasks, such as balancing state–action granularity with combinatorial growth and designing effective rewards, while also highlighting emerging research opportunities.
By organizing existing studies in a task-oriented manner, this survey aims to guide researchers in better aligning RL techniques with practical SE needs and making informed design choices for specific SE tasks.

\end{abstract}

\keywords{Reinforcement Learning, Software Engineering Tasks, Systematic Literature Review, Survey, GUI Testing, Test Case Prioritization}

%% file: content/01-introduction.tex
\section{Introduction}

\subsection{Background}
Reinforcement learning (RL)~\cite{sutton2018reinforcement} is a major area of machine learning that studies how an autonomous agent can make effective decisions in complex and dynamic environments.
The central objective of RL is to learn the rules, or \textit{policy}, of taking a particular action in a specific state, thereby maximizing cumulative reward over a sequence of actions during the state space exploration.
This fundamental problem formulation, also known as the Markov decision process~(MDP), enables the RL agent to improve its behavior through interaction and feedback from the environment without the need for explicit instructions or labels from human experts.

Traditional RL algorithms typically operate on discrete or low-dimensional state spaces, as seen in classical \textit{tabular algorithms} such as Q-learning~\cite{watkins1989learning} and SARSA~\cite{rummery1994line}, whose performance is often limited by the scale of the problem~\cite{fan2023comprehensive}.
A major breakthrough in RL is the advent of deep reinforcement learning (DRL)~\cite{mnih2015human} that leverages deep neural networks (DNNs) to approximate the state-action policy.
This allows RL algorithms to model high-dimensional, continuous, or exponentially growing state spaces, greatly enhancing their representational and learning capabilities.
Therefore, RL has become well-suited for tasks requiring autonomous strategy discovery in complex and dynamic environments, with successful applications in domains such as robotic control~\cite{lillicrap2015continuous}, game playing~\cite{silver2016mastering}, and autonomous driving~\cite{kendall2019learning}.

Software engineering (SE)~\cite{sommerville2011software} focuses on systematic design, development, testing, and maintenance of complex and large-scale software systems.
These processes often involve interactions among multiple stakeholders, evolving requirements, and inherent uncertainties in software behavior and execution environments.
This combination of complexity and dynamism makes RL suitable for many challenging SE tasks, which require sequential decision-making under uncertainty and continuous change.
As a result, numerous research efforts have emerged in \textit{reinforcement learning for software engineering} (RL4SE) over the past years.
These research works address long-standing SE challenges across the entire software lifecycle, including requirements engineering~\cite{sultanov2013application, ferretti2016automatic}, coding~\cite{wang2020reinforcement, wan2018improving, yao2019coacor}, testing~\cite{romdhana2022deep, zheng2019wuji, spieker2017reinforcement, yamagata2020falsification}, debugging~\cite{chakraborty2024rlocator, durmaz2022intelligent}, and so on.

\subsection{Motivation}
As RL techniques are increasingly applied across the software development lifecycle, RL4SE research has become fragmented, with studies varying widely in problem formulation, algorithmic design, evaluation metrics, and beyond.
The task-specific nature of these applications further introduces distinct challenges and research opportunities for each SE task under consideration.
Therefore, a \textit{task-oriented} systematic literature review (SLR)~\cite{kitchenham2009systematic} is necessary to consolidate this rapidly expanding yet methodologically diverse body of work, and provide a structured foundation for future RL4SE research.
In fact, through our reviewing process, we observed that existing SLRs on RL4SE often examine SE tasks in isolation or treat them within an undifferentiated, all-in-one framework.
Consequently, they fail to compare the unique challenges, design choices, and experimental constraints that arise across different SE tasks, and do not reveal how these differences shape the applicability and effectiveness of different RL techniques.
A comprehensive, task-oriented perspective is thus essential for revealing patterns within individual SE tasks, identifying methodological gaps in current research, and guiding the development of RL-based approaches that are appropriately tailored to specific SE contexts.

\subsection{Existing SLRs}
Abo-eleneen et al.~\cite{abo2023role} have investigated 40 research papers to determine the role and extent of applying RL in \textit{software testing}. 
Their categorization results highlight that RL techniques are mainly concentrated in two testing tasks: \textit{GUI testing} and \textit{test data generation}, with Q-learning identified as the most commonly used algorithm. 
While their work provides a valuable baseline for understanding RL in software testing, it is limited to a single SE task.
Moreover, their systematic mapping study lacks a structured examination of how RL techniques are actually realized, particularly with respect to MDP modeling~(i.e., state, action, and reward).

In 2024, Nayab et al.~\cite{nayab2024testing} analyze 79 research papers that focus on the intersection between RL and software testing (i.e., testing RL systems and employing RL for testing).
Notably, they highlight that research on testing RL systems remains insufficient, identifying it as a major open challenge.
They also provide a detailed classification and quantitative analysis of studies applying RL for testing, with attention to testing methods and respective testing activities.

A more recent and comprehensive survey by Wang et al.~\cite{wang2025survey} significantly expands the scope to RL4SE, examining 115 peer-reviewed papers.
Their work provides a systematic classification of RL applications across various SE tasks, along with a categorization of the employed RL algorithms.
Although they are the first to systematically examine the design of MDP components, the outcome of their survey remains to be an all-in-one framework, aggregating various SE tasks collectively into a unified process, rather than offering task-specific, in-depth examinations of core RL modeling strategies.
Our preliminary review indicates that RL is instantiated quite differently across SE tasks, with substantial variation in state representation, action design, and reward formulation.
Thus, while Wang et al.'s work provides a comprehensive high-level overview, an important gap remains: researchers still lack task-specific guidance on how to effectively formulate and adapt RL models for particular SE challenges.
To address this gap, we will provide a deeper analysis from a task-oriented perspective.
\rev{We focus on RL4SE modeling methodology and provide a task-specific synthesis of the state, action, reward, and algorithmic designs reported for major SE tasks.}

\subsection{Methodology}

To investigate the current state of RL4SE, we adopted a rigorous SLR methodology following the guidelines laid out by Kitchenham et al. in their seminal work on SLRs in SE~\cite{kitchenham2009systematic}.
First, we defined a review protocol with explicit research questions, inclusion and exclusion criteria, and search strategies.
Next, we performed a comprehensive search of popular digital libraries, using carefully selected search keywords related to RL and SE, to identify all relevant primary studies.
To further improve coverage, we applied backward and forward snowballing on the initially retrieved studies to collect additional relevant papers.
We then screened and selected studies in two independent phases, applying our inclusion and exclusion criteria consistently and resolving disagreements through discussion.
For each selected study, we extracted data based on our predefined review protocol, ensuring minimum bias among the reviewing authors.
We synthesized this information qualitatively to highlight methodological trends, recurring challenges, and open research gaps.
Finally, we critically analyzed the quality of the evidence and reflected on the practical implications of applying RL in SE.

Overall, our SLR concerns the following RQs related to the status quo of RL4SE:
\begin{itemize}
\item \textbf{RQ1 (SE Tasks and Distribution)}: Which SE tasks have been addressed using RL techniques? How are the existing studies distributed?
\item \textbf{RQ2 (Algorithm Uses and Evolution)}: Which RL algorithms have been applied to tackle the challenges posed by different SE tasks, and how has the research evolved?
\item \textbf{RQ3 (Task-Oriented RL Formulation)}: How do RL frameworks (i.e., MDP modeling and algorithmic design choices) differ across different SE tasks?
\item \textbf{RQ4 (Task-Specific Challenges and Opportunities)}: How does the nature and uniqueness of different SE tasks bring challenges and opportunities into RL4SE research?
\end{itemize}
RQ1 and RQ2 aim to provide an overarching view of the RL4SE landscape, whereas RQ3 and RQ4 focus on task-specific analyses and will be answered separately for each major SE task identified through our review process.
Specifically, for each SE task, our review protocol examines two complementary dimensions: a systematic mapping study of MDP modeling and algorithmic design choices~(RQ3), and an in-depth qualitative synthesis of task-specific challenges and opportunities~(RQ4).
As part of our main survey focus, we define the following sub-RQs concerning the RL formulation~(i.e., RQ3) for each individual SE task:
\begin{itemize}
\item \textbf{RQ3.1}: How is the RL framework adapted to the usage scenario of the concerned SE task?
\item \textbf{RQ3.2}: Which RL algorithms can be employed for the task?
\item \textbf{RQ3.3}: What design alternatives exist for the key MDP components (state, action, reward, etc.) within the task’s formulation?
\end{itemize}

\subsection{Contributions}
Our main contributions are summarized as follows:

\begin{itemize}
    \item We conduct a highly comprehensive SLR by systematically collecting and analyzing \rev{146} papers that apply RL for various SE tasks.

    \item We provide a quantitative analysis of recent trends, including the statistical distribution of RL algorithm usage and the application landscape across our task-centric SE categories, offering a clear map of current research focus.

    \item We provide an in-depth technical summary of the core RL modeling elements for the most prevalent tasks. 
    Specifically, we summarize the general workflow; delineate the definition of state and action; and analyze the reward function design strategies, which are all crucial for successful RL deployment.

    \item We identify current research limitations and open challenges, and outline promising future research directions for advancing the integration of RL into SE.

\end{itemize}

\subsection{Organization}
The remainder of this article is organized as follows:
~\S\ref{sec:background} provides background knowledge on key RL concepts and terminology, as well as an overview of the software development lifecycle.
~\S\ref{sec:method} outlines the methodology employed for this Systematic Literature Review (SLR), detailing the literature search strategy, paper selection criteria, and data extraction process.
~\S\ref{sec:overview} provides an overview of the collected literature, presenting a quantitative analysis of the \rev{146} papers in terms of both RL algorithm usage and the classification of studies by SE tasks.
~\S\ref{sec:GUI}-\ref{sec:robustness} provides a detailed technical analysis of the major SE tasks (e.g., GUI exploration, test generation, test case prioritization, and robustness testing) where RL is predominantly applied. 
For each specific task, the section is structured to: 1) summarize the general workflow of employing RL; 2) analyze the usage of different RL algorithms; 3) detail the MDP formulation, focusing on the definition of the state and action space and the design of the reward function; and 4) discuss the challenges and opportunities specific to that sub-area.
~\S\ref{sec:other} briefly reviews the remaining SE tasks that are supported by only a small number of studies (no more than ten papers per task), following the same analytical dimensions, including RL algorithm usage and MDP formulation.
Finally, \S\ref{sec:conclusion} concludes this article.

%% file: content/02-background.tex
\section{Preliminaries}
\label{sec:background}

\subsection{Reinforcement Learning}
\label{ssec:bg_rl}

\subsubsection{General Introduction}

Reinforcement learning (RL) is a machine learning approach that focuses on sequential decision-making through interactions between an autonomous agent and its environment~\cite{sutton2018reinforcement}.
Unlike supervised learning, which relies on labeled examples, RL agents must learn through trial and error, receiving evaluative feedback in the form of rewards.
The goal of RL is to learn a \textbf{policy} that maximizes the cumulative reward.

\begin{figure}[!h]
    \centering
    \includegraphics[width=0.25\linewidth]{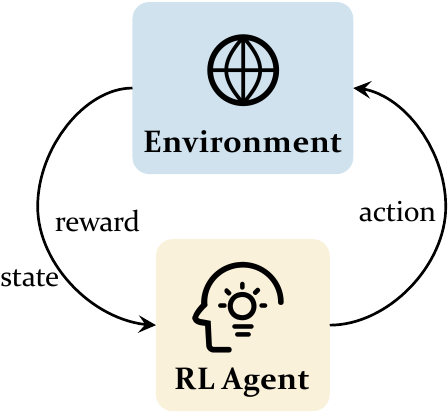}
    \caption{Interaction between the \textbf{RL agent} and the \textbf{Environment}}
    \label{fig:rl}
\end{figure}

RL has been applied across a wide range of domains, including robotics control~\cite{kober2013reinforcement}, autonomous driving~\cite{kiran2021deep}, and resource management~\cite{mao2016resource}, as well as various software engineering tasks.
Despite their diversity, these tasks involve sequential decision-making with long-term dependencies, a setting in which RL naturally applies.

A key challenge in RL is maintaining the trade-off between \textit{exploration} (i.e., trying out new actions to discover their rewards) and \textit{exploitation} (i.e., leveraging known information to maximize rewards).
Additionally, delayed rewards and high-dimensional decision spaces make RL both powerful and difficult to solve efficiently.

\subsubsection{Markov Decision Process}

RL problems are commonly formalized as a Markov Decision Process (MDP)~\cite{bellman1957markovian}. 
An MDP provides a principled framework for modeling sequential decision-making, describing the interaction between an agent and its environment in terms of states, actions, and rewards.
Formally, an MDP is defined by a tuple $\left(\mathcal{S}, \mathcal{A}, \mathcal{P}, \mathcal{R}, \gamma \right)$ \cite{sutton2018reinforcement}: 

\begin{itemize}
    \item \textbf{State space} \( \mathcal{S} \): the set of all possible states of the environment.
    \item \textbf{Action space} \( \mathcal{A} \): the set of all actions available to the agent.
    \item \textbf{Transition probability} \( \mathcal{P}(s^{\prime}|s, a) \): the probability of the environment transitioning from state \( s \) to state \( s' \) after action \( a \).
    \item \textbf{Reward function} \( \mathcal{R}(s, a, s^{\prime}) \): the immediate reward received after taking action \( a \) in state \( s \).
    \item \textbf{Discount factor} \( \gamma \): a factor that balances immediate and future rewards (\( 0 \leq \gamma \leq 1 \)).
\end{itemize}

Based on this MDP formulation, the agent's behavior can be described by a \textbf{policy} $\pi(a|s) $, which maps each state to a probability distribution over available actions.
The objective of the agent is to learn an optimal policy that maximizes the expected cumulative reward (i.e., \textbf{expected return}), typically expressed as the discounted return:
\begin{align}
    G_t=R_t+\gamma R_{t+1}+\gamma ^2R_{t+2}+\cdots =\sum_{k=0}^{\infty}{\gamma ^kR_{t+k}}.
\end{align}
By optimizing its policy, the agent aims to achieve the best long-term reward through continuous interactions within the environment.

\subsubsection{Categories of RL Algorithms}

\rev{At a high level, the methods covered in this survey can be organized into value-based, policy-based/actor--critic, model-based/planning, and bandit-based families.}

\ding{172} \textbf{Value-based methods} estimate the expected return of each state or action and derive the policy based on these value estimates. 
By learning action or state-action values, agents can make decisions that maximize long-term rewards.

One of the most popular value-based algorithms is \textbf{Q-learning}~\cite{watkins1989learning}, which aims to learn the optimal \textbf{action-value function} $Q(s, a)$. 
Q-learning is an \textit{off-policy} algorithm, meaning that it learns $Q(s, a)$ independently of the behavior policy used during training.
The Q-values are updated iteratively based on sampled transitions:
\begin{align}
Q(s, a) \leftarrow Q(s, a) + \alpha \left( r + \gamma\,{\color{OliveGreen}\max_{a'} Q(s', a')} - Q(s, a) \right),
\end{align}
where $\alpha$ is the learning rate and $\gamma$ is the discount factor. 
As the Q-function improves through repeated updates, the learned values are used to guide action selection, typically through strategies such as the $\epsilon$-greedy policy.

\begin{figure}[t]
    \centering
    \includegraphics[width=0.75\linewidth]{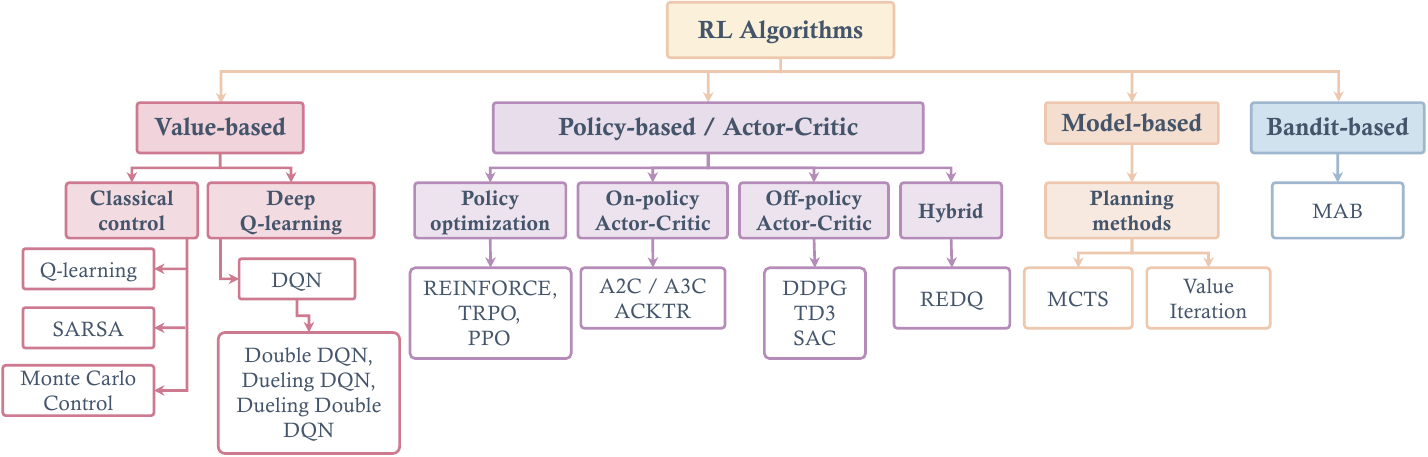}
    \caption{\rev{A non-exhaustive taxonomy of major RL algorithm families and representative methods}}
    \label{fig:rl_alg}
\end{figure}

\rev{Figure~\ref{fig:rl_alg} provides a background-level overview of major RL algorithm families and representative methods rather than an exhaustive inventory of every study-specific method. Specialized variants and auxiliary optimization techniques are therefore documented in the corresponding application discussions and tables instead of being promoted to separate categories in this taxonomy.}

\textbf{SARSA}~\cite{rummery1994line} differs from Q-learning in that it is an \textit{on-policy} algorithm.
Instead of updating toward the best possible next action, SARSA updates the value based on the \textit{actual} action selected by the current behavior policy.
Its update rule is:
\begin{align}
Q(s, a) \leftarrow Q(s, a) + \alpha \left( r + \gamma\,{\color{OliveGreen}{Q(s', a')}} - Q(s, a) \right).
\end{align}
\noindent Compared with Q-learning, SARSA often produces more conservative behavior, as it evaluates the consequences of the policy actually being executed.

Traditional Q-learning and SARSA rely on a Q-table, which becomes infeasible in \textit{high-dimensional} or \textit{continuous} state spaces. 
\textbf{Deep Q-Networks (DQN)}~\cite{mnih2015human} address this limitation by using deep neural networks to approximate the action-value function, enabling value-based methods to operate in complex environments.
To improve stability and performance, several extensions have been proposed.
\textbf{Double DQN (DDQN)}~\cite{van2016deep} mitigates Q-value overestimation by decoupling action selection and evaluation, and has become the default choice in many practical applications.
\textbf{Dueling DQN}~\cite{wang2016dueling} decomposes the Q-function into separate estimators for the state value and action advantages, allowing more efficient generalization across actions.

\ding{173} \textbf{Policy-based methods} directly parameterize the \textbf{policy} $\pi_\theta(a|s)$ and optimize it with respect to expected cumulative reward, without explicitly estimating value functions.
These methods are particularly useful in environments with high-dimensional or continuous action spaces, where value-based approaches may struggle.

\textbf{Policy Gradient (PG)}~\cite{sutton1999policy} is a foundational policy-based algorithm that adjusts the policy parameters $\theta$ in the direction of the gradient of expected return $J$:
\begin{align}
\nabla_\theta J(\theta) = \mathbb{E}{\pi\theta}\Big[ \nabla_\theta \log \pi_\theta(a|s) , G_t \Big],
\end{align}
where $\nabla_\theta \log \pi_\theta(a|s)$
is the gradient of the policy with respect to its parameters and $G_t$ is the cumulative return from time $t$. 
This gradient indicates the direction in which the policy parameters should be updated via gradient ascent to increase the expected return.

While PG directly optimizes the policy, it often suffers from unstable updates and low sample efficiency.
To address these issues, \textbf{Proximal Policy Optimization (PPO)}~\cite{schulman2017proximal} introduces a surrogate objective with a clipping mechanism that constrains policy updates, improving both stability and performance.
This makes PPO especially effective in complex, high-dimensional environments.
In practice, although PPO is fundamentally a policy-based optimization method, it is commonly implemented within an \textit{actor-critic} framework, where a value function is introduced to estimate advantages and stabilize policy updates~\cite{schulman2017proximal}.

\textbf{Actor-critic (AC) methods} combine the strengths of value-based and policy-based approaches by maintaining both a policy function (actor) and a value function (critic).
AC methods have evolved into several well-known variants, each with specific features. 
\textbf{Advantage Actor-Critic (A2C)} is a synchronous algorithm that uses the advantage function to reduce variance in policy gradient estimates, providing more stable updates. 
Its asynchronous variant, \textbf{A3C}, runs multiple parallel actors in independent copies of the environment and updates a shared global policy asynchronously, which improves exploration efficiency and training speed.

\textbf{Soft Actor-Critic (SAC)} is an off-policy algorithm tailored for continuous action spaces.
Unlike A2C and A3C, SAC’s critic estimates action values $Q(s,a)$ instead of state values $V(s)$, and the update incorporates an entropy term to encourage exploration and enhance training stability. 
Similarly, \textbf{Deep Deterministic Policy Gradient (DDPG)} uses a Q-network to approximate $Q(s,a)$, but its policy is deterministic and it does not include an entropy term. 
DDPG is an off-policy algorithm that leverages experience replay and target networks to improve sample efficiency and stabilize training, making it particularly suitable for continuous action spaces.

\rev{Model-based planning methods use an explicit transition model, or a simulator serving that role, to evaluate future trajectories. The surveyed studies in this category employ Value Iteration and Monte Carlo Tree Search (MCTS). 
By contrast, Monte Carlo Control (MCC) estimates action values from sampled returns without requiring an environment model and is therefore coded as value-based rather than model-based.}

In addition to the standard RL paradigms, some studies focus on \textbf{Multi-Armed Bandit (MAB)} problems, which can be seen as a stateless variant of RL.
In MAB, the agent repeatedly selects actions to maximize immediate rewards without considering state transitions or long-term consequences.
Despite their simplicity, MAB problems share the core challenge of RL: balancing exploration and exploitation.
They serve as a useful framework for analyzing decision-making under uncertainty in tasks where sequential state dynamics are not present.

\subsection{Software Engineering Tasks}

Since the 1960s, software engineering (SE) has evolved as a discipline dedicated to establishing principles and best practices for building software systems~\cite{boehm2006view}.
Early responses to rising project complexity led to structured software methodologies~\cite{royce1987managing}, which emphasized formalized requirements, systematic design, and proactive defect prevention.
With growing computational power and the rapid expansion of internet technologies, SE has progressively shifted toward scalability, maintainability, and end-to-end automation.
Modern software systems are expected to operate reliably under large-scale workloads, rapidly adapt to evolving requirements, and support continuous evolution without degrading usability or performance~\cite{abrahamsson2017agile,matharu2015empirical,ebert2016devops}.

The increasing complexity of large-scale and distributed systems has further accelerated the push toward automating the entire \textit{software development lifecycle} (SDLC)~\cite{ruparelia2010software}, including requirements engineering, system design, development (i.e., coding and debugging), quality assurance, and continuous maintenance.
This stage-based categorization of SE tasks provides a structured perspective for organizing and comparing existing RL4SE studies.
More importantly, it facilitates the identification of common problem formulation patterns across different tasks and helps reveal practical challenges that may arise when applying RL-based techniques in real-world SE settings.

%% file: content/03-methodology.tex
\section{Systematic Literature Review Methodology}
\label{sec:method}

\subsection{Paper Collection Process}
\label{ssec:paper-collection}

\subsubsection{\rev{Overview}}
\label{sssec:collection-overview}

This survey aims to cover published or well-known research work that leverages \textit{reinforcement learning} (RL) algorithms to address long-standing or emerging \textit{software engineering} (SE) challenges (RL4SE).
To achieve this objective, we searched for RL-related papers in reputable conferences or journals in the fields of \textit{Software Engineering}, \textit{Systems}, and \textit{Programming Languages}, as well as the International World Wide Web Conference (WWW), which is an impactful cross-disciplinary conference.
\rev{This venue-based Query formed Stage~I of our paper collection process. In Stage~II, we used the papers included in Stage~I as seeds for bidirectional snowballing. We then consolidated the SE tasks addressed by the papers collected in these two stages through author tagging (\S\ref{sssec:tagging}). In Stage~III, we combined the RL keyword family used in Stage~I with this SE-task vocabulary to search the main conference tracks of five AI/ML venues. All three stages covered studies published from January 2006 through 30 June 2025 and applied the inclusion and exclusion criteria described below.}

\begin{figure}[t]
    \centering
    \includegraphics[width=\linewidth]{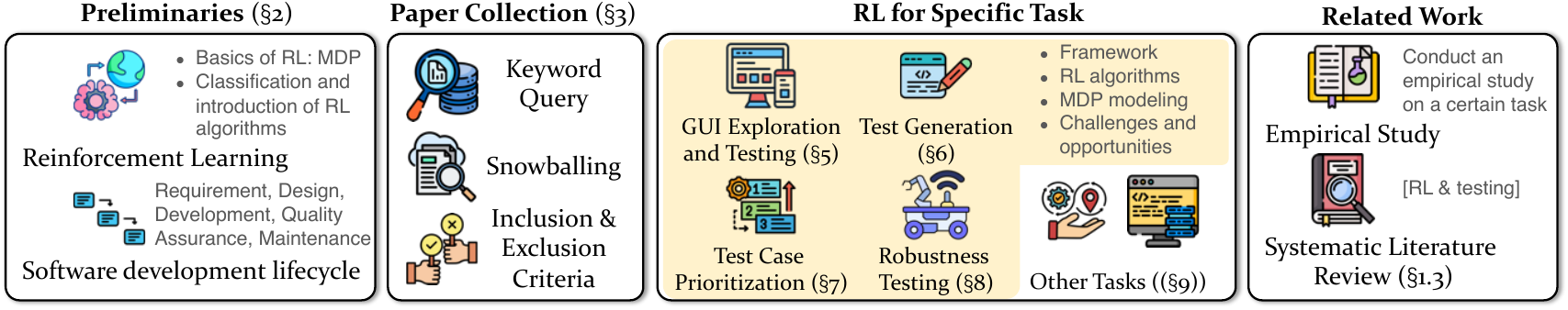}
    \caption{Overview of our SLR process}
    \label{fig:survey_overview}
\end{figure}

\begin{figure*}[t]
    \centering
    \includegraphics[width=0.98\textwidth]{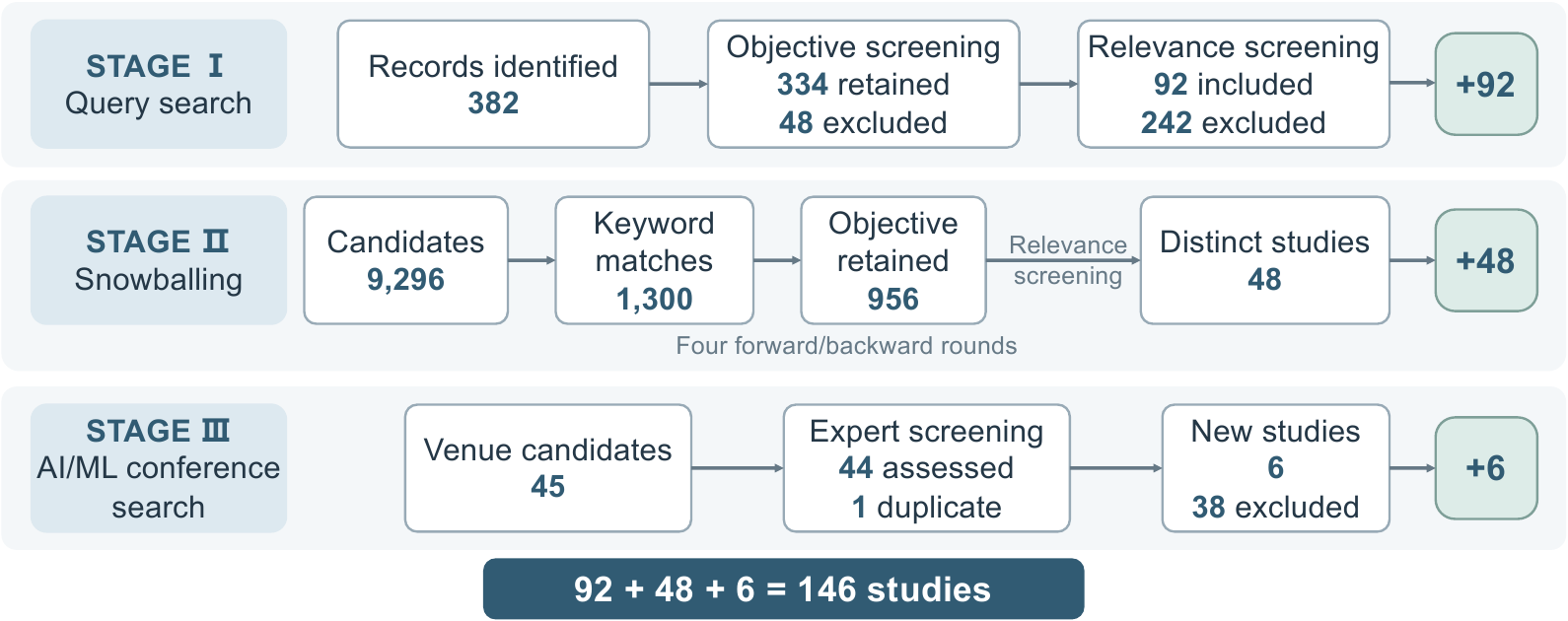}
    \caption{\rev{PRISMA-style flow of study identification and selection across the three paper-collection stages.}}
    \label{fig:prisma-flow}
\end{figure*}

\rev{Fig.~\ref{fig:survey_overview} presents the overall SLR process, while Fig.~\ref{fig:prisma-flow} reports the paper-identification and selection results. The three stages produced 146 unique studies: 92 from the venue-based Query, 48 from Snowballing, and six from the supplementary AI/ML-venue search.}

\subsubsection{\rev{Stage~I: Venue-Based Query}}
\label{sssec:stage1-query}

The complete list of selected venues, along with their H5-index and CORE ranking information\footnote{\url{https://www.core.edu.au/home}}, is presented in Table~\ref{tab:venues}.
We can see from the table that the majority of our selected venues are the top ones, with a rank of A* or A.

It is worth explaining that we did not search for papers in AI venues because of two reasons:
(1) such papers are much fewer (researchers tend to publish RL4SE papers in venues more related to SE);
(2) identifying proper search keywords is much harder due to the prevalence of RL-related terms and non-standard usage of SE-related terms in AI papers.
Nonetheless, to ensure the comprehensiveness of our survey, we applied snowballing (\S\ref{sssec:searching-snowballing}) to collect papers missed in the keyword-based search process.
\rev{To address the remaining risk of omitting relevant AI/ML studies, we also conducted the supplementary search described in Stage~III.}

\begin{table}[t]
    \centering
    \caption{Selected research venues for initial paper collection}
    \label{tab:venues}
    \resizebox{\textwidth}{!}{\input{table/venues-single.tex}}
\end{table}

\label{sssec:keywords}

Since this survey is interested in all SE tasks and the selected venues naturally relate to SE topics, we did not identify SE keywords (or tasks) for paper identification.
\rev{Instead, we collected SE tasks afterwards through an author tagging process (\S\ref{sssec:tagging}).}

\rev{For paper identification, we employed an RL keyword family. It includes the general terms ``\textit{RL}'' and ``\textit{reinforcement learning}'', together with the names and abbreviations of the RL algorithms in the taxonomy presented in the background section, such as Q-learning, DQN, policy gradient, actor--critic, PPO, and MCTS. The complete term-level dictionary used to document and validate the search is provided in the replication package. Because ``RL'' and algorithm abbreviations can be ambiguous, matching records were manually checked rather than accepted solely on the basis of a string match.}

\label{sssec:inclusion-exclusion}

The keyword-based search process will inevitably retrieve insignificant or irrelevant papers.
\rev{We first applied the objective inclusion and exclusion criteria concerning the publication period, language, page length, publication type, and duplicate or extended-version status.}
To ensure significance, we only included research papers written in English with \rev{at least six pages and published between January 2006 and 30 June 2025.}
To ensure the clarity and uniqueness of the resulting paper collection, we further applied the following exclusion criteria:
\begin{itemize}
    \item[\ding{55}] \rev{In Stage~I, papers from parallel tracks and co-located workshops were excluded even when they met the general page-length threshold.}
    \item[\ding{55}] Book chapters, keynote records, and master/doctoral theses will also be discarded.
    \item[\ding{55}] For a conference paper that has a journal extension, we only retain the latter version.
\end{itemize}

\rev{After applying these objective criteria, we applied the subjective relevance criterion by evaluating whether each remaining paper focused on RL4SE.}
To ensure relevance, the included papers are required to focus on RL4SE topics, where RL serves as the \textit{primary} mechanism for solving a software engineering task, rather than as an auxiliary technique for guiding search or optimization, or as a method for training machine learning models.
Accordingly, we excluded studies that aim to improve the performance of RL algorithm via using SE techniques/skills (SE4RL), typically through search-based testing~\cite{zolfagharian2023search}, mutation testing~\cite{tambon2023mutation}, empirical study~\cite{yahmed2023deploying,morovati2024common}, etc.

It is worth mentioning that we obtained four empirical study papers~\cite{fan2023comprehensive, rodriguez2023reinforcement, ma2021testing, giamattei2025reinforcement} after the systematic paper collection process.
We \textit{excluded} them from our final paper collection because they do not propose new RL-based techniques.
However, since they also involve a systematic process of analyzing RL applications in SE tasks, they provide valuable insights into our goal (i.e., SLR).
Therefore, we review and discuss these empirical studies in a dedicated subsection titled \textit{Existing Empirical Studies} within the corresponding sections of each SE task.

\rev{We used DBLP\footnote{\url{https://dblp.uni-trier.de/}} to identify publications from the 33 venues in Table~\ref{tab:venues} and manually inspected the corresponding venue pages using the RL keyword family described above. For candidate records, we followed the available publication links and manually collected and reviewed the titles and abstracts, consulting the full text where needed. Stage~I included journal articles and main-track conference papers that satisfied the inclusion and exclusion criteria. After verifying the venue, date, track, and metadata scope, we obtained 382 records. Applying the objective inclusion and exclusion criteria removed 48 records, leaving 334 papers for relevance evaluation. Of these, 242 were excluded as irrelevant and \textbf{92} were included.}

\subsubsection{\rev{Stage~II: Bidirectional Snowballing}}
\label{sssec:searching-snowballing}

\rev{To achieve high coverage of RL4SE papers, we used all 92 papers included in Stage~I as seeds for bidirectional snowballing. For backward snowballing, we examined each seed's reference list; for forward snowballing, we used Google Scholar\footnote{\url{https://scholar.google.com/}} to identify papers that cited it. 
We retained the seed-to-candidate discovery paths and deduplicated candidates without discarding multiple paths to the same paper. }
\rev{We first screened candidate papers using the same RL keyword family as Stage~I. 
Candidates whose titles or keywords contained at least one term were then assessed against the remaining inclusion and exclusion criteria.}

\rev{Unlike Stage~I, Stage~II was not restricted to the venues in Table~\ref{tab:venues}. A peer-reviewed workshop paper could be included when it was a substantive research paper of at least six pages and satisfied the remaining inclusion and exclusion criteria. Each newly included paper was used as a seed in the next round, and the process continued until a complete round yielded no new inclusion.}

\rev{As shown in Fig.~\ref{fig:prisma-flow}, Stage~II contributed \textbf{48} distinct papers in total.}

\subsubsection{\rev{Stage~III: Supplementary Search of AI/ML Venues}}
\label{sssec:stage3-search}

\rev{To address possible omissions resulting from the initial venue selection, we searched the main conference tracks of NeurIPS, ICLR, AAAI, IJCAI, and ICML over the same publication period. This search combined the RL keyword family used in Stage~I with the SE-task vocabulary consolidated from the papers collected in this review. After removing records already represented in the Query and Snowballing branches, the search returned 44 new candidates.}

\rev{Two experts independently assessed the 44 candidates. They agreed on 40 decisions, including six inclusions and 34 exclusions. The other four candidates received one Include and one Exclude judgment and were assessed by a third expert, who excluded all four. Stage~III therefore added \textbf{6} papers: five on Program Synthesis and one on Program Verification.}

\rev{The complete search and study-selection records are available in our replication package at \url{https://doi.org/10.5281/zenodo.22995120}.}

\subsection{Paper Review Protocol}
\label{ssec:paper-reviewing}

Due to the large number of papers and the diversity of SE tasks, it would be difficult to categorize all papers into a uniform framework.
Therefore, we developed a two-stage data extraction process for the collected papers. 
Five authors participated in the review process: two are PhD-level researchers with approximately five years of experience in software engineering research, and three are master's-level students with around two years of software engineering studies.

\subsubsection{Identification of Tasks \& Algorithms}
\label{sssec:tagging}

Two authors were responsible for identifying the specific SE task that a paper focuses on.
They carefully read the technical sections to minimize misclassification.
\rev{For each paper, they examined how RL was used to address an SE problem and identified the SE activity directly controlled or optimized by RL, such as changing, generating, selecting, prioritizing, testing, verifying, or repairing a software artifact. This activity determined the paper's primary task.}
For example, although the paper~\cite{zhang2023automatically} targets bug report reproduction, it employs RL primarily for GUI exploration.
Therefore, we categorized this work under the latter task.
The two authors independently classified each paper with its SE task.
\rev{The initial classification used open-ended task descriptions rather than a predefined categorical codebook. After this classification, the two authors discussed the labels and consolidated names that described the same activity, such as ``GUI Testing'' and ``GUI Exploration.''}
Finally, a third author was invited to resolve any remaining conflicts until a consensus was reached.
\rev{Each resulting task was then mapped to the software lifecycle phase in which it primarily operates.}

The identification of applied RL algorithms was conducted by a single author, as their classification follows a clear and well-defined taxonomy (see Fig.~\ref{fig:rl_alg}) and can be easily located through keyword-based search.
The author examined each paper and determined the RL algorithms employed, with particular attention to whether multiple RL algorithms were involved.
Any uncertainties encountered during this process were resolved through discussions with the other authors.

This stage effectively addresses RQ1 and RQ2, which focus on the characteristics of SE tasks and RL algorithms considered in current RL4SE research.

\subsubsection{Task-based Data Extraction}

Given the tasks identified in the previous stage, we assigned each major task to a designated reviewing author for further in-depth, task-based analysis.
For each paper, the reviewing author applied a standardized data extraction schema to capture its RL problem formulation.
Specifically, they extracted how researchers defined the environment (real software system, simulator, etc.) and the assumed decision structure (e.g., episodic or continuous).
Then they extracted the state, action, and reward function design adopted for each task.

Based on the extracted modeling elements, we proceeded to construct task-based RL frameworks.
\rev{For each major task, the reviewing author compared the environment, state, action, reward, and interaction process extracted from all papers assigned to that task. The components shared across these formulations were used to construct an initial framework that represented their common workflow. When an important modeling element or interaction pattern in a paper could not be represented by the initial framework, the corresponding component was added or adjusted. Design alternatives that could not be meaningfully unified were retained in the state, action, and reward classifications and discussed separately rather than being forced into a single structure. The author team collectively checked the resulting framework against all included papers for the corresponding task.}

The task-based reviewing process was used to address RQ3.
During this stage, the reviewing authors engaged in discussions with each other whenever they identified notable trends, common challenges, or limitations reported in the reviewed papers.
These discussions and observations enabled a deeper understanding of how RL is applied across different SE tasks and facilitated the identification of potential research gaps from a task-oriented perspective, thereby supporting the analysis for RQ4.

%% file: table/venues-single.tex

\begin{threeparttable}

\begin{tabular}{@{}cclcccc@{}}
\toprule
\textbf{No.} & \textbf{Acronym} & \multicolumn{1}{c}{\textbf{Venue's Full Name}}                                          & \textbf{Type}\tnote{1} & \textbf{H5}\tnote{2} & \textbf{CORE} & \textbf{CCF} \\ \midrule
1            & WWW              & International World Wide Web Conference                                         & C             & 120         & A*            & A            \\
2            & ICSE             & International Conference on Software Engineering                                & C             & 98          & A*            & A            \\
3            & POPL             & Symposium on Principles of Programming Languages                                & C             & 65          & A*            & A            \\
4            & FSE              & International Conference on the Foundations of Software Engineering             & C             & 69          & A*            & A            \\
5            & ASE              & International Conference on Automated Software Engineering                      & C             & 57          & A*            & A            \\
6           & OSDI             & Symposium on Operating Systems Design and Implementations                       & C             & 68          & A*            & A            \\
7           & PLDI             & Conference on Programming Language Design and Implementation                    & C             & 51          & A*            & A            \\
8           & SOSP             & Symposium on Operating Systems Principles                                       & C             & 43          & A*            & A            \\
9           & MSR              & Mining Software Repositories Conference                                         & C             & 44          & A             & A            \\
10           & ISSTA            & International Symposium on Software Testing and Analysis                        & C             & 50          & A             & A            \\
11           & SANER            & International Conference on Software Analysis, Evolution, and Reengineering     & C             & 38          & A             & B            \\
12           & ICPC             & International Conference on Program Comprehension                               & C             & 32          & A             & B            \\
13           & ICSME            & International Conference on Software Maintenance and Evolution                  & C             & 35          & A             & B            \\
14           & ICST             & International Conference on Software Testing, Verification and Validation       & C             & 34          & A             & C            \\
\rev{15} & \rev{RE (C)} & \rev{IEEE International Requirements Engineering Conference} & \rev{C} & \rev{32} & \rev{A} & \rev{B} \\
\rev{16}           & ESEM             & International Symposium on Empirical Software Engineering and Measurement       & C             & 27          & A             & B            \\
\rev{17}           & ISSRE            & International Symposium on Software Reliability Engineering                     & C             & 31          & A             & B            \\
\rev{18}           & FM               & International Symposium on Formal Methods                                       & C             & 22          & A             & A            \\
\rev{19}           & OOPSLA           & Object-oriented Programming, Systems, Languages, and Applications & C             & 17          & A             & A            \\
\rev{20}           & COMPSAC          & International Computer Software and Applications Conference                     & C             & 15          & B             & C            \\
\rev{21}           & QRS              & International Conference on Software Quality, Reliability and Security          & C             & 25          & C             & C            \\
\rev{22}           & TOPLAS           & Transactions on Programming Languages and Systems                               & J             & 73          & A*            & A            \\
\rev{23}           & TSE              & Transactions on Software Engineering                                            & J             & 77          & A*            & A            \\
\rev{24}           & TOSEM            & Transactions on Software Engineering and Methodology                            & J             & 62          & A*            & A            \\
\rev{25}           & JSS              & Journal of Systems and Software                                                 & J             & 72          & A             & B            \\
\rev{26}           & IST              & Information and Software Technology                                             & J             & 69          & A             & B            \\
\rev{27}           & ESE              & Empirical Software Engineering                                                  & J             & 62          & A             & B            \\
\rev{28}           & JSEP             & Journal of Software: Evolution and Process                                      & J             & 38          & B             & B            \\
\rev{29}           & \rev{RE (J)}               & Requirements Engineering                                                        & J             & \rev{28}          & B             & B            \\
\rev{30}           & ASEJ             & Automated Software Engineering                                                  & J             & 29          & B             & B            \\
\rev{31}           & STVR             & Software Testing, Verification and Reliability                                  & J             & 18          & B             & B            \\
\rev{32}           & SQJ              & Software Quality Journal                                                        & J             & 28          & C             & C            \\
\rev{33}           & IETS             & IET Software                                                                    & J             & 26          & C             & B            \\ \bottomrule
\end{tabular}

\begin{tablenotes}
\item[1] Type ``C'' means conference, and type ``J'' means journal.
\item[2] Values of h5-index were collected in Jan. 2026 on Google Scholar.
\end{tablenotes}

\end{threeparttable}


%% file: content/04-overview.tex
\section{Overview of Collected Papers}
\label{sec:overview}

\subsection{Yearly Growth Trend}

\begin{figure}[t]
    \centering
    \includegraphics[width=0.95\linewidth]{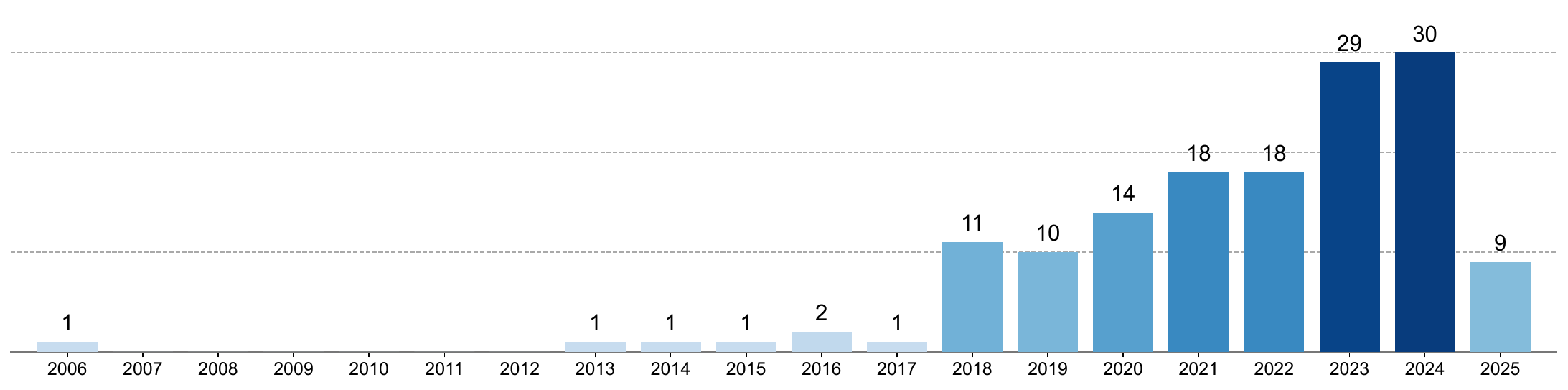}
    \vspace{-1em}
    \caption{\rev{Numbers of RL4SE papers from 2006 to June 2025 (146 papers in total)}}
    \label{fig:year}
\end{figure}

\rev{As shown in Fig. \ref{fig:year}, RL4SE-related publications increased substantially in recent years and reached a peak in 2024.}

\rev{From 2018 to June 2025, a total of 139 papers (approximately 95.2\% of the total) were published, indicating significant growth in the field.
The highest number of publications occurred in 2024, with 30 papers, followed by 2023 (29 papers).
Before 2018, the research output was comparatively lower, with only 7 articles (about 4.8\% of the total) published between 2006 and 2017.}
This suggests that RL4SE has gained substantial traction in the past few years, which shows the increasing adoption and application of reinforcement learning techniques in software engineering tasks.

\subsection{RL Algorithms}

\begin{table}[t]
    \centering
    \caption{Distribution of RL algorithms used across the collected studies. \rev{Among the 146 collected studies, 140 employed single-agent settings and 6 employed multi-agent settings. Among the 140 single-agent studies, 126 explicitly employed established RL algorithms, resulting in 148 algorithm occurrences (as a single study may implement or evaluate multiple algorithms), while 14 employed Custom RL methods.}}
    \label{tab:rl_alg}
    \resizebox{0.9\textwidth}{!}{\input{table/alg_distribution}}
\end{table}

\rev{We first analyze the collected studies from the perspective of their agent settings and employed RL methods, as summarized in Table~\ref{tab:rl_alg}. 
Among the 146 collected studies, 140 adopt single-agent settings and 6 adopt multi-agent settings.}

\rev{Among the 140 single-agent studies, 14 do not explicitly employ any established, named RL algorithm. 
We categorize these studies as \textit{Custom RL} methods. 
They implement an explicit RL learning process in which an agent interacts with an SE environment and learns or updates a task-specific decision policy or value estimate based on interaction outcomes, but they use task-specific learning mechanisms instead of explicitly adopting an established algorithm.}

\rev{The remaining 126 single-agent studies explicitly employ established RL algorithms. Across these studies, we identified \textbf{148 occurrences of RL algorithm usage}, as individual papers may implement or evaluate more than one algorithm.}
\rev{As shown in Table~\ref{tab:rl_alg}, value-based methods account for 52.0\% (=77/148) of the established RL algorithm occurrences.
Q-learning is the most frequently adopted algorithm, appearing in 35 studies. 
Among the studies employing deep or double Q-learning variants, we distinguish DQN (28), DDQN (5), Dueling DQN (2), Dueling DDQN (1), and Double Q-learning (2). }
\rev{Policy-based methods account for 41.2\% (=61/148) of the established RL algorithm occurrences}. 
\rev{Among these, algorithms employing the AC architecture are most common, with A2C appearing in 14 studies and PPO in 14.
The vanilla policy gradient method is used in 11 studies.} 
\rev{In addition, four single-agent studies adopted MAB methods, while model-based planning methods account for six occurrences (Value Iteration in two studies and MCTS in four).}

\rev{The six multi-agent studies employ Q-learning (three studies), MADDPG, A2C, and MAB (one study each), as reported separately under the corresponding method categories in Table~\ref{tab:rl_alg}. 
The three Q-learning-based studies adapt the standard Q-learning framework to multi-agent settings.}

\subsection{SE Tasks}

\begin{figure}
    \centering
    \includegraphics[width=0.95\linewidth]{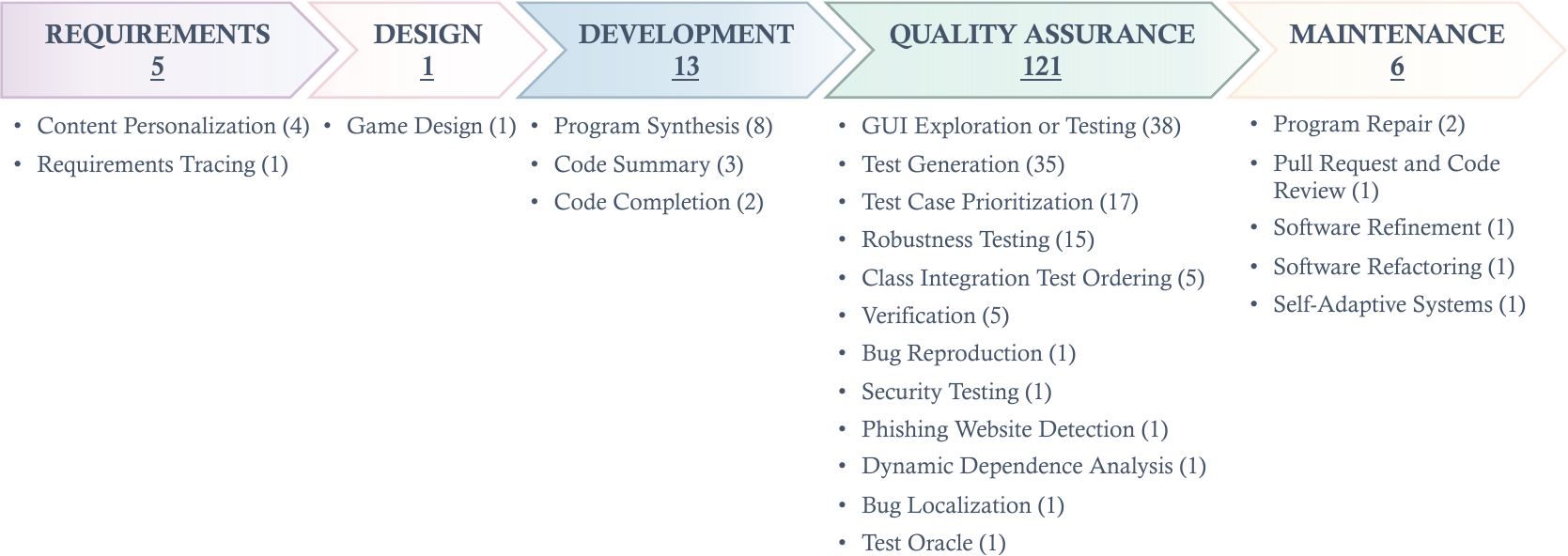}
    \caption{\rev{Distribution of SE tasks and subtasks across their primary software lifecycle phases, with study counts.}}
    \label{fig:task}
\end{figure}

From the SE task perspective, we categorize the collected studies according to the phases of the waterfall model (Fig. \ref{fig:task}). 
\rerev{This hierarchy has two levels: lifecycle phases provide broad contexts, while task groups identify the activities directly controlled or optimized by RL for task-specific comparison of state, action, and reward designs.
It is worth noting that these categories are not necessarily mutually exclusive: a study may relate to multiple task groups.
For example, GUI exploration can also generate test sequences, but we discuss it separately because these studies share common GUI-specific modeling.}

\rev{\rerev{As shown in Fig.~\ref{fig:task}, the} distribution is highly imbalanced: quality assurance dominates the landscape, accounting for 82.9\% (=121/146) of all studies, with the majority focusing on testing-related tasks, alongside studies addressing verification, debugging, security, and other supporting analyses.}
\rerev{Given that our paper collection process did not specifically target testing,
the observed distribution suggests that testing is a major application area of RL in SE.}

Such a concentration is not surprising.
Many testing problems naturally resemble search (e.g., GUI exploration, test generation) or optimization (e.g., test case prioritization) tasks, making them well aligned with RL’s sequential decision-making formulation.
These tasks involve large, dynamic, and partially observable spaces, where RL excels at balancing exploration and exploitation while optimizing long-term rewards such as coverage, fault detection rate, or testing cost.
\rev{Specifically, GUI exploration and testing account for 26.0\% (=38/146) of all studies, followed by test generation at 24.0\% (=35/146).
Test case prioritization accounts for 11.6\% (=17/146), and robustness testing for 10.3\% (=15/146).} 
These four categories occupy the top four positions among all subtasks.

\rev{RL applied to the development phase is relatively limited, representing 8.9\% (=13/146) of the studies.}
A common modeling choice is to \rev{formulate} code or text generation as a sequential decision-making problem, where the agent selects the next token based on the previously generated sequence.
This formulation matches the nature of RL, allowing the model to optimize generation policies using long-term signals.

%% file: table/alg_distribution.tex
\begin{tabular}{c|c|l|c|c}
\toprule
\textbf{Agent Setting} &
\textbf{Method Category} &
\multicolumn{1}{c}{\textbf{Algorithm/Method (Count)}} &
\textbf{Count} &
\textbf{\#Papers} \\ \midrule

\rowcolor[HTML]{F7FAFE}
\cellcolor[HTML]{D8E7F7} &
Value-based &
\begin{tabular}[c]{@{}l@{}}
Q-learning (\rev{35}), \rev{DQN (28), DDQN (5)}, SARSA (3), \\
\rev{Dueling DQN (2), Dueling DDQN (1),} \\
\rev{Double Q-learning (2), MCC (1)}
\end{tabular} &
\rev{\textbf{77}} &
\cellcolor[HTML]{D8E7F7} \\

\rowcolor[HTML]{EAF3FC}
\cellcolor[HTML]{D8E7F7} &
\rev{Policy-based / Actor-critic} &
\begin{tabular}[c]{@{}l@{}}
A2C (14), \rev{PPO (14), PG (11)}, DDPG (4), SAC (4), \\
A3C (2), ACKTR (2), ACER (2), TRPO (2), \\
\rev{AC (2), REDQ (1)}, Curiosity-ES (1), \\
TD3 (1), REINFORCE (1)
\end{tabular} &
\rev{\textbf{61}} &
\cellcolor[HTML]{D8E7F7} \\

\rowcolor[HTML]{F7FAFE}
\cellcolor[HTML]{D8E7F7} &
\rev{Model-based / Planning} &
\rev{Value Iteration (2), MCTS (4)} &
\rev{\textbf{6}} &
\cellcolor[HTML]{D8E7F7} \\

\rowcolor[HTML]{F7FAFE}
\cellcolor[HTML]{D8E7F7} &
\rev{Bandit-based} &
MAB (4) &
\textbf{4} &
\cellcolor[HTML]{D8E7F7} \\

\rowcolor[HTML]{EAF3FC}
\multirow{-7}{*}{\cellcolor[HTML]{D8E7F7}Single-Agent} &
\rev{Custom RL}&
\rev{Custom RL methods (14)} &
\rev{\textbf{14}} &
\multirow{-7}{*}{\cellcolor[HTML]{D8E7F7}\rev{\textbf{140}}} \\

\rowcolor[HTML]{FFF0C7}
\cellcolor[HTML]{FFF0C7} &
\cellcolor[HTML]{FFF5DC}\rev{Value-based} &
\cellcolor[HTML]{FFF5DC}\rev{Q-learning (3)} &
\cellcolor[HTML]{FFF5DC}\rev{\textbf{3}} &
\cellcolor[HTML]{FFF0C7} \\

\rowcolor[HTML]{FFF0C7}
\cellcolor[HTML]{FFF0C7} &
\cellcolor[HTML]{FFFAEE}\rev{Policy-based} &
\cellcolor[HTML]{FFFAEE}\rev{MADDPG (1), A2C (1)} &
\cellcolor[HTML]{FFFAEE}\rev{\textbf{2}} &
\cellcolor[HTML]{FFF0C7} \\

\rowcolor[HTML]{FFF0C7}
\multirow{-3}{*}{\cellcolor[HTML]{FFF0C7}\rev{Multi-Agent}} &
\cellcolor[HTML]{FFF5DC}\rev{Bandit-based} &
\cellcolor[HTML]{FFF5DC}\rev{MAB (1)} &
\cellcolor[HTML]{FFF5DC}\rev{\textbf{1}} &
\multirow{-3}{*}{\cellcolor[HTML]{FFF0C7}\rev{\textbf{6}}} \\ \bottomrule

\end{tabular}

%% file: content/05-gui.tex
\section{RL for GUI Exploration or Testing (\protect\rev{38} Papers)}
\label{sec:GUI}

\begin{figure}[h]
    \centering
    \includegraphics[width=0.75\linewidth]{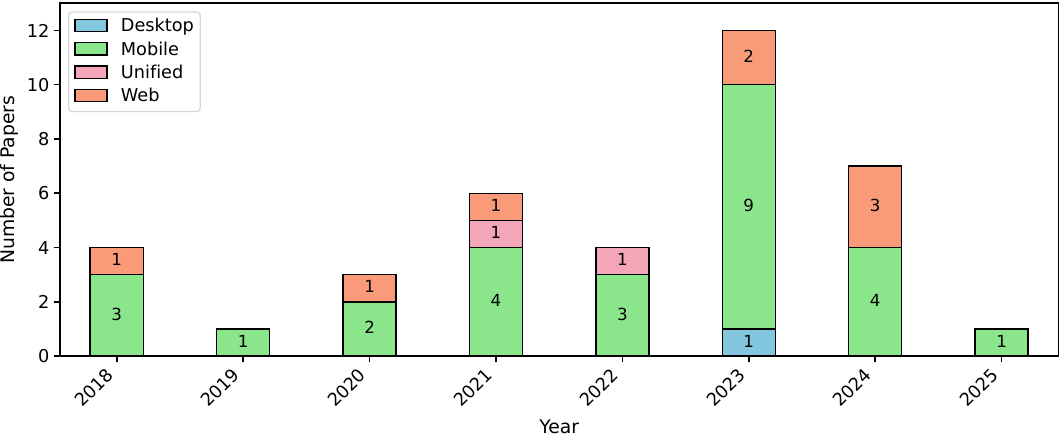}
    \vspace{-1em}
    \caption{\rev{Distribution of RL-driven GUI exploration or testing studies by publication year and target platform (38 papers; coverage through June 2025)}}
    \label{fig:GUI_year_system}
\end{figure}

\subsection{Overview}
\label{ssec:general_gui}
\label{ssec:general_gui_overview}
In a GUI exploration or testing scenario, the autonomous agents interact with the software through its graphical user interfaces (GUIs) to explore various software states or trigger target functionalities, thereby validating software behavior or uncovering potential failures. 

\rev{As illustrated in Fig.~\ref{fig:GUI_year_system}, current RL-driven GUI exploration or testing tools target Mobile, Web, Desktop, or multiple platforms. We use the label \textit{Unified} for cross-platform frameworks.}

\rev{The 38 surveyed papers target general GUI applications that consist of common GUI elements (e.g., buttons, menus, and input fields) with similar interaction patterns (e.g., clicking and typing). For such applications, the types and amounts of possible actions may vary significantly across different GUI states.}

Among our surveyed papers, 71.1\% (27/38) target mobile apps, mostly Android, 21.1\% (=8/38) focus on web applications, and only one technique is specifically designed for desktop applications (Fig.~\ref{fig:GUI_year_system}). 
\rev{The remaining two are platform-independent solutions~\cite{yueffective, saber2021autonomous}.}

\rev{The following sections analyze the workflow, RL algorithms, state and action spaces, and reward functions used in these studies (\S\ref{ssec:GUI_workflow}--\S\ref{ssec:GUI_reward}), followed by existing empirical evidence (\S\ref{ssec:gui_empirical}) and the main challenges and opportunities (\S\ref{ssec:gui-challenges-opportunities}).}

\subsection{Workflow}
\label{ssec:GUI_workflow}

\begin{figure}[ht]
    \centering
    \includegraphics[width=0.85\linewidth]{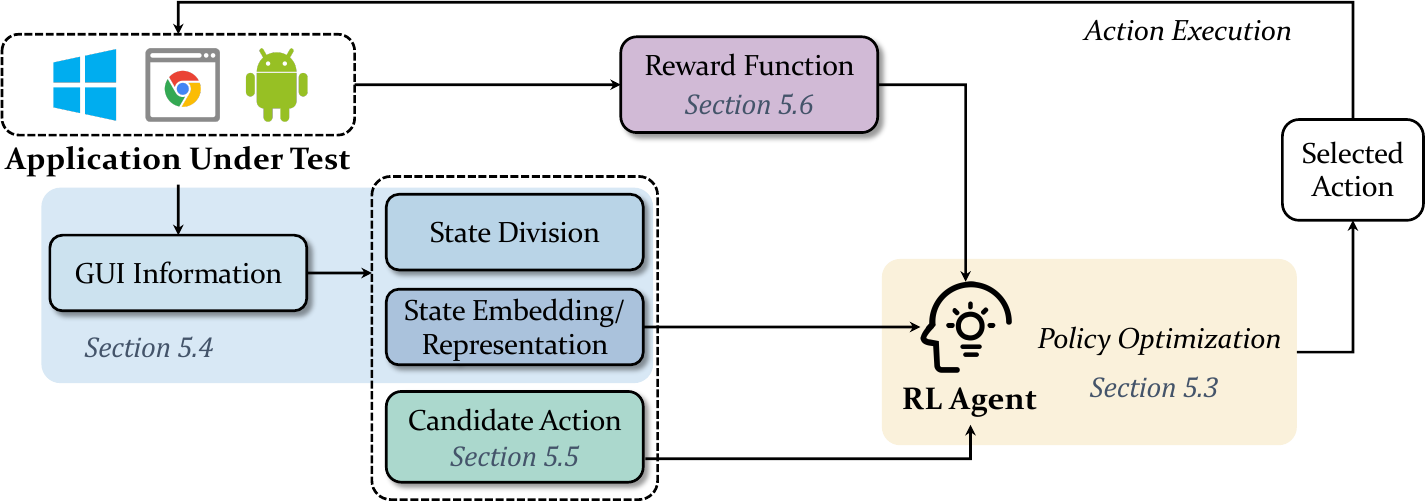}
    \vspace{-1em}
    \caption{The common workflow of RL-based testing for general GUI applications}
    \label{fig:gui_workflow}
\end{figure}

As shown in Fig.~\ref{fig:gui_workflow}, the GUI exploration process naturally aligns with the RL framework, as commonly observed in \textbf{37 of the 38} papers.
An RL-based GUI exploration approach first needs to extract information from the current UI page of the application under test (AUT), which could encompass useful details such as the widgets on the current page or a complete Document Object Model (DOM) tree. 
This information is processed and embedded to form a state that serves as input to the RL agent.
Additionally, due to the varying interactable elements on each page, it is important to determine the candidate actions available in the current state, thus enabling the RL agent to make decisions.
Given the dynamic and complex nature of GUIs, defining states often poses a significant challenge. 
In ~\S\ref{ssec:GUI_state}, we will comprehensively summarize the various approaches presented in the literature on state division and representation, as well as the definition of actions.

Once the current state and candidate actions are provided to the RL agent, the agent makes decisions based on its policy. 
Following the execution of the actions generated by the agent, the UI state of the AUT continuously changes. 
During this process, a reward is calculated accordingly for each action to guide the RL agent in optimizing its policy. 
Typically, the reward function is pre-defined for guiding the agent to achieve higher test coverage or uncover more failures, thereby achieving the goal of testing. 
Although the process seems straightforward, designing suitable reward functions is also challenging. 
We will show different reward functions in ~\S\ref{ssec:GUI_reward}.

Note that the approach proposed by Degott et al.~\cite{degott2019learning} focuses on determining which action types are most responsive for specific widgets rather than high-level GUI navigation and path planning. 
As it addresses low-level interaction optimization rather than the general exploration workflow, it is excluded from the subsequent discussion.

\begin{table}[t]
    \centering
    \caption{\rev{RL algorithms used in general GUI exploration}}
    \label{tab:gui_alg}
    \vspace{-1em}
    \resizebox{\textwidth}{!}{\input{table/General_GUI_alg}}
\end{table}

\subsection{\rev{RL Algorithms}}
\label{ssec:GUI_alg}

We analyze the RL algorithms employed in existing work on RL-based GUI testing for general GUI applications. 
If a study employed multiple interchangeable RL algorithms, it would be counted for each algorithm.
For instance, ARES~\cite{romdhana2022deep} compared DDPG with SAC, thus we counted this work separately for the two RL algorithms.
In contrast, in Liu et al.'s work~\cite{liu2018reinforcement}, the REINFORCE algorithm was used to train the exploration policy $\pi_w$, while A2C was employed to train the neural policy $\pi_n$ for better generalizability.
As the two algorithms serve different purposes and are not interchangeable, we explicitly annotate them in Table~\ref{tab:gui_alg}.

\rev{As shown in Table~\ref{tab:gui_alg}, tabular value-based algorithms appear in 14 of the 37 studies: Q-learning in 12, SARSA in one, and Double Q-learning in one.}
Tabular RL algorithms are highly interpretable, easy to implement, and well-suited for tasks with discrete state and action spaces. 
In GUI testing, the application is typically modeled as an environment with a discrete state space, while the action space typically consists of discrete interactions, such as button clicks.
These characteristics make tabular RL an effective approach for GUI testing. 
Compared to traditional model-based methods, tabular RL can effectively capture state-action relationships and encode this knowledge directly into the learned policy, without relying on any explicit navigation models for the AUT~\cite{zheng2021automatic}.

However, tabular RL algorithms face significant limitations as the GUIs of modern applications grow in complexity. 
The primary challenge is the \textbf{state space explosion} problem: as the complexity of the GUI increases, the number of possible states may grow exponentially. 
This makes it infeasible to maintain and update a Q-table and greatly reduces optimization efficiency.
Furthermore, tabular RL struggles to handle high-dimensional state representations, such as pixel-based inputs or complex widget hierarchies, which are increasingly common in modern GUIs~\cite{yueffective,romdhana2022deep}.
These limitations have motivated many studies to employ advanced RL algorithms, as demonstrated by the rapid increase in the number of papers on this topic.

\rev{DQN-family methods appear in 14 of the 37 studies: DQN in ten, DDQN in three, and Dueling DDQN in one. Table~\ref{tab:gui_alg} reports these variants separately and also distinguishes the tabular Double Q-learning method.}
When evaluated with 15 open-source mobile applications, DeepGUIT~\cite{collins2021deep} achieved \rev{higher code coverage} than Monkey (on average, 61\% higher), a random testing technique, and Q-testing~\cite{pan2020reinforcement} (on average, 47\% higher), a representative approach based on Q-learning, and detected a greater number of failures.

\rev{Policy-based algorithms, particularly those with an actor--critic architecture, such as PPO, DDPG, A2C, A3C, SAC, and REDQ (derived from SAC), were used in 21.6\% (=8/37) of the surveyed studies.
For example, Romdhana et al.~\cite{romdhana2022deep} developed ARES, an RL approach for black-box testing of Android apps, and evaluated the actor--critic algorithms DDPG and SAC alongside random testing and Q-learning on 41 real-world Android apps.}

\begin{tcolorbox}
\rev{Tabular value-based algorithms appear in 14 of the 37 studies included in this analysis (37.8\%), and DQN-family methods also appear in 14 studies.
Under the applications and configurations used in the DeepGUIT evaluation described above, the DQN-based approach achieved higher code coverage and detected more failures than the evaluated random-testing and Q-learning baselines. 
Policy-based algorithms appear in 8 studies (21.6\%).}

\end{tcolorbox}

\subsection{\rev{State-Space Definition}}
\label{ssec:GUI_state}

\begin{table}[t]
    \centering
    \caption{Different aspects in GUI information extraction for state definition}
    \label{tab:gui_state}
    \resizebox{0.7\textwidth}{!}{\input{table/General_GUI_state}}
\end{table}

State definition involves specifying the composition of the state space and \textit{determining the key GUI information} required to represent a state. 
As mentioned in ~\S\ref{ssec:GUI_alg}, in the early stage of RL-based GUI testing, researchers typically favored simple tabular RL algorithms such as Q-learning.
In such studies, state definition focuses on simplifying raw observations and extracting key features to efficiently identify new states and assign them unique indices. 
This typically involves first defining state representations (how states are encoded) and then calculating similarity between states to group or distinguish them. 
As research advanced, more sophisticated RL methods emerged, with an increasing number of studies incorporating neural networks. 
This shift introduced the critical challenge of state embedding, a form of state representation, which involves determining what information to extract and how to map high-dimensional or complex states into compact continuous vector representations compatible with neural network architectures.
Effectively addressing this challenge is crucial to enable efficient learning and improve the performance of RL-based GUI testing for complex apps.

In our surveyed studies, to determine the key information required for state definition, researchers have explored various types of GUI-related data. Several critical aspects, as illustrated in Table ~\ref{tab:gui_state} (\ding{172}-\ding{176}), are commonly considered.

\textbf{\ding{172} Activity/URL} represents coarse-grained GUI state information, where Activity denotes the current screen in Android applications while URL indicates the webpage location in web applications.
It provides an efficient first-pass method to determine whether the current state is a new state or not~\cite{zheng2021automatic}. 
As shown in Table ~\ref{tab:gui_state}, rather than being used alone, Activity/URL is often combined with other finer-grained information~\cite{du2023oat, vuong2018reinforcement, romdhana2022deep, fan2024can, zheng2021automatic, guo2025effectively, puaduraru2024end} to comprehensively represent application states.

\textbf{\ding{173} Widgets} present on the current page, particularly the interactive elements with their associated action types, can effectively represent the application state.
These naturally correspond to the state-action pairs in the Q-table within the tabular RL algorithm. 
As a result, 38.5\%~(=5/13) papers employing SARSA or Q-learning algorithms ~\cite{khan2022android, adamo2018reinforcement, guo2021sqdroid, murase2023applying, sherin2023qexplore} adopt the set of widgets or actions as their state representation scheme, such as $s=(w_1, w_2, ..., w_m)$.
Additionally, some studies also incorporate Activity or URL components~\cite{vuong2018reinforcement}.
Besides, several DRL-based works have adopted \ding{173}~\cite{wang2024redqt,collins2021deep,saber2021autonomous,tao2024reinforcement,gao2022deep, cai2023business, cai2022reinforcement}, \ding{172}+\ding{173}~\cite{du2023oat, romdhana2022deep}.
For example, ARES~\cite{romdhana2022deep} represents states as combined vectors $(a_0, \dots, a_n, w_0, \dots, w_m)$, where $(a_0, \dots, a_n)$ is a one-hot encoding of the current activity. 
If the current activity displayed is the $i$-th activity, then $a_i = 1$; otherwise, $a_i =0$.
Additionally, $w_j$ indicates whether the $j$-th widget is available in the current activity.
This type of state definition simplifies complex GUIs while retaining crucial information for exploration, thereby enabling techniques to scale to large GUI applications.

\textbf{\ding{174} Layout} files representing the current page (typically in XML or HTML format), or structural data such as the DOM tree of the page~\cite{liu2018reinforcement, zheng2021automatic, pan2020reinforcement, chang2023reinforcement, liu2024reinforcement, koroglu2021functional, peng2024hawkeye, lan2024deeply, guo2025effectively} provide more detailed GUI information on interactive elements, including their positions and hierarchical relationships. They can also be used to represent application states.
For example, WebExplor~\cite{zheng2021automatic} proposed a state representation method by converting an HTML document into a sequence of tags and utilizing the gestalt pattern matching algorithm~\cite{ratcliff1988pattern} to compute the similarity between two sequences.

In DRL-based strategies, state embedding involves a wider variety of information and approaches. 
For example, \textsc{DOMnet}~\cite{liu2018reinforcement} embeds the state as a combination of the DOM tree and the input goal. 
To embed a DOM element $e$, it first calculates the base embedding $v^e_{base}$ by embedding and concatenating its attributes such as tag, classes, and text. 
It also sums up the $v^e_{base}$ of elements within 30 pixels as the spatial neighbor embedding $v^e_{spatial}$. 
For the tree neighbor embedding $v^e_{tree}$, depth-k $(k=3,4,5,6)$ tree neighbors are considered, and an affine transformation and a max-pooling operation are applied to their $v^e_{base}$ values, which are then concatenated. 
Lastly, the goal matching embedding $v^e_{match}$ is the sum of embeddings of words in $e$ that also appear in the goal. 
The final embedding $v^e_{DOM}$ of $e$ is the concatenation of $[v^e_{base}; v^e_{spatial}; v^e_{tree}; v^e_{match}]$.

Different from \textsc{DOMnet}, Q-Testing~\cite{pan2020reinforcement} introduced an alternative approach that employs a learned state comparison model, where a neural network is trained on an extensive number of collected samples to distinguish states at the granularity of functional scenarios.
The model computes inter-page similarity by analyzing and comparing their layouts.

\textbf{\ding{175} Screenshots} are observable representations of the application's interactive state.
When employing screenshots to represent application states, the key challenges lie in how to differentiate one screenshot image from another and embed the images~\cite{eskonen2020automating, cai2022automatic, cai2021automated, gerber2023automation, yueffective, zhang2023resplay}.
To address the challenges, Gerber et al.~\cite{gerber2023automation} first evaluate UI state similarity using the Structural Similarity Index Measure (SSIM)~\cite{wang2004image} and encode states in binary formats, which are then integrated into the overall state embedding.
\textsc{PIRLTest}~\cite{yueffective}, as a platform-independent approach, embeds states directly from GUI images using deep learning. 
For widget features, it employs Canny edge detection to extract widgets on a screenshot.
Then, it embeds widget images and locations via VGG-16 CNN and classifies widget types into 14 categories.
The layout structure, represented as a tree, is converted to a string and embedded using an LSTM model trained to approximate tree edit distances.
The final state embedding is the concatenation of the averaged widget features and layout features.

\textbf{\ding{176} Historical trajectories} refer to data obtained after automated testing or exploration, such as a series of state transitions, event flows, or the extent of the exploration.
As shown in Table ~\ref{tab:gui_state}, there are four studies leveraging historical information in state representation (similar to Activity/URL, historical trajectories are not used alone for state representation). 
For example, DinoDroid~\cite {zhao2024dinodroid} defines states by constructing a set of features including the execution frequency of current events, the execution frequency of children events, and the textual content of events.
The processed feature vectors of these three types of features are merged into a large one-dimensional vector, which comprehensively reflects the current state of the application.

\begin{tcolorbox}
Among the analyzed studies, nearly half adopt widget-based state representations, with 32.4\% relying solely on widgets and 13.5\% combining Activity or URL with widgets. 
Meanwhile, 37.8\% of the studies employ layout as part of their state representations, and 16.2\% use screenshots with subsequent processing to represent states.
\end{tcolorbox}

\subsection{\rev{Action-Space Definition}}
\label{ssec:GUI_action}
Most of our studied papers (34/37) used UI events, including system events, as actions, with the corresponding action space being the collection of specific events.
For example, ARES~\cite{romdhana2022deep} represents each action as a 3-dimensional vector, which is followed by later studies~\cite{tao2024reinforcement, gao2022deep}.
The first dimension represents the interactable widget or system-level action, which is identified based on their attributes (e.g., clickable, long-clickable, scrollable).
The second dimension specifies a string to be used as text input, if needed. 
The third dimension depends on the context:
If the selected widget is both clickable and long-clickable, the third dimension specifies which of the two actions to take.
If the selected widget is scrollable, the third dimension determines the scrolling direction.

While widely adopted, event-based actions also have a limitation: general GUI applications often contain a large and diverse set of events, which vary significantly across different pages.
This leads to an excessively large action space that cannot be fully enumerated at the initialization stage.
Liu et al.~\cite{liu2024reinforcement} further noted that RL algorithms require a finite action space to ensure convergence.
Researchers addressed the challenge with different ideas, and the common idea is to use operation types as actions~\cite{koroglu2018qbe, collins2021deep}.
For example, QBE~\cite{koroglu2018qbe} defined a set of abstract actions by enumerating event types, $\Sigma=\{\textit{menu, back, click, longclick,text,swipe,contextual}\}$.
However, such type-based action spaces cannot distinguish between different events of the same type (e.g., clicks on two different buttons).

Liu et al.~\cite{liu2024reinforcement} noted that web applications typically include diverse input fields, buttons, and hyperlinks, making it difficult to design a fully fixed and finite action space. 
To address this, they combined operation types with concrete events, introducing an action space consisting of: $a_0$–$a_2$ for input handling ($a_0$ fills all input fields with valid values, $a_1$ fills a single input field with an invalid value while keeping others valid, and $a_2$ fills the currently focused input field with an invalid value, incrementing the focus index to the next field to avoid repeating actions), $a_3$–$a_6$ for clicking buttons within four-button groups, and $a_7$ for navigating to the next button group.
The design of $a_3$–$a_6$ with $a_7$ ensures that all available events can be explored while keeping the action space compact, making the approach scalable to webpages with a large number of interactive elements.



\begin{tcolorbox}
Most (34/37) studies define the action space in terms of UI events, where an action could be clicking a specific button or scrolling the page. 
Some (2/37)
studies adopt operation types as actions, resulting in a fixed action space.
Additionally, one work combines types with concrete events and introduces a switch-group mechanism to ensure a fixed yet adaptable action space.
\end{tcolorbox}

\subsection{Design of Reward Functions}

\label{ssec:GUI_reward}

\begin{table}[t]
    \centering
    \caption{ Categorization of reward function designs in RL-based general GUI exploration}
    \label{tab:gui_rw}
    \resizebox{\textwidth}{!}{\input{table/GUI_reward_2}}
\end{table}

Reward helps the agent understand the quality of its actions and adjust its strategies to maximize cumulative rewards. 
Therefore, designing an appropriate reward function is critical for enhancing the performance of GUI exploration, as it guides the agent to execute effective actions on specific GUI states, thereby uncovering potential issues and defects. 
The design of reward functions varies significantly across studies, reflecting a diverse landscape of approaches. 
As shown in Table \ref{tab:gui_rw}, we systematically classify and synthesize the fundamental principles behind the reward functions designed in collected papers.

\textbf{\ding{172} Out-of-domain} refers to cases where the current page is \textit{outside the target application’s testing scope}. 
Some apps may contain links that lead to external platforms (e.g., GitHub). 
To handle this, 27.0\% (=10/37) of the surveyed studies incorporate a penalty in the reward function for actions that trigger such transitions, typically assigning a large negative value (e.g., $-9999$) to discourage the agent from selecting these actions in the future.

\textbf{\ding{173} State/action/transition-based rewards} are widely adopted due to their intuitiveness and ease of implementation. 
To encourage more comprehensive exploration, these rewards are typically designed in the following forms:

\begin{itemize}[label=\scalebox{0.8}{$\bullet$}]

    \item \textbf{New state}: 
    A positive reward is assigned when the agent reaches previously unseen GUI states, helping it uncover unexplored areas of the application.
    This strategy is widely adopted, with 40.5\% (=15/37) of the collected studies employing it.
    
    \item \textbf{Frequency of actions or transitions}: Rewards diminish as specific actions or transitions are repeated, often using $r = \frac{1}{x}$ where $x$ is the count of action $a$ or transition $(s,a,s^{\prime})$. This strategy is adopted in 40.5\% (=15/37) of the collected studies, as it encourages diversity in agent behavior.

    \item \textbf{Distance of states or actions}: Rewards are proportional to the difference between consecutive states ($dist(s_{t-1}, s_t)$) or actions ($dist(a_{t-1}, a_t)$), promoting meaningful changes in interaction.

    \item \textbf{Potential of current state}: Higher rewards are given for states with more unvisited actions.

    \item \textbf{Repetitive action:} Penalties may be given for repeatedly executing the same action, serving as a stricter alternative to action frequency-based rewards.

    \item \textbf{Invalid action}: A penalty is assigned when an attempted action is no longer available due to dynamic changes in GUIs, helping the agent avoid wasted efforts.

\end{itemize}

\textbf{\ding{174} Testing goal-based rewards.} 
Most of the collected studies on general GUI exploration are ultimately designed for testing purposes. 
Accordingly, some studies directly define rewards based on the testing goal.

\begin{itemize}[label=\scalebox{0.8}{$\bullet$}]
    \item \textbf{New crash:} 
    Since crash detection is a central goal in many GUI testing tasks, some approaches assign positive rewards when previously unseen crashes are triggered.
    
    \item \textbf{Coverage:} 
    Code coverage is a common metric for evaluating testing effectiveness, and several studies incorporate it as part of the reward. 
    However, accurate coverage data is often inaccessible during black-box testing.
\end{itemize}

\textbf{\ding{175} Task-based rewards} are defined based on the application's \textbf{business} logic or to ensure that the agent’s actions align with the intended GUI functionality.
Besides, Zhang et al.~\cite{zhang2023resplay} leveraged RL for cross-platform record-and-replay, employing a reward function based on the visual similarity between current screenshots on the target device and corresponding ones from the source device.

\textbf{\ding{176} Other.} To avoid long periods without meaningful progress, some approaches penalize \textbf{stagnation}, i.e., when the agent fails to discover new states for an extended number of steps.
Besides, as exploration continues and fewer new states remain, \textbf{time-related} rewards increase the value of discovering unseen states, encouraging continued progress even in late-stage testing.

\begin{tcolorbox}
Most studies do not rely on a single type of reward function. 
Instead, they often combine multiple reward signals, either in a piecewise manner or through weighted summation, to better guide the agent's behavior.
Among them,  discovering new GUI states and assigning lower rewards to more frequently executed actions or transitions are the two most commonly used strategies.
In practical testing scenarios, handling out-of-domain actions is also a critical consideration, often addressed by assigning strong negative rewards to discourage such behaviors.
\end{tcolorbox}

\subsection{Existing Empirical Studies}
\label{ssec:gui_empirical}

During our literature review, we identified two relevant empirical studies.
Rodríguez-Valdés et al.~\cite{rodriguez2023reinforcement} compared several reward designs, including frequency-based rewards, rewarding reached states, rewarding state changes, and weighted combinations of these approaches. 
These designs were evaluated in addressing the jumping between states problem.
Although labeled as an empirical study, it has a relatively narrow focus and a limited experimental scale.

Besides, Fan et al.~\cite{fan2023comprehensive} conducted an empirical study on web GUI testing, examining different designs and combinations of MDP components to assess their impact on testing performance. 
Their work provided insights for summarizing the workflow of GUI exploration.
However, their experiments were limited to Q-learning. 
In recent years, the rapid growth of studies applying DRL has enabled more diverse definitions of states and actions, allowing state representations to incorporate richer information and capture more aspects of the environment.

\subsection{Challenges and Opportunities}
\label{ssec:gui-challenges-opportunities}

\subsubsection{Challenges.}
\textbf{State space explosion.}
Modern GUIs contain a large number of widgets and dynamic UI updates, leading to a substantial state space that easily results in state explosion.
For table-based RL, this explosion directly harms learning efficiency and highlights the need for state clustering; for neural methods, the challenge shifts to extracting appropriate state features.
Moreover, some rewards rely on detecting new states, and treating semantically similar states as different can lead to redundant exploration.
\textbf{Semantic complexity of states and actions.}
Effective GUI exploration requires interpreting the semantics of UI elements to decide what actions are appropriate. 
Recent work explores using word similarity or feature embeddings to help agents ``understand'' widgets and choose meaningful actions~\cite{zhao2024dinodroid}. 
However, building representations that capture semantics and still generalize across diverse GUIs remains a core challenge~\cite{liu2024reinforcement}.
\textbf{Reward design.}
When performing GUI exploration for testing goals, meaningful rewards such as triggering a bug are inherently sparse, and coverage-based signals (e.g., code or branch coverage) are difficult to obtain in real time.
Curiosity-based signals provide only limited guidance, so some studies adopt composite reward functions that combine multiple signals~\cite{lan2024deeply}.
Designing effective reward mechanisms therefore remains an open challenge.
\textbf{Hyper-parameter Sensitivity.}
RL-based GUI exploration pipelines are often sensitive to hyper-parameters such as learning rate, exploration rate (e.g., $\varepsilon$ in $\varepsilon$-greedy), decay factor, or the weights in composite reward functions. 
Suboptimal settings can cause slow convergence or unstable behaviors, posing practical challenges for deployment.

\subsubsection{Opportunities.}
\textbf{Cross-platform general-purpose GUI exploration tools.}
Cross-platform general-purpose GUI exploration tools remain scarce (only \rev{2 of 38} studies), presenting an opportunity to develop frameworks that can adapt across different platforms and environments.
\textbf{Using LLMs for semantic understanding.}
Large language models (LLMs) offer new approaches to GUI exploration, with some recent studies directly applying LLMs for GUI exploration~\cite{qin2025uitarspioneeringautomatedgui, liu2024make, wang2024software, hou2024large}. 
Their strong semantic understanding capability enables more logical and context-aware interaction behaviors. 
However, their high computational cost remains a key limitation. 
Combining RL with LLMs therefore presents a promising opportunity for more efficient and semantics-aware GUI exploration~\cite{wang2025llmdroid}.

\label{ssec:GUI_discuss}

%% file: table/General_GUI_alg.tex
\begin{tabular}{c|cccccc|c|ccccc|c|c}
\Xhline{1pt}
\textbf{Category} & \multicolumn{6}{c|}{Value-based} & \multicolumn{6}{c|}{Policy-based (with AC architecture)} & MAB & MARL \\ \hline
\textbf{Algorithm}
& \multicolumn{1}{c|}{Q-learning}
& \multicolumn{1}{c|}{SARSA}
& \multicolumn{1}{c|}{\rev{Double Q-learning}}
& \multicolumn{1}{c|}{DQN}
& \multicolumn{1}{c|}{\rev{DDQN}}
& \rev{Dueling DDQN}
& PPO
& \multicolumn{1}{c|}{DDPG}
& \multicolumn{1}{c|}{A2C}
& \multicolumn{1}{c|}{A3C}
& \multicolumn{1}{c|}{SAC}
& REDQ
& MAB
& Multi-Q \\ \hline
\textbf{Paper}
& \multicolumn{1}{c|}{\begin{tabular}[c]{@{}c@{}}
\cite{guo2021sqdroid,adamo2018reinforcement,zheng2021automatic}\\
\cite{koroglu2018qbe,zhang2023automatically,pan2020reinforcement}\\
\cite{vuong2018reinforcement,chang2023reinforcement,guo2023effectively}\\
\cite{sherin2023qexplore,murase2023applying,guo2025effectively}
\end{tabular}}
& \multicolumn{1}{c|}{\cite{khan2022android}}
& \multicolumn{1}{c|}{\rev{\cite{koroglu2021functional}}}
& \multicolumn{1}{c|}{\begin{tabular}[c]{@{}c@{}}
\rev{\cite{liu2024reinforcement,yueffective,zhao2024dinodroid}}\\
\rev{\cite{saber2021autonomous,gerber2023automation,collins2021deep}}\\
\rev{\cite{cai2022reinforcement,cai2023business,zhang2023resplay}}\\
\rev{\cite{puaduraru2024end}}
\end{tabular}}
& \multicolumn{1}{c|}{\rev{\cite{cai2021automated,cai2022automatic,peng2024hawkeye}}}
& \rev{\cite{lan2024deeply}}
& \cite{tao2024reinforcement,liu2024reinforcement}
& \multicolumn{1}{c|}{\cite{romdhana2022deep}}
& \multicolumn{1}{c|}{\begin{tabular}[c]{@{}c@{}}\cite{liu2018reinforcement}\footnotesize{(REINFORCE+A2C)}\\ \cite{tao2024reinforcement,gao2022deep}\end{tabular}}
& \multicolumn{1}{c|}{\cite{eskonen2020automating}}
& \multicolumn{1}{c|}{\cite{du2023oat,romdhana2022deep}}
& \cite{wang2024redqt}
& \cite{ran2023badge}
& \cite{fan2024can} \\ \hline
\textbf{Count}
& \multicolumn{1}{c|}{\rev{12}}
& \multicolumn{1}{c|}{1}
& \multicolumn{1}{c|}{\rev{1}}
& \multicolumn{1}{c|}{\rev{10}}
& \multicolumn{1}{c|}{\rev{3}}
& \rev{1}
& 2
& \multicolumn{1}{c|}{1}
& \multicolumn{1}{c|}{3}
& \multicolumn{1}{c|}{1}
& \multicolumn{1}{c|}{2}
& 1
& 1
& 1 \\ \Xhline{1pt}
\end{tabular}

%% file: table/General_GUI_state.tex
\begin{tabular}{l|l|l}
\toprule
\textbf{GUI information}       & \textbf{Papers}                                                                                                                                                                                                      & \textbf{Count} \\ \bottomrule
\ding{172} Activity/URL                   &     --                                                                                                                                                                                                                 &  0              \\ 
\ding{173} Widgets                        & \cite{khan2022android,wang2024redqt, guo2021sqdroid,adamo2018reinforcement,sherin2023qexplore,murase2023applying,collins2021deep,cai2023business,saber2021autonomous,cai2022reinforcement,tao2024reinforcement,gao2022deep} & 12             \\ 
\ding{174} Layout & \cite{liu2018reinforcement,pan2020reinforcement,koroglu2018qbe,zhang2023automatically,chang2023reinforcement,liu2024reinforcement,peng2024hawkeye,koroglu2021functional,lan2024deeply,guo2023effectively}                   & 10             \\ 
\ding{175} Screenshot                     & \cite{yueffective,gerber2023automation,cai2021automated,cai2022automatic,eskonen2020automating, zhang2023resplay}                                                                                                                             & 6              \\ 
\ding{176} Historical trajectories              &  --                                                                                                                                                                                                                    & 0               \\ 
\ding{172}+\ding{173}                            & \cite{du2023oat,vuong2018reinforcement,fan2024can,romdhana2022deep}                                                                                                                                                     & 4              \\ 
\ding{172}+\ding{174}                            & \cite{zheng2021automatic}                                                                                                                                                                                                   & 1              \\ 
\ding{174}+\ding{176}                            & \cite{ran2023badge,zhao2024dinodroid}                                                                                                                                                                                       & 2     \\   \ding{172}+\ding{173}+\ding{176}    & \cite{puaduraru2024end} & 1  \\ 
\ding{172}+\ding{174}+\ding{176}    &   \cite{guo2025effectively} & 1\\ \bottomrule
\end{tabular}

%% file: table/GUI_reward_2.tex
\begin{tabular}{cc|ccccccccccccccccccc}
\toprule
\multicolumn{2}{c|}{\textbf{Reward}} &
  \cite{lan2024deeply} &
  \cite{tao2024reinforcement} &
  \cite{romdhana2022deep} &
  \cite{zheng2021automatic} &
  \cite{koroglu2021functional} &
  \cite{cai2021automated} &
  \cite{pan2020reinforcement} &
  \cite{koroglu2018qbe} &
  \cite{zhao2024dinodroid} &
  \cite{peng2024hawkeye} &
  \cite{wang2024redqt} &
  \cite{yueffective} &
  \cite{liu2024reinforcement} &
  \cite{du2023oat} &
  \cite{gerber2023automation} &
  \cite{murase2023applying} &
  \cite{sherin2023qexplore} &
  \cite{ran2023badge} &
  \cite{zhang2023resplay} \\ \midrule
\multicolumn{2}{c|}{\cellcolor[HTML]{D1BAD6}Out of domain $\textcolor{red}{\textbf{}}$} &
  \cellcolor[HTML]{D1BAD6}\checkmark &
  \cellcolor[HTML]{D1BAD6}\checkmark &
  \cellcolor[HTML]{D1BAD6}\checkmark &
   &
   &
   &
   &
   &
   &
   &
  \cellcolor[HTML]{D1BAD6}\checkmark &
   &
  \cellcolor[HTML]{D1BAD6}\checkmark &
  \cellcolor[HTML]{D1BAD6}\checkmark &
   &
   &
  \cellcolor[HTML]{D1BAD6}\checkmark &
   &
  \\ \hline
\cellcolor[HTML]{CCE2EF} &
  \multicolumn{1}{c|}{\cellcolor[HTML]{89AAD7}New $s$} &
  \cellcolor[HTML]{89AAD7}\checkmark &
  \cellcolor[HTML]{89AAD7}\checkmark &
  \cellcolor[HTML]{89AAD7}\checkmark &
   &
  \cellcolor[HTML]{89AAD7}\checkmark &
   &
  \cellcolor[HTML]{89AAD7}\checkmark &
   &
   &
   &
  \cellcolor[HTML]{89AAD7}\checkmark &
   &
   &
  \cellcolor[HTML]{89AAD7}\checkmark &
   &
   &
  \cellcolor[HTML]{89AAD7}\checkmark &
   &
  \\
\cellcolor[HTML]{CCE2EF} &
  \multicolumn{1}{c|}{\cellcolor[HTML]{AAC1DC}Frequency} &
  \cellcolor[HTML]{AAC1DC}\checkmark &
   &
   &
  \cellcolor[HTML]{AAC1DC}\checkmark &
   &
   &
   &
   &
   &
   &
   &
  \cellcolor[HTML]{AAC1DC}\checkmark &
   &
   &
  \cellcolor[HTML]{AAC1DC}\checkmark &
  \cellcolor[HTML]{AAC1DC}\checkmark &
  \cellcolor[HTML]{AAC1DC}\checkmark &
   &
  \\
\cellcolor[HTML]{CCE2EF} &
  \multicolumn{1}{c|}{\cellcolor[HTML]{B9D4E7}$dist(s_{t-1}, s_t)$} &
   &
   &
   &
   &
   &
  \cellcolor[HTML]{B9D4E7}\checkmark &
   &
  \cellcolor[HTML]{B9D4E7}\checkmark &
   &
  \cellcolor[HTML]{B9D4E7}\checkmark &
   &
   &
   &
   &
  \cellcolor[HTML]{B9D4E7}\checkmark &
   &
   &
   & 
   \\
\cellcolor[HTML]{CCE2EF} &
  \multicolumn{1}{c|}{\cellcolor[HTML]{CCE2EF}Potential of $s$} &
  \cellcolor[HTML]{CCE2EF}\checkmark &
   &
   &
   &
   &
   &
   &
   &
   &
   &
   &
  \cellcolor[HTML]{CCE2EF}\checkmark &
   &
   &
   &
   &
   &
   \cellcolor[HTML]{CCE2EF}\checkmark
    &
   \\
\cellcolor[HTML]{CCE2EF} &
  \multicolumn{1}{c|}{\cellcolor[HTML]{D7E8F4}Repetitive $a$ $\textcolor{red}{\textbf{}}$} &
   &
   &
   &
   &
   &
   &
   &
   &
   &
   &
   &
   &
   &
   &
   &
   &
   &
    &
   \\
\cellcolor[HTML]{CCE2EF} &
  \multicolumn{1}{c|}{\cellcolor[HTML]{E3EDF6}Invalid $a$ $\textcolor{red}{\textbf{}}$} &
   &
   &
   &
   &
   &
   &
   &
   &
   &
   &
   &
   &
  \cellcolor[HTML]{E3EDF6}\checkmark &
   &
   &
   &
   &
    &
   \\
\multirow{-7}{*}{\cellcolor[HTML]{CCE2EF}\begin{tabular}[c]{@{}c@{}}State/\\ Action/\\ Transition\end{tabular}} &
  \multicolumn{1}{c|}{\cellcolor[HTML]{EEF4FA}$dist(a_{t-1}, a_t)$} &
   &
   &
   &
   &
   &
   &
   &
   &
   &
   &
   &
   &
   &
   &
   &
   &
   &
    &
   \\ \hline
\cellcolor[HTML]{ACD7CD} &
  \multicolumn{1}{c|}{\cellcolor[HTML]{ACD7CD}New crash} &
   &
  \cellcolor[HTML]{ACD7CD}\checkmark &
  \cellcolor[HTML]{ACD7CD}\checkmark &
   &
   &
   &
   &
   &
  \cellcolor[HTML]{ACD7CD}\checkmark &
   &
  \cellcolor[HTML]{ACD7CD}\checkmark &
   &
   &
  \cellcolor[HTML]{ACD7CD}\checkmark &
   &
   &
    &
   \\
\multirow{-2}{*}{\cellcolor[HTML]{ACD7CD}\begin{tabular}[c]{@{}c@{}}Testing \\ Goal\end{tabular}} &
  \multicolumn{1}{c|}{\cellcolor[HTML]{D9EDE9}Coverage} &
   &
   &
   &
   &
   &
   &
   &
   &
  \cellcolor[HTML]{D9EDE9}\checkmark &
   &
   &
   &
   &
   &
   &
   &
   &
   \cellcolor[HTML]{D9EDE9}\checkmark 
    &
    \\ \hline
\cellcolor[HTML]{C8DFB4} &
  \multicolumn{1}{c|}{\cellcolor[HTML]{ABCE8E}Function} &
   &
   &
   &
   &
   &
   &
   &
   &
   &
  \cellcolor[HTML]{C8DFB4}\checkmark &
   &
   &
   &
   &
   &
   &
    &
   \\
\cellcolor[HTML]{C8DFB4} &
  \multicolumn{1}{c|}{\cellcolor[HTML]{C8DFB4}Business} &
   &
   &
   &
   &
   &
   &
   &
   &
   &
   &
   &
   &
   &
   &
   &
   &
    &
   \\
   \cellcolor[HTML]{C8DFB4} &
   \multicolumn{1}{c|}{\cellcolor[HTML]{DFECD3}Button groups} &
   &
   &
   &
   &
   &
   &
   &
   &
   &
   &
   &
   &
  \cellcolor[HTML]{DFECD3}\checkmark &
   &
   &
   &
   & 
   \\ 
\multirow{-4}{*}{\cellcolor[HTML]{C8DFB4}Task} &
  \multicolumn{1}{c|}{\cellcolor[HTML]{E1F1E4}Visual similarity} &
   &
   &
   &
   &
   &
   &
   &
   &
   &
   &
   &
   &
   &
   &
   &
   &
   & 
   &
   \cellcolor[HTML]{E1F1E4}\checkmark 
   \\ \hline
\cellcolor[HTML]{E1F1E4} &
  \multicolumn{1}{c|}{\cellcolor[HTML]{F2E2B8}Stagnation $\textcolor{red}{\textbf{}}$} &
   &
   &
   &
   &
  \cellcolor[HTML]{F2E2B8}\checkmark &
   &
   &
   &
   &
   &
  \cellcolor[HTML]{F2E2B8}\checkmark &
   &
   &
   &
   &
   &
   & 
   \\
\multirow{-2}{*}{\cellcolor[HTML]{F2E2B8}Other} &
  \multicolumn{1}{c|}{\cellcolor[HTML]{F9F1DB}Time factor} &
  \cellcolor[HTML]{F9F1DB}\checkmark &
   &
   &
   &
   &
   &
   &
   &
   &
   &
   &
   &
   &
   &
   &
   &
   & 
   \\  \bottomrule
\multicolumn{2}{c|}{\textbf{Reward}} &
  \cite{chang2023reinforcement} &
  \cite{cai2023business} &
  \cite{khan2022android} &
  \cite{gao2022deep} &
  \cite{cai2022reinforcement} &
  \cite{cai2022automatic} &
  \cite{collins2021deep} &
  \cite{saber2021autonomous} &
  \cite{guo2021sqdroid} &
  \cite{eskonen2020automating} &
  \cite{guo2023effectively} &
  \cite{liu2018reinforcement} &
  \cite{adamo2018reinforcement} &
  \cite{vuong2018reinforcement} &
  \cite{zhang2023automatically} &
  \cite{fan2024can} &
  \cite{puaduraru2024end} &
  \cite{guo2025effectively} &
  \multicolumn{1}{|c}{\textbf{Count}} \\ \midrule
\multicolumn{2}{c|}{\cellcolor[HTML]{D1BAD6}Out of domain $\textcolor{red}{\textbf{}}$} &
   &
   &
   &
  \cellcolor[HTML]{D1BAD6}\checkmark &
  \cellcolor[HTML]{D1BAD6}\checkmark &
   &
  \cellcolor[HTML]{D1BAD6}\checkmark &
   &
   &
   &
   &
   &
   &
   &
   &
   &
  &
  \multicolumn{1}{c|}{} &
  \multicolumn{1}{c}{\cellcolor[HTML]{D1BAD6}{\textbf{10}}} \\ \hline
\cellcolor[HTML]{CCE2EF} &
  \cellcolor[HTML]{89AAD7}New $s$ &
   &
   &
   &
  \cellcolor[HTML]{89AAD7}\checkmark &
  \cellcolor[HTML]{89AAD7}\checkmark &
  \cellcolor[HTML]{89AAD7}\checkmark &
  \cellcolor[HTML]{89AAD7}\checkmark &
   &
   &
  \cellcolor[HTML]{89AAD7}\checkmark &
   &
   &
   &
  \cellcolor[HTML]{89AAD7}\checkmark &
  &
  &
  \cellcolor[HTML]{89AAD7}\checkmark&
  \multicolumn{1}{c|}{} &
  \multicolumn{1}{c}{\cellcolor[HTML]{89AAD7}{\textbf{15}}}\\
\cellcolor[HTML]{CCE2EF} &
  \cellcolor[HTML]{AAC1DC}Frequency &
  \cellcolor[HTML]{AAC1DC}\checkmark &
   &
  \cellcolor[HTML]{AAC1DC}\checkmark &
   &
  \cellcolor[HTML]{AAC1DC}\checkmark &
   &
   &
  \cellcolor[HTML]{AAC1DC}\checkmark &
  \cellcolor[HTML]{AAC1DC}\checkmark &
   &
  \cellcolor[HTML]{AAC1DC}\checkmark&
   &
  \cellcolor[HTML]{AAC1DC}\checkmark &
   &
   &
  {\cellcolor[HTML]{AAC1DC}\checkmark} &
  {\cellcolor[HTML]{AAC1DC}\checkmark} &
  \multicolumn{1}{c|}{}&
  \multicolumn{1}{c}{\cellcolor[HTML]{AAC1DC}{\textbf{15}}} \\
\cellcolor[HTML]{CCE2EF} &
  \cellcolor[HTML]{B9D4E7}$dist(s_{t-1}, s_t)$ &
  \cellcolor[HTML]{B9D4E7}\checkmark &
  \cellcolor[HTML]{B9D4E7}\checkmark &
   &
   &
   &
  \cellcolor[HTML]{B9D4E7}\checkmark &
  \cellcolor[HTML]{B9D4E7}\checkmark &
  \cellcolor[HTML]{B9D4E7}\checkmark &
   &
   &
   &
   &
   &
   &
   &
   &
   &
  \multicolumn{1}{c|}{} &
  \multicolumn{1}{c}{\cellcolor[HTML]{B9D4E7}{\textbf{9}}} \\
\cellcolor[HTML]{CCE2EF} &
  \cellcolor[HTML]{CCE2EF}Potential of $s$ &
  \cellcolor[HTML]{CCE2EF}\checkmark &
   &
   &
   &
   &
   &
   &
  \cellcolor[HTML]{CCE2EF}\checkmark &
   &
   &
   &
   &
   &
   &
   &
   &
   \cellcolor[HTML]{CCE2EF}\checkmark &
  \multicolumn{1}{c|}{} &
  \multicolumn{1}{c}{\cellcolor[HTML]{CCE2EF}{\textbf{6}}} \\
\cellcolor[HTML]{CCE2EF} &
  \cellcolor[HTML]{D7E8F4}Repetitive $a$ $\textcolor{red}{\textbf{}}$ &
   &
   &
   &
   &
   &
  \cellcolor[HTML]{D7E8F4}\checkmark &
   &
   &
   &
   &
   &
   &
   &
   &
  \cellcolor[HTML]{D7E8F4}\checkmark &
  &
  &
  \multicolumn{1}{c|}{} &
  \multicolumn{1}{c}{\cellcolor[HTML]{D7E8F4}{\textbf{2}}} \\
\cellcolor[HTML]{CCE2EF} &
  \cellcolor[HTML]{E3EDF6}Invalid $a$ $\textcolor{red}{\textbf{}}$ &
   &
   &
   &
   &
   &
   &
   &
   &
   &
   &
   &
   &
   &
   &
   &
   &
   &
  \multicolumn{1}{c|}{\cellcolor[HTML]{E3EDF6}{\checkmark}} &
  \multicolumn{1}{c}{\cellcolor[HTML]{E3EDF6}{\textbf{2}}} \\
\multirow{-7}{*}{\cellcolor[HTML]{CCE2EF}\begin{tabular}[c]{@{}c@{}}State/\\ Action/\\ Transition\end{tabular}} &
  \cellcolor[HTML]{EEF4FA}$dist(a_{t-1}, a_t)$ &
  \cellcolor[HTML]{EEF4FA}\checkmark &
   &
   &
   &
   &
   &
   &
   &
   &
   &
   &
   &
   &
   &
   &
   &
   &
  \multicolumn{1}{c|}{} &
  \multicolumn{1}{c}{\cellcolor[HTML]{EEF4FA}{\textbf{1}}} \\ \hline
\cellcolor[HTML]{ACD7CD} &
  \cellcolor[HTML]{ACD7CD}New crash &
   &
   &
   &
  \cellcolor[HTML]{ACD7CD}\checkmark &
   &
   &
   &
   &
   &
   &
   &
   &
   &
   &
   &
   &
  \cellcolor[HTML]{ACD7CD}\checkmark 
   &
  \multicolumn{1}{c|}{} &
  \multicolumn{1}{c}{\cellcolor[HTML]{ACD7CD}{\textbf{7}}} \\
\multirow{-2}{*}{\cellcolor[HTML]{ACD7CD}\begin{tabular}[c]{@{}c@{}}Testing \\ Goal\end{tabular}} &
  \cellcolor[HTML]{D9EDE9}Coverage &
   &
   &
   &
   &
   &
   &
  \cellcolor[HTML]{D9EDE9}\checkmark &
   &
   &
   &
   &
   &
   &
   &
   &
   &
   &
  \multicolumn{1}{c|}{} &
  \multicolumn{1}{c}{\cellcolor[HTML]{D9EDE9}{\textbf{3}}} \\ \hline
\cellcolor[HTML]{C8DFB4} &
  \cellcolor[HTML]{ABCE8E}Function&
   &
   &
   &
   &
   &
   &
   &
   &
   &
   &
  \cellcolor[HTML]{ABCE8E}\checkmark &
   &
   &
   &
  \cellcolor[HTML]{ABCE8E}\checkmark &
  &
  &
  \multicolumn{1}{c|}{} &
  \multicolumn{1}{c}{\cellcolor[HTML]{ABCE8E}{\textbf{3}}} \\
\cellcolor[HTML]{C8DFB4} &
  \cellcolor[HTML]{C8DFB4}Business &
   &
   &
   &
   &
   &
   &
   &
   &
   &
   &
   &
  \cellcolor[HTML]{C8DFB4}\checkmark &
   &
   &
   &
   &
   &
  \multicolumn{1}{c|}{} &
  \multicolumn{1}{c}{\cellcolor[HTML]{C8DFB4}{\textbf{1}}} \\
  \cellcolor[HTML]{C8DFB4} &
  \cellcolor[HTML]{DFECD3}Button groups &
   &
   &
   &
   &
   &
   &
   &
   &
   &
   &
   &
   &
   &
   &
   &
   &
   &
  \multicolumn{1}{c|}{} &
  \multicolumn{1}{c}{\cellcolor[HTML]{DFECD3}{\textbf{1}}} \\
\multirow{-4}{*}{\cellcolor[HTML]{C8DFB4}Task} &
  \cellcolor[HTML]{E1F1E4}Visual similarity &
   &
   &
   &
   &
   &
   &
   &
   &
   &
   &
   &
   &
   &
   &
   &
   &
   &
  \multicolumn{1}{c|}{} &
  \multicolumn{1}{c}{\cellcolor[HTML]{E1F1E4}{\textbf{1}}} \\ \hline
\cellcolor[HTML]{F2E2B8} &
  \cellcolor[HTML]{F2E2B8}Stagnation &
   &
   &
   &
   &
   &
   &
   &
   &
   &
   &
   &
   &
   &
   &
   &
   &
   &
  \multicolumn{1}{c|}{} &
  \multicolumn{1}{c}{\cellcolor[HTML]{F2E2B8}{\textbf{2}}} \\
\multirow{-2}{*}{\cellcolor[HTML]{F2E2B8}Other} &
  \cellcolor[HTML]{F9F1DB}Time factor &
   &
   &
   &
   &
   &
   &
   &
   &
   &
   &
   &
   &
   &
   &
   &
   &
   &
  \multicolumn{1}{c|}{} &
  \multicolumn{1}{c}{\cellcolor[HTML]{F9F1DB}{\textbf{1}}} \\ \bottomrule
\end{tabular}

%% file: content/Functionality.tex
\section{RL for Test Generation (\protect\rev{35} Papers)}
\subsection{Overview}

\rev{Test generation aims to produce inputs that exercise different program behaviors and reveal failures~\cite{edvardsson1999survey}. Recent studies have investigated RL as one approach to generating such inputs.}
In this section, we review \rev{35}
studies that apply RL techniques to test generation.
Based on the \textbf{interaction mode} between the RL agent and the software under test (SUT), we classify existing RL-based test generation approaches into two categories:

\begin{enumerate}

    \item \textbf{Input}: approaches in this category generate a set of \textbf{test inputs} through \textbf{isolated interactions} with the SUT.
    Before executing each test input, the SUT is \textbf{reset} to the same initial state. 
    Thus, for each interaction and test generation, the execution state of the SUT is ensured to be identical.

    \item \textbf{Sequence}: approaches in this category generate a set of \textbf{test sequences} through \textbf{continuous interactions} with the SUT.
    The state of the SUT is \textbf{not reset} between consecutive interactions within each sequence. 
    Thus, when generating a test sequence, the execution state of the SUT may vary throughout the process.

\end{enumerate}

The difference in interaction mode leads to distinct framework designs, particularly in MDP modeling.
Among the collected \rev{35} studies, \rev{20} fall into the \textbf{Input} category and \rev{16} into the \textbf{Sequence} category.
\rev{Notably, Su et al.'s smart-contract fuzzer~\cite{su2022effectively} spans both modes by generating individual transactions as test inputs and organizing them into transaction sequences, and is therefore counted in both categories.}
We further analyze these two categories in~\S\ref{ssec:TG_input} and~\S\ref{ssec:TG_seq}, examining how RL frameworks address test generation challenges under these two modes, including overall workflow, algorithm usage, and MDP modeling.
\rev{As most general GUI exploration studies also fall into the test sequence generation category and have been discussed in~\S\ref{sec:GUI}, the discussion in~\S\ref{ssec:TG_seq} focuses on other application contexts. This includes six game or virtual-reality studies in which RL generates multi-step interaction sequences for coverage, functional, or performance testing~\cite{zheng2019wuji,tufano2022using,ferdous2022towards,de2023exploiting,gordillo2021improving,ferdous2025curiosity}.}
Additionally, since the design principles of reward functions are largely consistent across the two modes, we summarize the commonly adopted reward formulations in~\S\ref{ssec:TG_input_reward}, and discuss the challenges and opportunities in~\S\ref{ssec:TG_challenge}.

\subsection{Interaction Mode: Input (\protect\rev{20} Papers)}
\label{ssec:TG_input}

\subsubsection{Workflow}
\label{sssc:TG_input_workflow}

\begin{figure}[t]
    \centering
    \includegraphics[width=.85\linewidth]{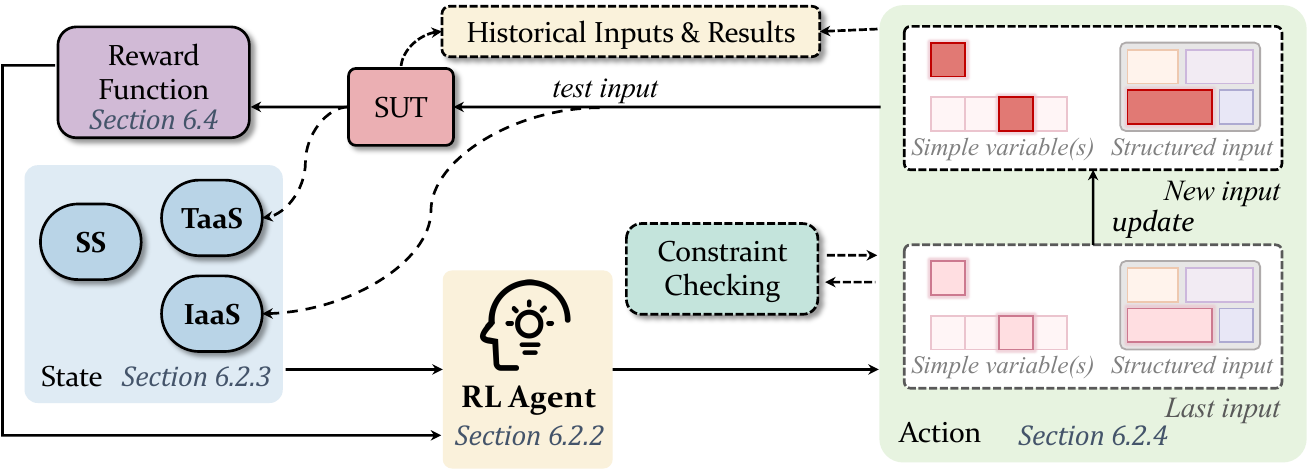}
    \caption{General workflow of test generation in the input interaction mode}
    \label{fig:TG_input_workflow}
\end{figure}

For the input interaction mode, the general workflow is illustrated in Fig.~\ref{fig:TG_input_workflow}.
In this mode, test generation focuses on generating or adjusting the input parameters fed into the SUT.
When the inputs consist of a set of parameters, such as \textit{simple variables} or \textit{structured input} as illustrated in Fig.~\ref{fig:TG_input_workflow}, the RL agent first determines which parameters to modify and subsequently decides how to modify them.
Based on these decisions, a new test input is generated and executed on the SUT.
During execution, historical inputs, execution traces, and corresponding feedback are recorded to capture the interaction between the agent and the environment.
Upon completion, a reward signal is computed according to the testing outcome (e.g., coverage improvement or failure detection) and provided to the RL agent as feedback to optimize its policy in subsequent test generation iterations.

As for what environmental information is given to the RL agent, i.e., the definition of the state, existing studies fall into three representative paradigms, summarized in Table~\ref{tab:ss-iaas-taas} and further elaborated in~\S\ref{ssec:TG_input_state}.
For instance, in the Single-State (SS) paradigm, the state remains fixed throughout the process, making the task equivalent to a multi-armed bandit problem~\cite{scott2021banditfuzz, dunkelau2023performance, eom2024fuzzing}.
In contrast, under Input-as-a-State (IaaS), the previous \rev{or partially generated} test input is treated as the current state for the next iteration~\cite{reddy2020quickly, zhang2021reinforcement, ahmad2020using, chen2018drlgencert, he2015integrating, xie2020fairness,chen2023compiler}\rev{, including token-level generation, request mutation, and transaction-sequence settings~\cite{takerngsaksiri2025pytester,foley2025apirl,su2022effectively}}.
When adopting Target-as-a-State (TaaS), the state is derived from the execution results, and in some cases also incorporates the previous input~\cite{moghadam2021performance, moghadam2021autonomous, kim2018generating}\rev{; coverage information about the current test suite is another such state representation~\cite{zhao2025faultdiagnosis}. MuCoRest similarly represents the state using current code coverage, output coverage, and related execution variables~\cite{nguyen2024mucorest}}.

\input{table/TCG-papers}

Regarding the types of inputs that require RL-based generation, existing studies can be broadly divided into two categories: simple variables and structured input, as detailed in~\S\ref{ssec:TG_input_action}.
In addition,~\S\ref{ssec:TG_input_algo} summarizes the RL algorithms adopted in the collected studies.

\subsubsection{\rev{RL Algorithms}}
\label{ssec:TG_input_algo}

For input-type frameworks modeled as IaaS or TaaS, early works predominantly adopted tabular \rev{Q-learning} due to its simplicity and low computational cost~\cite{he2015integrating,koo2019pyse}. \rev{MuCoRest also adopts tabular Q-learning while using coverage-oriented states~\cite{nguyen2024mucorest}.} As tasks grew in dimensionality and the need to leverage historical experience became essential, policy-gradient and value-based deep RL methods gained prominence, including PPO~\cite{eom2024fuzzing,romdhana2022ifrit}, DQN~\cite{kim2018generating,xie2020fairness}, and DDPG~\cite{zhang2021reinforcement}. Some studies also leveraged multi-agent RL algorithms like Multi-Agent Actor-Critic~\cite{chen2023compiler}. Specifically, for TaaS modeling where the target signal evolves unidirectionally, deep methods with function approximation are preferred, as they generalize from past trajectories to unseen target states and sustain learning under late-emerging rewards~\cite{romdhana2022ifrit}.

For SS modeling, the problem aligns with multi-armed bandits where the environment has a single global state and no state transitions. Algorithm choices center on exploration–exploitation balancing. Existing tools mainly use sampling techniques like  Thompson Sampling~\cite{scott2021banditfuzz,dunkelau2023performance}.

\subsubsection{\rev{State-Space Definition}}
\label{ssec:TG_input_state}

The key distinction between input-type approaches and conventional RL workflows lies in how the state transition of the environment is modeled.
Since the SUT remains unchanged during each interaction, directly treating it as the environment results in a model that deviates from the standard MDP formulation: there is effectively only a single state, and no state transition occurs.
To address this issue, existing studies have proposed several alternative ways to define the state space and construct the RL model.
Specifically, three representative paradigms have been identified and are summarized in Table~\ref{tab:ss-iaas-taas}, which are further explained below.

\textbf{\ding{172} Single State (SS):}
In this paradigm, researchers model the problem as a multi-armed bandit problem, where there exists only a single global state with multiple actions. 
Formally, multi-armed bandits are equivalent to a single-state MDP. 
Therefore, MDP-based algorithms, such as \rev{Q-learning}, can still be applied to multi-armed bandit problems.
However, due to the absence of state transitions inherent in the single-state nature, many specialized algorithms have been developed specifically to address multi-armed bandit problems \cite{kuleshov2014algorithms}.

\textbf{\ding{173} Input as a State (IaaS):}
In this paradigm, researchers will adopt \textbf{MDP} to model the problem. The state definition is the test input generated from previous interaction. For the first interaction, the state may be initialized to a pre-defined value (e.g., blank or zero). The action is commonly defined as a modification operation on test input. The reward of the action is also unstable and exhibit a time decay trend. This is because the definition of the reward function is often related to the testing objective, while the test inputs do not directly reflect the testing objective. As testing progresses, the same $<s, a>$ will be unable to generate more diverse test cases, resulting in a decay of its reward $R(s, a)$.

\textbf{\ding{174} Target as a State (TaaS):}
In this paradigm, the testing process is still formulated as an MDP, where the state represents the testing target, such as the current coverage level or system load.
Compared with IaaS, this formulation exhibits two distinctive characteristics that influence how the agent learns from interactions.

\rev{First, TaaS states often encode an ordered testing objective, such as system load or cumulative coverage. When the objective is to exceed a predefined load threshold, an action that moves the SUT toward that threshold may receive a larger reward~\cite{moghadam2021autonomous}. This ordering informs reward design but does not imply one fixed reward function for all TaaS formulations.}

\begin{figure}[!h]
    \centering
    \includegraphics[width=0.5\linewidth]{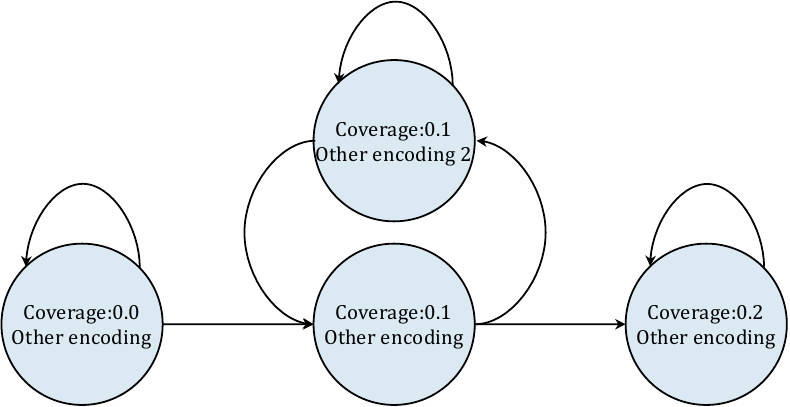}
    \caption{Example of monotonic state transitions}
    \label{fig:UnidirectionalTaaS}
\end{figure}

\rev{Second, when the testing target changes monotonically, the associated state sequence may also be monotonic. For example, if cumulative test coverage is used as the state, the state value does not decrease as additional code is covered~\cite{romdhana2022ifrit}.}
Fig.~\ref{fig:UnidirectionalTaaS} provides an example to illustrate this point.
\rev{Because later coverage levels may correspond to previously unseen states, function approximation can generalize from earlier experience, whereas a purely tabular method must initialize values for each new state~\cite{sutton2018reinforcement}.}

Additionally, \textbf{TaaS can be combined with IaaS} to further construct a state representation containing more information. 
However, the existing literature only includes two papers, and one of the reasons is that the design of the testing task objectives makes the corresponding target results fixed for the same input. 
Nevertheless, the combination of IaaS and TaaS still requires further exploration.

As discussed above, the definition of state varies considerably across SS, IaaS, and TaaS paradigms, leading to different forms of state information extracted from the testing environment.
Since both SS and IaaS derive their state features from the SUT, they share certain commonalities. 
The corresponding state abstraction methods for each paradigm are discussed in the following subsections.

\textit{\textbf{SS and IaaS related Features}}:
Depending on the availability of the source code, the techniques are generally classified into black-box and white-box testing. 
White-box testing enables access to program code and internal execution details, thereby providing richer contextual information and resulting in a distinct state abstraction process compared to its black-box counterpart.
The state abstraction methods discussed below will be applicable to the state definition of the contextual MAB model, as well as serving as additional supplementary information for the IaaS model beyond the current input.

\textbf{\ding{172} Mining Historical Inputs:} Historical test input from previous iterations can convey useful information about the testing process. 
Since code-level and internal state information are inaccessible in black-box testing, leveraging historical inputs becomes a practical alternative. 
However, most existing black-box testing techniques only consider the previous input (i.e., the basic IaaS model). 
For complex input structures, such as certificate inputs \cite{chen2018drlgencert}, historical inputs are further processed and encoded into feature representations of the state.
Only one study\cite{reddy2020quickly} incorporates historical interaction sequences into the state definition. 
Exploring the use of longer historical input sequences remains a promising direction for future research.

\textbf{\ding{173} Static Code Analysis Data (Whitebox Testing Only)}: 
This category of information primarily concerns the structural characteristics of the program, such as its syntax tree. 
For instance, Paduraru et al.~\cite{paduraru2021riverfuzzrl} employ symbolic execution to generate the target addresses for each branch along with their corresponding constraint conditions, thereby abstracting the logical structure of the code.

\textbf{\ding{174} Dynamic Code Analysis Data (Whitebox Testing Only)}: 
This category of information evolves during test execution and primarily reflects runtime coverage characteristics,  such as branch coverage and proximity to target points. 
It may also include historical execution information,
as in Romdhana et al.'s work~\cite{romdhana2022ifrit}, where the state combines the previous execution’s input parameters with the execution frequencies of program branches.

\textit{\textbf{TaaS related features}}:
For TaaS, since the state is defined directly by the testing objectives, the extracted features can be classified into three objective-based categories:

\textbf{\ding{172}  Functional testing}: 
For test objectives concerned with verifying the functional behavior of the SUT, existing frameworks commonly rely on coverage metrics (e.g., branch coverage) to construct the state.

\textbf{\ding{173}  Targeted Testing}: 
For test objectives that aim to cover specific portions of the software (e.g., newly added code), existing studies primarily adopt a TaaS modeling approach, where the state is constructed from target-related information collected during execution.
For example, Romdhana et al. \cite{romdhana2022ifrit} utilize instrumentation methods and include instrumentation coverage information in their state definition. 
Besides, Kim et al. \cite{kim2018generating} consider the difference between the current test case execution path and the predefined target path as the state.

\textbf{\ding{174} Performance Testing}: 
For test objectives that focus on evaluating the performance of the software, existing studies commonly incorporate current system load as part of the state representation.
For example, Moghadam et al. \cite{moghadam2021autonomous} extract system performance information such as response time, CPU utilization, and memory usage as the state.

\begin{tcolorbox}

We categorize the state definition methods reported in the collected studies into \textbf{Single State (SS)}, \textbf{Input-as-a-State (IaaS)}, and \textbf{Target-as-a-State (TaaS)}, and subsequently analyze the specific state representations.
For SS- and IaaS-based studies, state representations primarily incorporate information such as \textbf{historical inputs},\textbf{ static code analysis data}, and \textbf{dynamic code analysis data}. 
In contrast, TaaS-based studies typically define states according to the testing objectives, which can be categorized into three types: \textbf{functional testing}, \textbf{targeted testing}, and \textbf{performance testing}. 
Our analysis reveals a notable research gap in \textbf{effectively utilizing historical sequences} (e.g., interaction or input sequences) for state representation, indicating a promising direction for future work.

\end{tcolorbox}

\subsubsection{\rev{Action-Space Definition}}
\label{ssec:TG_input_action}

For input-type approaches, the complexity of the data structure of the generated test cases affects the specific implementation. 
Therefore, we classify them into the following two categories based on the complexity of the generated data structure:

\begin{itemize}
    \item \textbf{Simple variables:} 
Test cases in this category primarily consist of single values or simple sets of values.
The input variables are largely independent, and a slight change to a single variable typically does not invalidate the test case.
    \item \textbf{Structured input:} 
Test cases in this category require inputs to strictly conform to a complex structure, with highly interdependent variables. 
A slight change to any single variable can render the entire test case invalid.

\end{itemize}

The key distinction between the two categories lies in whether the input must satisfy \textbf{strict structural constraints}.
For example, test cases for functions such as \texttt{max(a, b, ...)} fall into the simple-variable category: 
although correlations among variables may exist, changing any single value rarely invalidates the entire test case, allowing effective and diverse test generation.
In contrast, compiler testing belongs to the structured-input category, as the input program must adhere to strict syntactic rules to compile successfully~\cite{eom2024fuzzing}.
Randomly generating strings leads to a large proportion of test cases failing at the syntax-checking stage, thereby resulting in low-quality test generation.

In test generation process, the testing tool needs to generate various types of inputs, such as boolean values, integers, floating-point numbers, sets and strings.
When RL is adopted, this input-generation step is typically formulated as the agent’s action. 
\rev{For MuCoRest, the action selects an API operation, its parameters, and parameter values to construct an individual API request~\cite{nguyen2024mucorest}.}
However, \textbf{certain characteristics of input parameters} create challenges for defining the action space.

\textbf{\textit{Continuous Value Space Problem.}}
A key difficulty is that parameter domains are often \textbf{infinite or continuous}, which complicates direct action modeling. \rev{Among the surveyed test-generation approaches that generate or mutate input parameters,} seven papers~\cite{ahmad2020using,Corradini2024DeepREST,reddy2020quickly,moghadam2021autonomous,zhang2021reinforcement,kim2018generating,romdhana2022ifrit} explicitly mentioned this challenge.
To address this, existing studies propose three main strategies for defining actions over input parameters: \textbf{discretization}, \textbf{probability distribution}, and \textbf{external resource dependence}.

\input{table/TCG-ActionSamplePapers}

\textbf{\ding{172} Discretization.}
The discretization technique defines a set of discrete and finite modification operators that act on the current input parameter values. 
These modification operators typically include:
1) \textbf{Initialization operator}, which assigns a fixed value to the parameter (e.g., setting it to 0); and
2) \textbf{Modification operator}, which adjusts the parameter based on its current value, such as adding or subtracting a constant.

For numeric input parameters, modification operators used in existing methods are often grouped into three categories: \textbf{small-value addition/subtraction}, \textbf{large-value addition/subtraction}, and \textbf{multiplication/division}. 
The large-value addition/subtraction operators can significantly change the input parameter values, enabling the agent to adjust to suitable inputs more quickly, thereby accelerating convergence and alleviating the issue of getting trapped in local optima. 
Meanwhile, multiplication/division serve as more aggressive operators, significantly altering the input parameter values and allowing them to approximate a continuous range \cite{van2012reinforcement}.

For string-type input parameters, existing methods primarily involve insertion or deletion operations at the beginning or end of the current input string \cite{romdhana2022ifrit}. 
These approaches do not analyze the semantic context within the string and therefore struggle to generate meaningful inputs.
\rev{APIRL similarly discretizes request mutation into a fixed action space of 23 predefined operators, including parameter removal, duplication, type changes, and concrete-value substitutions~\cite{foley2025apirl}.}
Additionally, insertion at random positions or the use of external input sources can help generate semantically meaningful string inputs~\cite{Corradini2024DeepREST}.

The advantage of discretization techniques lies in their ability to consistently generate concrete input parameter values, enabling the agent to converge quickly toward suitable inputs. 
This makes them particularly effective in scenarios that require specific constant values.
However, this approach remains limited in modeling continuous value ranges.
Even with operators such as division introduced to expand the generation range, the method faces the issue of \textbf{producing uneven distributions in initial scenarios} (i.e., unintentionally introducing unexpected and difficult-to-control prior distributions for input parameter values). 
Therefore, researchers may consider further introducing complex operators and other methods to mitigate these issues.

\textbf{\ding{173} Probability Distribution.}
The probability distribution technique defines input parameters using probability distributions, such that the agent does not directly generate a specific input value.
Instead, it generates a probability distribution, from which a specific input value is subsequently selected. 
In this approach, the agent's actions are defined as adjustments to the hyperparameters of the probability distribution, such as the mean and variance of a normal distribution\cite{ahmad2020using,Corradini2024DeepREST}.

The advantage of this approach lies in its ability to \textbf{generate a continuous action space}, model complex variations in input parameters, and explore the action space more flexibly. 
However, there is a gap between producing a probability distribution and selecting based on the probabilities (i.e., the optimal probability distribution does not guarantee that the optimal action is output each time)~\cite{sutton2018reinforcement}.
Consequently, the agent may require extensive learning to generate an effective probability distribution, significantly slowing convergence. 
This issue is particularly pronounced when specific constant values are required, as a continuous action space may necessitate additional training iterations to identify suitable inputs~\cite{sutton2018reinforcement}.

\textbf{\ding{174} {External Sources.}}
This approach relies on external sources to generate inputs, while the RL agent only learns how to select the most suitable external source. For instance, in the work by Corradini et al. \cite{Corradini2024DeepREST}, the input sources for their parameters can be categorized into four types: example values in specification, randomly generated valid values, external knowledge (LLM generated parameters), and values extracted from historical interactions (i.e., request-response bodies). \rev{MuCoRest reuses ARAT-RL's value-source selection when constructing REST API calls~\cite{nguyen2024mucorest}.}

The advantage of this approach is that it can utilize or extend existing mature input generation methods, enabling the RL agent to dynamically select the most appropriate method to generate high-quality inputs. 
Alternative methods, such as large language models, may also serve as potential input sources~\cite{Corradini2024DeepREST}. 
However, because of the gap between the agent's selection and the final generated input parameters, the agent may require a longer time to learn. 
In the design phase, different sources should exhibit significant characteristics and differences, facilitating faster learning of their characteristics and thereby accelerating overall convergence.

\textbf{\textit{Value Restriction Problem.}}
Another characteristic is that the parameter values often have restrictions, known as the \textbf{Value Restriction Problem}. 
Depending on the parameter types and testing scenarios, the complexity of the value restriction rules varies. 
Ensuring the validity of generated inputs remains challenging. Without effective constraint handling, the testing process may generate many similar, trivially invalid inputs, reducing testing efficiency.

For the simple variables type, handling input restrictions is often straightforward: the framework can restrict the action space of critical states in advance or check the generated test inputs after action execution to ensure the legality of the input parameters. 

In contrast, for the structured input type, the highly complex restrictions on input data complicate the action definition and output checking. 
For instance, when generating test inputs for compilers, using the discretization approach to define actions and employing traditional string insertion/modification as operators makes it nearly impossible to generate syntactically valid code snippets based on a single action. 
As a result, subsequent checking methods become ineffective~\cite{chen2018drlgencert}.

Therefore, studies for structured input types often utilize \textbf{Template-based Generation methods}. 
It obtains templates for test case inputs from external sources in advance, while the RL agent focuses on selecting the appropriate template, choosing the parts to modify from the template and modifying the selected parts. 
For example, in the methods proposed by He et al.~\cite{he2015integrating} and Chen et al.~\cite{chen2018drlgencert}, the RL agent predefined a finite set of actions to modify parts of the test cases to ensure the legality of the final output.

\begin{tcolorbox}

We identified two key challenges in action definition: \textbf{1) input parameters are often continuous or infinite}, and \textbf{2) many input parameters have validity constraints}. To address the first challenge, researchers primarily employ three methods: \textbf{discretization (\rev{eight studies}), probability distribution (\rev{two studies}), external sources (\rev{two studies})}.
However, for structured inputs with more complex constraints, existing studies typically rely on \textbf{template-based generation methods}. 

\end{tcolorbox}

\subsection{Interaction Mode: Sequence (\protect\rev{16} Papers)}
\label{ssec:TG_seq}

\subsubsection{Workflow}
\label{ssec:TG_seq_workflow}

For the sequence interaction mode, since its MDP modeling approaches vary across tasks, we further classify collected studies based on their target testing tasks.
In other sections, we discuss several tasks commonly modeled using sequence-based techniques, such as GUI testing (\S\ref{ssec:GUI_workflow}) and robustness testing (\S\ref{ssec:cps_workflow}). 
\rev{The studies focusing on other test scenarios are addressed in this section. For game and virtual-reality testing, the generated sequence consists of consecutive gameplay or navigation actions through which the agent explores the software under test and pursues the corresponding coverage or testing objective.}
The general workflow of sequence-based test generation 
closely follows the standard RL process: the state of the SUT serves as the environment, and the environment evolves through its interaction with the agent.

\subsubsection{\rev{RL Algorithms}}

\rev{Most studies rely on bandit-based algorithms or basic Q-learning because they are comparatively simple to implement and train}~\cite{turker2024accelerating, turker2021efficient, reichstaller2016risk, kim2023adaptive,veanes2006online, borgarelli2024reward}.
In contrast, deep learning-based methods have become more common after 2022. 
Su et al.~\cite{su2022effectively} adopt DQN and introduce recurrence by replacing a linear layer with a recurrent LSTM, which is called DRQN~\cite{hausknecht2015deep}. 
Shu et al.~\cite{shu2023boosting} adopt Dueling DQN~\cite{wang2016dueling}, which uses a non-sequential architecture where the Q-network is decomposed into two sub-networks. 
Additionally, Corradini et al.~\cite{Corradini2024DeepREST} apply PPO.
\rev{The game and virtual-reality studies further use A2C~\cite{zheng2019wuji}, PPO~\cite{de2023exploiting,gordillo2021improving}, and Q-learning~\cite{ferdous2022towards,ferdous2025curiosity}, while RELINE evaluates DQN and the cross-entropy method~\cite{tufano2022using}.}
Given the diversity of tasks across the \rev{16} collected papers, RL algorithms are typically selected on a case-by-case basis to match the specific problem setting.

\subsubsection{\rev{State-Space Definition}}
\label{sssc:TG_seq_state}

State definition in sequence-based test generation depends on how much internal state information the SUT exposes to the tester. 
Accordingly, existing approaches fall into two categories:

\textbf{\ding{172} Model-informed state definition.} 
When the SUT exposes a formal state model (e.g., an FSM), the RL agent (or testing tool) can directly read the current model state and treat it as the environmental state. 
Moreover, the entire state-machine information can be incorporated into the environmental representation to enhance the tool's ability to generalize across different programs.
This setting naturally aligns with model-based testing scenarios; for example, Turker et al.~\cite{turker2024accelerating} optimize FSM-based testing using RL techniques.

\textbf{\ding{173} Observation-driven state definition.} 
When the SUT does not expose an internal state model, the agent must define the state by abstracting patterns from the SUT’s observable status. 
Since different system categories expose different types of observations, the concrete definition method is inherently task-dependent.
\rev{The game and virtual-reality studies illustrate this variation within observation-driven state definitions. Wuji represents game status using selected physical and gameplay features~\cite{zheng2019wuji}; RLbT and cMarlTest describe observable entities and their attributes~\cite{ferdous2022towards,ferdous2025curiosity}; and other studies combine ray-based, visual, and physical observations for 3D or virtual-reality environments~\cite{tufano2022using,de2023exploiting,gordillo2021improving}.}

Additionally, some studies adopting observation-driven state definitions record the agent's action and the corresponding system status, forming a \textbf{history sequence} that is incorporated into the state.
For example, Su et al~\cite{su2022effectively} encode execution history to capture the evolving status of the tested smart contract.
Since such history sequences grow throughout testing, effectively handling their variable length remains an open problem that has not been thoroughly examined in existing work.

\subsubsection{\rev{Action-Space Definition}}

The definition of actions is highly dependent on task modeling, which results in different tasks having distinct action spaces. For instance, in the context of smart contract security testing, Su et al. modeled the task as generating function call chains to identify vulnerabilities in the system. Consequently, actions were defined as selecting the next function to generate in the chain~\cite{su2022effectively}. In contrast, for Web API testing, Corradini et al. modeled the task as generating HTTP request chains for the system, where actions were defined as selecting the next request to send to the system~\cite{Corradini2024DeepREST}. 
\rev{The same task dependence appears in game and virtual-reality testing: actions may be low-level discrete or continuous controls~\cite{zheng2019wuji,tufano2022using,de2023exploiting,gordillo2021improving}, or higher-level interactions with observable and reachable game entities~\cite{ferdous2022towards,ferdous2025curiosity}. In both cases, consecutive actions form the generated test sequence.}

\subsection{Design of Reward Functions}
\label{ssec:TG_input_reward}

In RL-based test generation, designing reward functions is closely aligned with the testing objectives.
The underlying motivations behind these reward designs often exhibit common patterns. 
The collected studies generally design reward functions under two main categories:

\ding{172} \textbf{Coverage-related Reward.} 
Reward functions in this category are designed based on test coverage, under the intuition that increasing coverage improves the likelihood of detecting new faults.
Coverage-related rewards can be further divided into two subtypes:

\begin{itemize}
    \item 
\textbf{Code coverage metrics} are widely used in various forms.
For instance, global coverage, branch coverage, changes in coverage~\cite{paduraru2021riverfuzzrl}, and coverage of target program points~\cite{romdhana2022ifrit} are commonly considered.

    \item 
\textbf{Novelty-based rewards} are also widely used, capturing the novelty of generated test cases, of states or state transitions, and of the SUT status~\cite{reddy2020quickly,Corradini2024DeepREST, borgarelli2024reward}.
\rev{MuCoRest combines rewards for code-coverage gains, output uniqueness, and newly discovered API failures~\cite{nguyen2024mucorest}.}
When a state is visited more frequently ($k$ times), the reward is typically set to $\frac{1}{k}$ or $\frac{1}{\sqrt{k}}$~\cite{borgarelli2024reward}.
\rev{Game-testing approaches likewise use curiosity or transition novelty to reward unexplored positions, areas, or entity configurations~\cite{gordillo2021improving,ferdous2022towards,ferdous2025curiosity}.}

\end{itemize}

\ding{173} \textbf{Oracle-related Reward.} 
Reward functions in this category are designed based on the results of the test oracles, reflecting the correctness or expected behavior of the SUT.
Depending on the testing purposes, we discuss them separately for \textbf{functional testing} and \textbf{performance testing}.

\begin{itemize}
    \item 
\textbf{Test oracles for functional testing} are used to determine whether logical failures exist in the SUT. 
Accordingly, approaches in this category typically reward the agent upon detecting such failures.
For instance, positive rewards may be assigned when system failures are detected. 
Additionally, user-defined assertions or differential testing are also employed for bug detection and corresponding reward assignment~\cite{kim2023adaptive,chen2018drlgencert}. 

    \item 
\textbf{Test oracles for performance testing}  are used to evaluate whether performance metrics (e.g., response speed) meet specified expectations. 
Accordingly, test generation in RL-based performance testing typically rewards the agent when the SUT violates these performance constraints. 
For instance, some studies assign rewards when the generated test input causes the SUT's response time to exceed expected thresholds~\cite{moghadam2021autonomous,ahmad2020using}. 
\rev{RELINE applies the same principle to gameplay sequences by rewarding executions that reduce the game's frame rate~\cite{tufano2022using}.}
\end{itemize}

Among the collected studies, even for the same testing task, reward functions may vary due to different considerations. 
This divergence is common when different reward categories outlined above are adopted.
For instance, both Corradini et al. ~\cite{Corradini2024DeepREST} and Kim et al.~\cite{kim2023adaptive} target generating request parameters for RESTful API testing. 
Kim et al.~\cite{kim2023adaptive} reward the agent when SUT responds with a failure, which falls under oracle-related rewards, as the objective is to encourage inputs that trigger system failures.
In contrast, Corradini et al.~\cite{Corradini2024DeepREST} reward successful responses (HTTP code 200). 
This design aligns with coverage-related rewards: as stated by the authors, a successful response indicates that the SUT transitions to another state. 
Thus, rewarding successful responses encourages the agent to generate more meaningful inputs and achieve broader state coverage of the SUT.

This example illustrates that different reward function designs may each have their own advantages and disadvantages: emphasizing one objective may cause others to be overlooked.
A common strategy is to combine the novelty-based and the oracle-related rewards, such as rewarding only novel inputs that trigger failures or only novel failing executions. 
Such hybrid designs are frequently applied in performance testing scenarios~\cite{ahmad2020using}. 
However, these combinations can still suffer from issues such as reward sparsity.
Existing studies have paid limited attention to this contradiction. 
Future studies could further evaluate different reward functions to understand the characteristics and distribution of rewards under various designs, thereby identifying effective reward-design principles.

\begin{tcolorbox}
We summarized two main approaches to designing reward functions: \textbf{coverage-related rewards} and \textbf{oracle-related rewards}. Coverage-related rewards aim to \textbf{encourage exploration and coverage}, typically based on metrics such as \textbf{code coverage and novelty}. 
Oracle-related rewards directly \textbf{target specific testing objectives}, with implementations depending on the testing goals (e.g. rewarding the discovery of failures or the occurrence of performance degradations).

We also found that \textbf{coverage-related and oracle-related rewards can sometimes conflict}, and that simply combining them may lead to \textbf{reward sparsity}. 
This issue remains underexplored, indicating that further research is needed to \textbf{better understand the effects and design principles of reward functions}.
\end{tcolorbox}

\subsection{Challenges and Opportunities}
\label{ssec:TG_challenge}

Building on the above analysis, we discuss future directions across three dimensions: Modeling Techniques, Action Definition, and Reward Function Design. We highlight concrete challenges and outline opportunities that are both technically grounded and practically relevant.

\textbf{Modeling Techniques.}
There remains substantial room to refine how states are defined and exploited across Single State (SS), Input as a State (IaaS), and Target as a State (TaaS) paradigms (Table~\ref{tab:ss-iaas-taas}).

For SS, most studies adopt the simplest multi-armed bandit (MAB) abstraction, while more advanced modeling techniques remain unexplored. Yet many Test Generation objectives, such as maximizing coverage, induce rewards that drift over time and affect all arms simultaneously. This makes the process non-stationary and aligns more closely with \textbf{Restless Bandits} \cite{nino2023markovian}, a perspective missing in current work. Furthermore, even if the SUT state does not evolve, the SUT’s intrinsic characteristics provide useful side information that supports transferability. In such cases, the problem is more aptly treated as \textbf{contextual MAB}, where the agent evaluates each $(s,a)$ pair rather than only action $a$, thereby motivating algorithms distinct from standard MAB \cite{zhou2015survey}.

For TaaS, monotone state transitions are common due to target accumulation or depletion. Deep RL methods have been explored, but it remains unclear how different feature extractors, representation choices, and exploration strategies influence the efficiency of generating high-value tests. Systematic comparisons and ablations are needed to identify which components drive performance under realistic constraints.

For IaaS and TaaS, combining inputs and targets into a mixed state can yield richer representations. Existing literature has only sparse evidence, partly because many testing objectives fix target results for the same input, which dampens the apparent benefit of mixing. Nonetheless, the \textbf{combination of IaaS and TaaS} still merits deeper investigation, especially when the target evolves under interaction. A promising opportunity is to \textbf{effectively utilize historical sequences} (e.g., interaction logs and input trajectories) to construct temporal state encodings that capture dependencies and enable better credit assignment. Sequence models and attention mechanisms can be used to compress long histories while retaining salient structure.

\textbf{Action Definition.}
Two primary challenges recur across existing studies: the \textit{Continuous Value Space Problem} and the \textit{Value Restriction Problem}. While various discretization, parameterization, and constraint-handling strategies have been proposed, their adaptability to diverse test generation tasks is not yet well understood. There is an opportunity to benchmark and layer solutions, for example by coupling adaptive discretization with learned constraint projections to maintain validity while preserving expressivity. Recent advances in reinforcement learning, such as adaptive discretization and model-based control for complex action spaces \cite{sinclair2020adaptivediscretizationmodelbasedreinforcement}, offer additional pathways. Researchers may consider introducing other operators to mitigate action space explosion, enforce structural validity, and improve sample efficiency.

\textbf{Reward Function Design.}
Reward shaping is central to efficient learning. Current designs mainly follow two paradigms: \textbf{coverage-related rewards} and \textbf{oracle-related rewards}. The first challenge is \textbf{conflict} between these paradigms, as optimizing for coverage may diverge from oracle fidelity or defect detection. This calls for principled multi-objective formulations, dynamic weighting schemes, or constrained optimization with actionable trade-off diagnostics. The second challenge is \textbf{sparse rewards}, which hinder exploration and result in slowed learning. Opportunities include leveraging curriculum design, potential-based shaping that preserves optimality, and auxiliary signals derived from target dynamics or predictive uncertainty. There is also room to study reward distributions specific to test case generation, quantify sparsity, and design feedback mechanisms that steer agents toward informative regions without biasing final outcomes.

%% file: table/TCG-papers.tex
\begin{table}[t]
\caption{Summary of SS, IaaS, and TaaS paradigms and their related papers.}
\centering
\resizebox{0.9\textwidth}{!}{
\begin{tabular}{p{2.5cm} p{7.6cm} p{2.4cm}}
\toprule
\textbf{Paradigm} & \textbf{Definition} & \textbf{Papers} \\
\midrule
Single State (SS) &
The problem is modeled as a multi armed bandit that is equivalent in form to a single state MDP, so MDP based methods can still be used. &
\cite{scott2021banditfuzz, dunkelau2023performance, eom2024fuzzing} \\
\hline
Input as a State (IaaS) &
The environment is an MDP where the state is the current test input produced by the previous interaction. &
\cite{reddy2020quickly, zhang2021reinforcement, ahmad2020using, chen2018drlgencert, he2015integrating, xie2020fairness,chen2023compiler}, \rev{\cite{takerngsaksiri2025pytester,foley2025apirl,su2022effectively}} \\
\hline
Target as a State (TaaS) &
The environment is an MDP where the state encodes the testing target, for example coverage or system load.&
\cite{moghadam2021performance, moghadam2021autonomous, kim2018generating}, \rev{\cite{zhao2025faultdiagnosis,nguyen2024mucorest}} \\
\hline
Mixed & The combination of the above state definition. & \cite{romdhana2022ifrit, koo2019pyse} \\
\bottomrule
\end{tabular}}
\label{tab:ss-iaas-taas}
\end{table}

%% file: table/TCG-ActionSamplePapers.tex
\begin{table}[t]
\caption{Summary of Solutions to Continuous Value Space Problem.}
\centering
\resizebox{0.9\textwidth}{!}{
\begin{tabular}{p{2.5cm} p{7.6cm} p{2.4cm}}
\toprule
\textbf{Paradigm} & \textbf{Definition} & \textbf{Papers} \\
\midrule
Discretization &
Discretization converts continuous parameters into a finite set of predefined modification actions. &
\cite{moghadam2021performance,reddy2020quickly,moghadam2021autonomous,romdhana2022ifrit,zhang2021reinforcement,kim2018generating,xie2020fairness}\rev{, \cite{foley2025apirl}} \\
\hline
Probability Distribution &
Probability-distribution methods let the agent adjust a distribution’s parameters and sample concrete input values from it. &
\cite{ahmad2020using,Corradini2024DeepREST} \\
\hline
External Sources &
External-source methods let the agent pick among predefined external generators to obtain concrete input parameters. &
\cite{Corradini2024DeepREST}\rev{, \cite{nguyen2024mucorest}} \\
\bottomrule
\end{tabular}}
\label{tab:tcg-input-action}
\end{table}




%% file: content/TCP_v2.tex
\section{RL for Test Case Prioritization (\protect\rev{17} Papers)}

\subsection{Overview}

In continuous integration (CI), testing is required after every program update.
However, due to limited time and computational resources~\cite{li2021weighted}, it is often infeasible to execute all test cases after each program update. 
Consequently, researchers aim to determine which test cases should be executed first based on various factors, a task known as\textbf{ Test Case Prioritization (TCP)}.

\begin{definition}
Let $\mathcal{T}_i=\{\mathcal{TC}_1,\mathcal{TC}_2,...,\mathcal{TC}_n\}$ denote the candidate test suite at the $i$th CI cycle, which contains all available test cases for execution in that cycle.
The candidate test suite $\mathcal{T}_i$ may vary in different cycles, as new test cases can be added and obsolete ones can be removed.
\end{definition}

\begin{definition}
Let $\mathcal{TS}_i=(\mathcal{TC}'_1, \mathcal{TC}'_2, ... ,\mathcal{TC}'_n)$ be an \textbf{ordered permutation} of the test suite $\mathcal{T}_i$, representing the execution order of test cases at the cycle $i$.
In practice, due to limited time and resources, only the first $m$ test cases ($m < n$) in $\mathcal{TS}_i$ may be executed, while the remaining ones may not be run in that cycle.
\end{definition}

The goal of TCP is to predict an optimal permutation $\mathcal{TS}^*_i$ of the candidate test suite $\mathcal{T}_i$.
Typically, ``optimal'' means that the prioritized sequence can detect as many faults as possible in the shortest time~\cite{spieker2017reinforcement}.
In addition, many studies have used explicit functions to evaluate the performance of a prioritization, like Normalized Average Percentage of Faults Detected~(NAPFD)~\cite{spieker2017reinforcement,yang2020systematic,yang2023sparse}. 

The TCP task is challenging due to the large number of test cases, complex dependencies, and the dynamic nature of software updates.
To address these challenges, early traditional methods, as noted by Li et al.~\cite{zheng2007survey}, included manual operations, greedy algorithms, hill climbing, and genetic algorithms.
However, these methods often struggle to adapt to continuously evolving software environments.
\rev{Recent studies have investigated RL for learning TCP policies from test-case features and execution feedback. We identified 17 papers that apply RL to TCP.}

According to Bagherzadeh et al.~\cite{bagherzadeh2021reinforcement}, learning-to-rank models can generally be grouped into three categories:

\begin{itemize}
    \item \textbf{Pointwise} ranking approach uses a prediction model to independently provide a relevance score for each document (here, a test case $\mathcal{TC}$) and ranks them by sorting these scores.
    
    \item \textbf{Pairwise} ranking approach orders a pair of test cases at a time and uses all ordered pairs to determine an optimal ranking of all test cases.
    
    \item \textbf{Listwise} ranking approach considers the entire list of test cases (i.e., $\mathcal{TS}$) at once and assigns a rank to each test case relative to other test cases.
\end{itemize}

As shown in Table~\ref{tab:tcp_framwork}, \rev{76.5\% (=13/17)} of the existing studies on RL for TCP adopt the pointwise model as the primary ranking approach.
In contrast, the listwise model has been explored in \rev{17.6\% (=3/17)} of the studies, while the pairwise model appears in \rev{11.8\% (=2/17)} of the current literature.
\rev{TripRL~\cite{gu2025scalable} operates on the test suite as a whole but follows sequential subset selection rather than producing a pointwise, pairwise, or listwise ranking.}
Among these studies, the work from Bagherzadeh et al.~\cite{bagherzadeh2021reinforcement} provides the most comprehensive investigation of all three ranking models.

As summarized in Table~\ref{tab:tcp_framwork}, some studies employ common RL frameworks, directly applying canonical algorithms such as DQN, A2C, and PPO~\cite{bagherzadeh2021reinforcement,qian2025reinforcement,shankar2024improved,gu2025scalable}.
However, the \textsc{Retecs} work~\cite{spieker2017reinforcement} builds upon the RL paradigm while designing a custom agent rather than following a standard algorithmic pipeline, and its framework has been widely adopted in subsequent studies~\cite{wu2019time,shi2020reinforcement,yang2020systematic, yang2021adaptive,cao2021historical,li2021weighted,chen2022focus,yang2023sparse, liu2023self, bertolino2020learning}.
The detailed policy design and learning process will be discussed in Section~\ref{ssec:TCP_alg}.

\begin{table}[t]
    \centering
    \caption{Reinforcement learning for test case prioritization}
    \label{tab:tcp_framwork}
    \resizebox{\textwidth}{!}{\input{table/tcp_framwork}}
\end{table}

In the following, we first present a general workflow of RL for TCP in~\S\ref{ssec:TCP_workflow}, then introduce RL algorithms or policy applied in existing studies in~\S\ref{ssec:TCP_alg}, and discuss the definitions of state and action in~\S\ref{ssec:TCP_state_action}. 
The design of reward function, which is a key research focus, is described in detail in~\S\ref{ssec:TCP_reward}. 
Finally, we highlight the main challenges and opportunities in this research direction (~\S\ref{ssec:TCP_challenge}).

\subsection{Workflow}
\label{ssec:TCP_workflow}

\begin{figure}[!t]
   \begin{subfigure}[t]{0.48\textwidth}
     \centering
     \includegraphics[width=\linewidth]{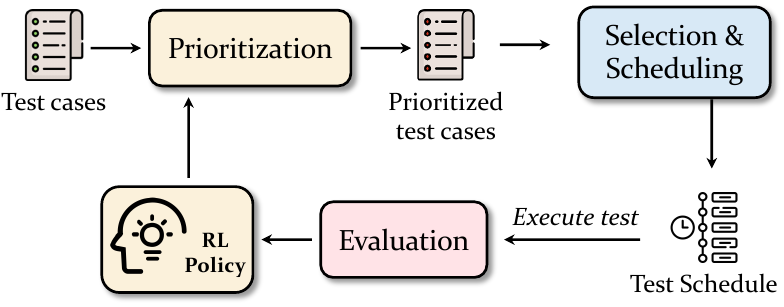}
     \caption{Online model-free learning workflow~\cite{spieker2017reinforcement}}\label{fig:TCP_workflow_online}
   \end{subfigure}\hfill
   \begin{subfigure}[t]{0.48\textwidth}
     \centering
     \includegraphics[width=\linewidth]{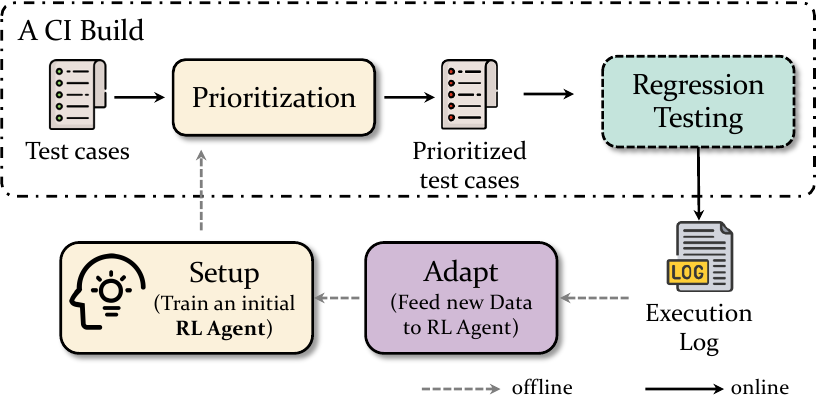}
     \caption{Decoupled workflow with offline training and online inference~\cite{bagherzadeh2021reinforcement}}\label{fig:TCP_workflow_offline}
   \end{subfigure}
     \caption{Two representative workflows of RL-based TCP}\label{fig:TCP_workflow}
   
\end{figure}

In the collected studies, we observed two representative workflows for RL-based TCP, which differ in how RL training and execution are organized.

As shown in Fig.~\ref{fig:TCP_workflow_online}, \textsc{Retecs}~\cite{spieker2017reinforcement}, a representative piece of work, adopts a model-free online learning workflow, where the agent continuously updates its policy during the prioritization process. 
Each test case is prioritized individually. After all test cases have been prioritized, a schedule is created from the most important test cases, which is then executed and evaluated.

In contrast, as shown in Fig.~\ref{fig:TCP_workflow_offline}, Bagherzadeh et al.~\cite{bagherzadeh2021reinforcement} propose a decoupled workflow that separates RL training from execution in real CI environments. 
Their framework integrates offline training using historical data, online inference during actual test scheduling, and offline adaptation for periodic model updates.

\subsection{\rev{RL Algorithms}}
\label{ssec:TCP_alg}

Bagherzadeh et al.~\cite{bagherzadeh2021reinforcement} conduct a comprehensive investigation of RL-based test case prioritization in a CI context, applying ten RL algorithms with three different ranking models as listed in Table~\ref{tab:tcp_framwork}.
\rev{In their experiments, the pairwise-ACER~\cite{wang2016sample} combination achieved the best average performance among the evaluated configurations.}
\rev{Besides, DeepRP~\cite{shankar2024improved} explicitly adopts DQN.}
\rev{Among the two additional studies, Schwendner et al.~\cite{schwendner2025practical} extend the \textsc{Retecs} line with a pointwise DQN agent, lightweight language-agnostic features, and pipeline-specific reward functions, whereas TripRL~\cite{gu2025scalable} uses maskable PPO to construct a reduced test suite through sequential selection.}

As mentioned above, \textsc{Retecs}~\cite{spieker2017reinforcement} builds upon the RL paradigm that defines the policy as an approximated function mapping a state (a test case $\mathcal{TC}$) to an action (a priority).
Two types of function approximators are designed: a tabular-based and a network-based one.
The tabular-based approximator consists of two tables: one tracking how frequently each action is chosen for a given state, and the other storing the average received reward for these actions.
Later, the framework replaces this tabular approximator with a neural network–based one, allowing the learned policy to generalize beyond the observed state–action pairs.

Following \textsc{Retecs}, many subsequent studies build upon its framework and adopt the network-based agent architecture, focusing primarily on refining reward design.
In addition, Liu et al.~\cite{liu2023self} further improve the agent network structure by incorporating a self-attention mechanism, where test suite $\mathcal{T}$ features are first processed through a self-attention layer to obtain enhanced representations before being passed to subsequent neural network layers.

\subsection{\rev{State and Action Definitions}}
\label{ssec:TCP_state_action}

By treating TCP as a ranking problem, the interaction details can be defined based on the ranking models. 
Therefore, we introduce the definitions of state and action under the three ranking models.

\subsubsection{Pointwise}
\label{ssec:TCP_stat_action_point}

As mentioned above, the pointwise ranking model assigns a priority to each test case $\mathcal{TC}$ independently.
For example, in \textsc{Retecs}~\cite{spieker2017reinforcement}, the state represents a single $\mathcal{TC}$’s metadata, consisting of the $\mathcal{TC}$’s estimated execution time, the time it was last executed, and previous test execution results.
The action is the priority of the $\mathcal{TC}$ for the current CI cycle.
Depending on the agent type, the priority may be \textit{discrete} (tabular-based agent, e.g., levels 1–25) or \textit{continuous} (network-based agent), with continuous values providing finer-grained prioritization.

\subsubsection{Pairwise}
\label{ssec:TCP_stat_action_pair}

The pairwise ranking model considers a pair of test cases at each step, so the state is a pair of test case feature records~\cite{bagherzadeh2021reinforcement, qian2025reinforcement}.
Accordingly, action space is simply $\{0,1\}$, indicating the order of the pair, which is much simpler than those of both pointwise and listwise models.

\subsubsection{Listwise}
\label{ssec:TCP_stat_action_list}

In DeepRP~\cite{shankar2024improved}, RLTCP~\cite{nguyen2021rltcp}, and the listwise solution of Bagherzadeh et al.~\cite{bagherzadeh2021reinforcement}, each permutation $\mathcal{TS}$ is treated as a distinct state, yielding a state space of size $N!$ for $N$ test cases.
Accordingly, an action triggers a transition from one $\mathcal{TS}$ to another.
Bagherzadeh et al.~\cite{bagherzadeh2021reinforcement} highlight that the fully listwise action, such as outputting a complete rank vector, scales linearly with the number of $\mathcal{TC}$s and quickly becomes infeasible for existing RL algorithms. 
As an alternative, the action space of the listwise ranking could be formulated as a vector of discrete or continuous values, each of which represents the rank of a test case, allowing the agent to assign ranks to all test cases in one step.
\subsubsection{\rev{Sequential Selection}}
\rev{TripRL~\cite{gu2025scalable} performs suite-level sequential selection rather than assigning a complete ranking. Its state represents the current partial $\mathcal{TS}$ and the remaining statement/fault coverage through an aggregated bipartite-graph embedding, and each action selects the next $\mathcal{TC}$ for inclusion in the reduced $\mathcal{TS}$.}

\subsection{Design of Reward Functions}

\label{ssec:TCP_reward}

\begin{table}[t]
    \centering
    \caption{Categorization of reward function designs in RL-based test case prioritization}
    \label{tab:tcp_reward}
    \resizebox{\textwidth}{!}{\input{table/tcp_reward}}
\end{table}

In RL-based test case prioritization, a positive reward encourages a test case $\mathcal{TC}$ to be given a higher priority in the current testing cycle, meaning it is more likely to be executed earlier.
Common reward designs consider different aspects as summarized in Table~\ref{tab:tcp_reward}.
\rev{For test-suite minimization, TripRL uses a selection-specific reward that favors smaller partial suites and test cases that newly cover more statement and fault nodes. Table~\ref{tab:tcp_reward} includes this reward under a dedicated selection-specific category~\cite{gu2025scalable}.}

\ding{172} \textbf{Failure-based rewards} 
\rev{Failure-based rewards are the most frequently used category in the surveyed TCP studies: 10 of the 17 papers (58.8\%) include at least one such reward. We group these rewards by the level at which failure feedback is assigned: cycle, test case, or test step.}

\begin{itemize}
    \item 
\textbf{Cycle failure reward:} The cycle failure reward is assigned to all $\mathcal{TC}$s executed within a testing cycle, and each $\mathcal{TC}$ receives the same reward value. 
For a given cycle, the agent computes this reward as the total number of failed test cases \cite{spieker2017reinforcement}. 

    \item 
\textbf{Test case failure reward:} The test case failure reward is assigned to individual $\mathcal{TC}$s based on whether they fail or not~\cite{spieker2017reinforcement,yang2020systematic,nguyen2021rltcp,yang2023sparse,liu2023self, bagherzadeh2021reinforcement, bertolino2020learning, qian2025reinforcement}\rev{, including pipeline-aware rewards for failures or relevant result transitions~\cite{schwendner2025practical}}. 
For example, a failing test case receives a reward of 1, while a passing test case receives 0. 

    \item 
\textbf{Test step failure reward:} 
In certain scenarios, a test case is composed of multiple test steps.
In such settings, failure-based rewards can be refined to the test-step level.
Test steps may be shared across different test cases, allowing the agent to capture cross-case correlations. 
A positive reward is assigned to the failed step and to all preceding steps of a failing test case, reflecting their contribution to the failure. 
The priority value of a test case is then computed by aggregating the rewards of all its constituent steps~\cite{nguyen2021rltcp, shankar2024improved}.

\end{itemize}

\ding{173} \textbf{Order-based rewards} evaluate how closely the agent’s predicted ordering aligns with the actual ordering and assign rewards to test cases individually.
After test execution, an actual priority order can be derived from the observed outcomes.
Specifically, test cases placed  too early that perform poorly receive negative rewards, whereas those placed too late that perform favorably receive positive rewards.
Additionally, some approaches quantify the extent of incorrect predictions to assign rewards at varying scales~\cite{spieker2017reinforcement,nguyen2021rltcp, bagherzadeh2021reinforcement, qian2025reinforcement}\rev{, while CostRank combines rank position with failure and execution-cost information~\cite{schwendner2025practical}}. 

\ding{174} \textbf{Multi-cycle rewards} are assigned to a $\mathcal{TC}$ based on its execution results across multiple testing cycles. 
More recent cycles are typically assigned greater weights than earlier cycles, reflecting the intuition that recent performance better predicts the $\mathcal{TC}$’s current effectiveness.

A common implementation is the \textbf{Average Percentage of Historical Failure (APHF)}, which assigns linearly increasing weights $1,2,3,\dots,q$ to a test case across its $q$ executions. 
Variations include \textit{time window}, which restricts the considered history to the $w$ most recent cycles, where $w$ is a fixed or variable small number. 
Other variations modify the weight function, for example, changing the linear increase to quadratic or exponential growth across all historical cycles~\cite{yang2020systematic,yang2023sparse,liu2023self,li2021weighted,wu2019time,yang2021adaptive,shi2020reinforcement}.

\ding{175} \textbf{Test case-specific rewards} are derived from features of individual test cases extracted from multiple cycles.

\begin{itemize}
\item \textbf{Execution time reward:} 
Test cases with shorter execution times receive higher rewards~
\cite{shi2020reinforcement, bagherzadeh2021reinforcement, bertolino2020learning, qian2025reinforcement}\rev{, including pipeline-aware prioritization that penalizes costly tests~\cite{schwendner2025practical}}. 

\item \textbf{Stability-based reward:} 
Performance stability of a test case is evaluated based on its historical execution sequence. 
More stable test cases receive higher rewards due to their predictability, whereas less stable ones are treated using strategies for unfamiliar test cases~\cite{cao2021historical}\rev{; pipeline-aware prioritization likewise penalizes transitions identified as flaky~\cite{schwendner2025practical}}.

\item \textbf{Frequency-based reward:} 
Positive rewards are assigned to $\mathcal{TC}$s that have occurred with high frequency in the execution history~\cite{yang2023sparse}.
To prevent long-term neglect, $\mathcal{TC}$s that have not been executed recently are assigned positive rewards, which increase with the time since their last execution~\cite{yang2020systematic,nguyen2021rltcp}.
In addition, positive rewards are also given to $\mathcal{TC}$s that are newly added in a testing cycle~\cite{chen2022focus}.

\item  \textbf{Correlation-based reward:}
Based on the historical execution sequences, if two $\mathcal{TC}$s exhibit strong positive correlation, a reward is assigned to the correlated test case whenever the first $\mathcal{TC}$ fails~\cite{cao2021historical}.
\end{itemize}

\begin{tcolorbox}

Reward design is a key research focus in RL-based test case prioritization. 
Based on our analysis of the collected studies, we find that \rev{58.8\% (=10/17)} of approaches consider failure-based rewards, while \rev{41.2\% (=7/17)} incorporate historical cycle weighting, commonly implemented via the Average Percentage of Historical Failure (APHF) and its variants. 
Other reward types include order-based rewards, which measure how closely the agent’s predicted execution order aligns with the actual order, as well as rewards considering test case execution time, stability, execution frequency, and correlations with other test cases.

\end{tcolorbox}

\subsection{Challenges and Opportunities}
\label{ssec:TCP_challenge}

\subsubsection{Challenges.}
\textbf{Historical information in reward function.}
The effectiveness of RL-based TCP depends directly on the feedback signal defined by the reward function~\cite{yang2020systematic}.
Although incorporating historical information can improve prioritization quality, the continuous accumulation of such data introduces significant computational overhead.
A key challenge is therefore to identify and utilize only the most relevant historical information, improving efficiency while preserving effectiveness.
Consequently, many studies in RL-based TCP place particular emphasis on reward design~\cite{yang2020systematic,yang2021adaptive,li2021weighted,wu2019time}.

\subsubsection{Opportunities.}
\textbf{Learning-to-rank formulations.}
Most existing RL-based TCP approaches adopt a pointwise formulation, while pairwise and listwise perspectives remain largely underexplored.
Bagherzadeh et al.~\cite{bagherzadeh2021reinforcement} demonstrate that recasting these ranking models
as RL problems is feasible and can provide richer supervisory signals (notably through their pairwise-ACER
setting).
Extending RL-based TCP toward learning-to-rank formulations therefore represents a promising direction for achieving more effective prioritization strategies.

%% file: table/tcp_framwork.tex
\begin{tabular}{c|c|c|c|c|c}
\toprule
\textbf{Paper} &
  \textbf{Framework } &
  \begin{tabular}[c]{@{}c@{}}\textbf{RL algorithm(s)}\end{tabular} &
  \textbf{Ranking model(s)} &
  \textbf{State} &
  \textbf{Action} \\ \midrule
\multirow{2}{*}{\textsc{Retecs}~\cite{spieker2017reinforcement}} &
  \multirow{2}{*}{\begin{tabular}[c]{@{}c@{}}Non-standard\\ RL framework\end{tabular}} &
  Tabular-based  &
  \multirow{13}{*}{Pointwise } &
  $\mathcal{TC}$ &
  \multirow{13}{*}{Priority score } \\ \cline{3-3} \cline{5-5}
 &
   &
  Network-based &
   &
  \multirow{12}{*}{$\mathcal{TC}$ features  } &
   \\ \cline{1-3}
Wu et al.~\cite{wu2019time} &
  \multirow{11}{*}{\begin{tabular}[c]{@{}c@{}}Based on \\ \textsc{Retecs}   \end{tabular}} &
  \multirow{8}{*}{\begin{tabular}[c]{@{}c@{}}Network-based \\ (Model-free) \end{tabular}} &
   &
   &
   \\ \cline{1-1}
Shi et al.~\cite{shi2020reinforcement} &
   &
   &
   &
   &
   \\ \cline{1-1}
Yang et al.~\cite{yang2020systematic} &
   &
   &
   &
   &
   \\ \cline{1-1}
Yang et al.~\cite{yang2021adaptive} &
   &
   &
   &
   &
   \\ \cline{1-1}
Cao et al.~\cite{cao2021historical} &
   &
   &
   &
   &
   \\ \cline{1-1}
Li et al.~\cite{li2021weighted} &
   &
   &
   &
   &
   \\ \cline{1-1}
Chen et al.~\cite{chen2022focus} &
   &
   &
   &
   &
   \\ \cline{1-1}
Yang et al.~\cite{yang2023sparse} &
   &
   &
   &
   &
   \\ \cline{1-1} \cline{3-3}
Bertolino et al.~\cite{bertolino2020learning}  &
   &
  \begin{tabular}[c]{@{}c@{}}RL-MLP (Multilayer \\ Perceptron)\\ RL-RF (Random Forest)\\ \end{tabular} &
   &
   &
   \\  \cline{1-1} \cline{3-3}
Liu et al.~\cite{liu2023self}  &
   &
  \begin{tabular}[c]{@{}c@{}}Network-based  \\ with self-attention \\ mechanism\end{tabular} &
   &
   &
   \\ \cline{1-1} \cline{3-3}
\rev{Schwendner et al.~\cite{schwendner2025practical}} &
   &
  \rev{DQN} &
   &
   &
   \\ \hline
RLTCP~\cite{nguyen2021rltcp} &
  {\begin{tabular}[c]{@{}c@{}}Non-standard\\ RL framework\end{tabular}} &
  (Model-based) &
  Listwise &
  Permutation $\mathcal{TS}$ &
  \begin{tabular}[c]{@{}c@{}}From current $\mathcal{TS}$ \\ to another $\mathcal{TS}$\end{tabular} \\ \hline
\multirow{3}{*}{\begin{tabular}[c]{@{}c@{}}Bagherzadeh \\ et al.~\cite{bagherzadeh2021reinforcement}\end{tabular}} &
  \multirow{6}{*}{\begin{tabular}[c]{@{}c@{}}Common\\ RL framework\end{tabular}} &
  \multirow{3}{*}{\begin{tabular}[c]{@{}c@{}}A2C, ACER, ACKTR, \\ DDPG, DQN, PPO1, \\ PPO2, SAC, TD3, TRPO\end{tabular}} &
  Pointwise &
  \begin{tabular}[c]{@{}c@{}}$\mathcal{TC}$\\ features\end{tabular} &
  \begin{tabular}[c]{@{}c@{}}Score of $\mathcal{TC}$\\ (continuous range \\ between 0 and 1)\end{tabular} \\ \cline{4-6} 
 &
   &
   &
  Pairwise &
  \begin{tabular}[c]{@{}c@{}}Pair of $\mathcal{TC}s$ \\ feature\end{tabular} &
  0 or 1 \\ \cline{4-6} 
 &
   &
   &
  Listwise &
  \begin{tabular}[c]{@{}c@{}}Execution history \\ of all $\mathcal{TC}$s  \end{tabular} &
  \begin{tabular}[c]{@{}c@{}}$\mathcal{TC}$ with the highest \\ priority, or assign \\ ranks of all $\mathcal{TC}$     \end{tabular} \\ \cline{1-1} \cline{3-6} 
TCP-KDRL~\cite{qian2025reinforcement} &
   &
  {\begin{tabular}[c]{@{}c@{}}A2C, ACER, ACKTR\\PPO1, PPO2, TRPO \end{tabular}} &
  Pairwise &
  \begin{tabular}[c]{@{}c@{}}Pair of $\mathcal{TC}s$ \\ feature\end{tabular} &
  0 or 1  \\ \cline{1-1} \cline{3-6} 
DeepRP~\cite{shankar2024improved} &
   &
  DQN &
  Listwise &
  $\mathcal{TS}$   &
  \begin{tabular}[c]{@{}c@{}}From current $\mathcal{TS}$ \\ to another $\mathcal{TS}$\end{tabular}   \\ \cline{1-1} \cline{3-6}
\rev{TripRL~\cite{gu2025scalable}} &
   &
  \rev{PPO} &
  \rev{Sequential selection} &
  \rev{\begin{tabular}[c]{@{}c@{}}Partial $\mathcal{TS}$ and\\ remaining coverage\end{tabular}} &
  \rev{\begin{tabular}[c]{@{}c@{}}Select the next\\ $\mathcal{TC}$\end{tabular}} \\ \bottomrule
\end{tabular}

%% file: table/tcp_reward.tex
\begin{tabular}{cc|ccc|c|c|cccc|c}
\toprule
\multicolumn{2}{c|}{\multirow{2}{*}{\textbf{Paper}}} &
  \multicolumn{3}{c|}{\cellcolor[HTML]{89AAD7}\textbf{Failure-based}} &
  \cellcolor[HTML]{D9EDE9}\textbf{Order} &
  \cellcolor[HTML]{ABCE8E}\textbf{Multi-cycle} &
  \multicolumn{4}{c|}{\cellcolor[HTML]{F2DAB8}\textbf{Test Case-specific}} &
  \cellcolor[HTML]{E4D7F2}\textbf{Selection-specific} \\ \cline{3-12} 
\multicolumn{2}{c|}{} &
  \multicolumn{1}{c}{\cellcolor[HTML]{D7E8F4}\textbf{Cycle}} &
  \multicolumn{1}{c}{\cellcolor[HTML]{89AAD7}\textbf{Test case}} &
  \cellcolor[HTML]{B9D4E7}\textbf{Step} &
  \cellcolor[HTML]{D9EDE9}\textbf{-} &
  \cellcolor[HTML]{ABCE8E}\textbf{-} &
  \cellcolor[HTML]{F2E2B8}{\textbf{\begin{tabular}[c]{@{}c@{}}Execution\\ time\end{tabular}}} &
  \cellcolor[HTML]{F9F1DB}{\textbf{Stability}} &
  \cellcolor[HTML]{F2DAB8}{\textbf{Frequency}} &
  \cellcolor[HTML]{F9F1DB}\textbf{Correlation} &
  \cellcolor[HTML]{E4D7F2}\begin{tabular}[c]{@{}c@{}}\textbf{Suite size}\textbf{/coverage}\end{tabular} \\ \midrule
\multicolumn{2}{c|}{\textsc{Retecs}~\cite{spieker2017reinforcement}} &
  \cellcolor[HTML]{D7E8F4}\checkmark &
  \cellcolor[HTML]{89AAD7}\checkmark &
   &
  \cellcolor[HTML]{D9EDE9}\checkmark &
   &
   &
   &
   &
   \\ 
\multicolumn{2}{c|}{Wu et al.~\cite{wu2019time}} &
   &
   &
   &
   &
  \cellcolor[HTML]{ABCE8E}\checkmark &
   &
   &
   &
   \\ 
\multicolumn{2}{c|}{Shi et al. ~\cite{shi2020reinforcement}} &
   &
   &
   &
   &
  \cellcolor[HTML]{ABCE8E}\checkmark &
  \cellcolor[HTML]{F2E2B8}{\checkmark} &
   &
   &
   \\ 
\multicolumn{2}{c|}{Yang et al.~\cite{yang2020systematic}} &
   &
  \cellcolor[HTML]{89AAD7}\checkmark &
   &
   &
  \cellcolor[HTML]{ABCE8E}\checkmark &
   &
   &
  \cellcolor[HTML]{F2DAB8}{\checkmark} &
   \\ 
\multicolumn{2}{c|}{Yang et al.~\cite{yang2021adaptive}} &
   &
   &
   &
   &
  \cellcolor[HTML]{ABCE8E}\checkmark &
   &
   &
   &
   \\ 
\multicolumn{2}{c|}{Cao et al.~\cite{cao2021historical}} &
   &
   &
   &
   &
   &
   &
  \cellcolor[HTML]{F9F1DB}{\checkmark} &
   &
  \cellcolor[HTML]{F9F1DB}\checkmark \\ 
\multicolumn{2}{c|}{Li et al.~\cite{li2021weighted}} &
   &
   &
   &
   &
  \cellcolor[HTML]{ABCE8E}\checkmark &
   &
   &
   &
   \\ 
\multicolumn{2}{c|}{Chen et al.~\cite{chen2022focus}} &
   &
   &
   &
   &
   &
   &
   &
  \cellcolor[HTML]{F2DAB8}{\checkmark} &
   \\ 
\multicolumn{2}{c|}{Yang et al.~\cite{yang2023sparse}} &
   &
  \cellcolor[HTML]{89AAD7}\checkmark &
   &
   &
  \cellcolor[HTML]{ABCE8E}\checkmark &
   &
   &
  \cellcolor[HTML]{F2DAB8}{\checkmark} &
   \\ 
\multicolumn{2}{c|}{Bertolino et al.~\cite{bertolino2020learning}} &
   &
  \cellcolor[HTML]{89AAD7}\checkmark &
   &
   &
   &
  \cellcolor[HTML]{F2E2B8}{\checkmark} & &
   &
   \\ 
\multicolumn{2}{c|}{Liu et al.~\cite{liu2023self}} &
   &
  \cellcolor[HTML]{89AAD7}\checkmark &
   &
   &
  \cellcolor[HTML]{ABCE8E}\checkmark &
   &
   &
   &
   \\ 
\multicolumn{2}{c|}{RLTCP~\cite{nguyen2021rltcp}} &
   &
  \cellcolor[HTML]{89AAD7}\checkmark &
  \cellcolor[HTML]{B9D4E7}\checkmark &
  \cellcolor[HTML]{D9EDE9}\checkmark &
   &
   &
   &
  \cellcolor[HTML]{F2DAB8}{\checkmark} &
   \\ 
\multicolumn{2}{c|}{Bagherzadeh et al.~\cite{bagherzadeh2021reinforcement}} &
   &
  \cellcolor[HTML]{89AAD7}\checkmark &
   &
  \cellcolor[HTML]{D9EDE9}\checkmark &
   &
  \cellcolor[HTML]{F2E2B8}{\checkmark} &
   &
   &
   \\ 
\multicolumn{2}{c|}{TCP-KDRL~\cite{qian2025reinforcement}} &
   &
  \cellcolor[HTML]{89AAD7}\checkmark &
   &
  \cellcolor[HTML]{D9EDE9}\checkmark &
   &
  \cellcolor[HTML]{F2E2B8}{\checkmark} &
   &
   &
   \\ 
\multicolumn{2}{c|}{DeepRP~\cite{shankar2024improved}} &
   &
   &
  \cellcolor[HTML]{B9D4E7}\checkmark &
   &
   &
   &
   &
   &
   \\ 
\multicolumn{2}{c|}{\rev{Schwendner et al.~\cite{schwendner2025practical}}} &
   &
  \cellcolor[HTML]{89AAD7}\rev{\checkmark} &
   &
  \cellcolor[HTML]{D9EDE9}\rev{\checkmark} &
   &
  \cellcolor[HTML]{F2E2B8}{\rev{\checkmark}} &
  \cellcolor[HTML]{F9F1DB}{\rev{\checkmark}} &
   &
   \\ 
\multicolumn{2}{c|}{\rev{TripRL~\cite{gu2025scalable}}} &
   & & & & & & & & &
  \cellcolor[HTML]{E4D7F2}\rev{\checkmark} \\ \hline
\multicolumn{2}{c|}{\textbf{Count}} &
  \cellcolor[HTML]{D7E8F4}{\textbf{1}} &
  \cellcolor[HTML]{89AAD7}{\textbf{\rev{9}}} &
  \cellcolor[HTML]{B9D4E7}\textbf{2} &
  \cellcolor[HTML]{D9EDE9}\textbf{\rev{5}} &
  \cellcolor[HTML]{ABCE8E}\textbf{7} &
  \cellcolor[HTML]{F2E2B8}{\textbf{\rev{5}}} &
  \cellcolor[HTML]{F9F1DB}{\textbf{\rev{2}}} &
  \cellcolor[HTML]{F2DAB8}{\textbf{4}} &
  \cellcolor[HTML]{F9F1DB}\textbf{1} &
  \cellcolor[HTML]{E4D7F2}\textbf{\rev{1}} \\ \bottomrule
\end{tabular}

%% file: content/Robustness.tex
\section{\protect\rev{RL for Robustness Testing (15 Papers)}}
\label{sec:robustness}

\begin{sidewaystable}[htbp]
    \centering
    \caption{Reinforcement learning for robustness testing}
    \label{tab:robustness}
    \adjustbox{center}{\resizebox{0.90\linewidth}{!}{\input{table/Robustness_2025}}}
\end{sidewaystable}

\subsection{Overview}

\rev{We collected 15 papers on RL for robustness testing.}
Notably, most of them apply RL-based robustness testing in the context of Cyber-Physical Systems (CPSs), except for CARL~\cite{yao2024carl}, which focuses on programming language models (PLMs).
As summarized in Table \ref{tab:robustness}, the existing studies~\cite{yamagata2020falsification, zhang2021figcps} conduct robustness testing on classic CPS simulators such as the Automatic Transmission Controller (AT) and the Power Train Controller (PTC).
Among the various CPSs, autonomous driving emerges as a predominant focus of academic and industrial research, with five papers~\cite{qin2023robust,doreste2024adversarial,kang2024macs,haq2023many,lu2022learning} applying RL techniques to conduct robustness testing for autonomous driving systems.
Furthermore, one paper evaluated RL-based robustness testing on the Aircraft Collision Avoidance System (ACAS X)~\cite{lee2020adaptive}, another on the Airbus COM/MON avionics architecture~\cite{le2024exploration}, and a third on a UAV auto-landing system~\cite{liang2025garl}.
\rev{The additional studies extend this evidence to small-UAS collision avoidance, aircraft handling-quality assessment, autonomous maritime transportation, and property falsification for hybrid flight-control laws~\cite{lipkis2022adaptive,antonakis2025reinforcement,laursen2025reinforcement,delmas2019evaluation}.}

Robustness testing is essential for CPSs due to their safety-critical nature (e.g., autonomous driving, avionics), where system failures incur severe consequences. 
It assesses system resilience to \textit{environmental changes}, \textit{disturbances (internal and external)}, \textit{parameter variations}, and \textit{partial component failures}, ensuring continued functionality, performance, and compliance with safety constraints.
\rev{Because robustness testing involves a large combination space, the surveyed studies use RL to search for scenarios that expose failures or safety violations. The scalability and efficiency of these approaches depend on the simulator, state and action design, and evaluation setting.}

In \S\ref{ssec:cps_workflow}, we summarize the workflow for RL-based robustness testing.
Then, we analyze the \rev{15} papers from RL perspectives, including the employed RL algorithms (\S\ref{ssec:cps_alg}), the definitions of state and action space (\S\ref{ssec:cps_state_action}), and the
design of reward functions (\S\ref{ssec:cps_reward}).

\subsection{Workflow}
\label{ssec:cps_workflow}

\begin{figure}[t!]
    \centering
    \includegraphics[width=0.7\linewidth]{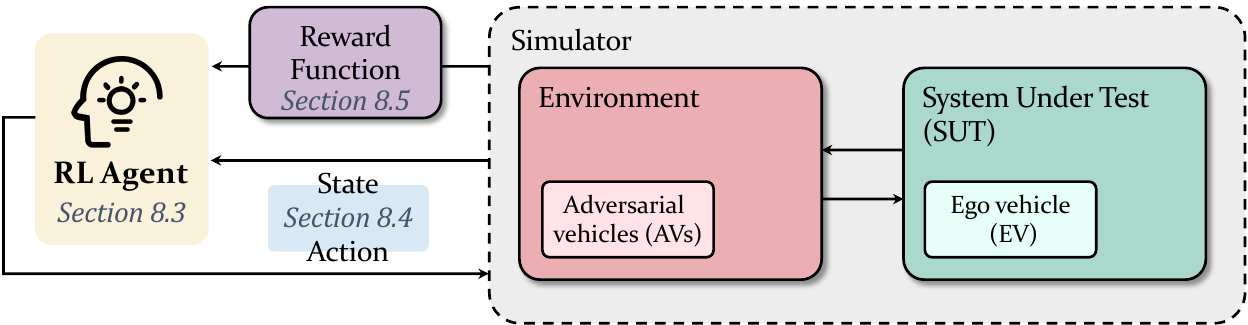}
    \caption{The common workflow of robustness testing}
    \label{fig:robust_workflow}
\end{figure}

Fig.~\ref{fig:robust_workflow} illustrates the general workflow of RL for robustness testing.
The framework consists of the \rev{software under test (SUT)} and its environment, which interact with each other during operation.
Although the SUT itself can also be trained with RL to optimize its interaction with the environment~\cite{doreste2024adversarial}, this falls outside the scope of robustness testing.
\rev{Here, an RL agent perturbs environmental conditions to expose violations or unsafe behaviors.}

For instance, in the autonomous driving domain, the SUT is typically represented by the ego vehicle, and the environment may also include adversarial vehicles~\cite{qin2023robust, doreste2024adversarial, kang2024macs}. 
Such settings have been widely studied; notably, adversarial vehicles themselves can also be modeled as CPSs.
In addition to interacting vehicles, other environmental factors such as weather or lighting conditions have also been incorporated~\cite{haq2023many, lu2022learning}. Beyond autonomous driving, similar robustness testing frameworks have been applied to other CPS domains, including the Power Train Controller (PTC) and the Secure Water Treatment (SWAT)~\cite{yamagata2020falsification, zhang2021figcps}.

Most studies are conducted within simulators, where an RL agent observes the global state (possibly under partial observability~\cite{lee2020adaptive}) and executes actions that perturb the environment in order to trigger failures.  
We discuss the specific state and action spaces used in different studies in ~\S\ref{ssec:cps_state_action}.  
The SUT's robustness, measured by whether a failure occurs or how close the system is to failure, forms the basis of reward signals that guide the RL agent. 
Additional exploration-based rewards are sometimes used to encourage the agent to visit novel states or effective transitions, helping to optimize the RL policy to select actions that are more likely to expose unsafe behaviors~(\S\ref{ssec:cps_reward}).

\subsection{\rev{RL Algorithms}}
\label{ssec:cps_alg}

\rev{DQN or DDQN is used in five of the 15 surveyed studies~\cite{qin2023robust,lu2022learning,yamagata2020falsification,doreste2024adversarial,liang2025garl}, making deep Q-learning the most frequently reported algorithm family in this subset. In Yamagata et al.'s evaluation~\cite{yamagata2020falsification}, their LSTM-enhanced A3C implementation outperformed DDQN on the CARS and PTC simulators. The additional studies use PPO, MCTS, or a task-specific RL method, broadening the algorithmic coverage of adaptive stress testing and property falsification~\cite{lipkis2022adaptive,antonakis2025reinforcement,laursen2025reinforcement,delmas2019evaluation}.}

Zhang et al. propose FIGCPS~\cite{zhang2021figcps}, leveraging DDPG, which combines the advantages of both actor-critic methods and DDQN.
They select DDPG as it performs well on problems with continuous or high-dimensional discrete action spaces compared to DDQN, and requires less training data while converging faster than A3C~\cite{zhang2021figcps}.

As robustness testing scenarios evolve from single-agent attacks to multi-agent collaborative and adversarial interactions, single-agent methods like DDPG must be extended to multi-agent frameworks. 
To address this, MACS~\cite{kang2024macs} adopts a multi-agent reinforcement learning (MARL) framework, where each adversarial vehicle (AV) is treated as an agent.
These AV agents are trained via the MARL algorithm MADDPG, which works well in both cooperative and
competitive environments and guides AVs to foil the ego vehicle (EV) under test through replay buffer optimization and objective function design.

Besides, Q-learning is used in two studies~\cite{qin2023robust,haq2023many} due to its simplicity. 
Notably, these Q-learning-based studies were published in 2023, after most DQN-based studies. 
As a tabular method, it is inherently limited to discrete action spaces.

CARL~\cite{yao2024carl} adopts policy gradient.
Le et al.~\cite{le2024exploration} adopt Curiosity-ES ~\cite{le2023curiosity}, an algorithm proposed by the same team, which combines evolutionary strategies with uncertainty bonuses.
Specifically, Curiosity-ES utilizes the Intrinsic Curiosity Module (ICM) to quantify the prediction error of environmental dynamics as an intrinsic ``curiosity'' reward, driving agents to explore model-uncertain regions (i.e., unseen areas) and significantly improving exploration efficiency.

\begin{tcolorbox}
    In RL-based robustness testing, DQN is the most widely used algorithm, including DDQN variants. 
    Actor-Critic methods like A3C and DDPG are also commonly adopted, reflecting a shift toward DRL techniques capable of handling continuous, dynamic environments.
    The MARL algorithm MADDPG is adopted in multi-agent frameworks treating each adversarial vehicle~(AV) as an  agent.
\end{tcolorbox}

\subsection{\rev{State- and Action-Space Definitions}}
\label{ssec:cps_state_action}

The definition of state and action spaces primarily focuses on internal and/or external factors of \rev{the SUT}.
We categorize the state definitions of collected papers based on \textbf{internal} and external (i.e., \textbf{environment}) factors, with some autonomous driving studies treated separately due to the inclusion of \textbf{ego and adversarial vehicles}.
The action space is closely tied to the state space and the specific testing scenario, so we analyze the action space in conjunction with specific state categories and the work as follows.

\textbf{\ding{172} SUT-internal state $S_{SUT}$}.
In classic CPS cases, the state typically comprises \textbf{sensor readings} obtained directly from CPS simulations.
Yamagata et al.~\cite{yamagata2020falsification} treat the system's input signal as action and the corresponding output signal as the next state.
In their algorithm, the input and output signals are treated as discrete-time signals obtained by sampling the continuous system at discrete time instants.
Zhang et al.~\cite{zhang2021figcps} also rely on sensor-level data and consider both continuous and high-dimensional discrete actions. 
For CPSs with continuous action spaces, such as AT and PTC, they employ standard DDPG, using the learned actor network to generate actions based on the current state. 
To address the challenge of high-dimensional discrete action spaces, as in SWAT, they adopt the idea of Wolpertinger~\cite{dulac2015deep} to map the actions in a continuous space into a discrete space. 

Besides, in CARL~\cite{yao2024carl}, designed for \rev{programming language models (PLMs)}, the state is defined as the input code tokens, and the action space consists of three discrete operations: Retainment, Deletion, and Substitution.

In addition to $S_{SUT}$, the remaining studies often incorporate other components and the details will be introduced in the following.

\textbf{\ding{173} Environment state $S_{env}$}.
Le et al.~\cite{le2024exploration} , who focus on the COM/MON architecture, define the state as comprising both the simulated airplane environment (i.e. $S_{env}$) and the COM/MON units (i.e. $S_{SUT}$).
The $S_{env}$ contains the variables which define the physical state of the aircraft, such as the actual pitch rate and pitch rate order.
The $S_{SUT}$ contains all of the sampled variables, the PID controller states, the synchronization function, the rate limiter function, and the current COM/MON desynchronization.
Correspondingly, the action space consists of two components: a change in the pitch rate command and a change in the desynchronization of the COM/MON units.

Additionally, DAST~\cite{lee2020adaptive} considers both fully and partially observable systems. The state of the MDP is the simulator state, which consists of the combined behavior of the SUT and the environment, and the action of the agent is to choose a disturbance. 
However, many simulators do not allow access to all or any state information, in which case the simulator is replaced by a seed-action simulator that maintains a hidden state, and the action is to take a seed input.

In some autonomous driving robustness testing studies, external environmental factors—such as pedestrians and weather—are considered part of the state space. 
Meanwhile, other vehicles (non-ego vehicles) are treated as part of the environment and are adjusted alongside other environmental parameters~\cite{lu2022learning, haq2023many}.

For instance, the state space of MORLOT~\cite{haq2023many} consists of several components. 
The state incorporates $S_{EV}$, $S_{non-EV(s)}$ (a part of $S_{env}$), which include the absolute $x$ and $y$ positions, speeds, and accelerations of the vehicles. Additionally, $S_{env}$ includes elements such as pedestrian positions and velocities, weather, fog, and lighting.
The action space consists of small unit changes to dynamic elements in $S_{env}$, such as modifying the throttle of the vehicle in front (±0.1), pedestrian speed (±0.05 m/s), or light source position (2.5 degrees), to guarantee realistic state transitions.

In DeepCollision~\cite{lu2022learning}, the DQN agent observes a state describing the current states of the SUT and its environment, which includes a comprehensive set of factors such as weather conditions, time of day, and the position, speed, and rotation of the ego vehicle (EV).
Their original work provides a detailed investigation of these factors.
Actions are implemented via a set of 52  REST API endpoints developed for DeepCollision,  where each action corresponds to an HTTP request that configures environmental parameters in the simulator.

Besides, in GARL~\cite{liang2025garl}, the state is defined as a 4-dimensional vector representing the relative positional information among the object, the marker, and the UAV:
$S=(P_{obj,x}-P_{marker,x}, P_{obj,y}-P_{marker,y}, P_{uav,x}-P_{marker,x}, P_{uav,y}-P_{marker,y})$.
This design of the state space is motivated by the rationale that relative positions facilitate better transfer between surrogate and full environments.
The action space for the dynamic object is discretized into a set of movement categories. 
Formally, the action space consists of five discrete actions:
${U/D/L/R/S}$ where $U$, $D$, $L$, $R$, and $S$ represent moving up, down, left, right, and remaining stationary, respectively.

\textbf{\ding{174} Adversarial vehicle state $S_{AV}$}.
In autonomous driving robustness testing, we observe that some existing studies account for other vehicles in the scenario. 
Since each of these vehicles is itself a CPS, they are explicitly treated as adversarial agents and modeled as RL agents to actively induce safety violations in the ego vehicle~\cite{qin2023robust,doreste2024adversarial,kang2024macs}.

The state definitions of these studies usually involve \textbf{positions} and \textbf{velocities} information of all vehicles.
For instance, in the work of Qin et al.~\cite{qin2023robust}, when applying their adversarial testing framework to three case studies in the autonomous driving domain, the state of the adversarial vehicle is defined as a tuple $(d, v_{EV}, v_{AV})$, where $v_{EV}, v_{AV}$ represent the respective velocities of the ego and adversarial vehicles, and $d$ is the distance between their front bumpers.
This formulation is used in close-following and lane change scenarios.
Furthermore, in the presence of a yellow traffic light, the state is extended to include the distances from each vehicle to the stop line, denoted as $d_{l,EV}$ and $ d_{l,AV}$.

Similarly, Doreste et al.~\cite{doreste2024adversarial} represent the state as a $V \times F$ matrix, where $V$ is the number of vehicles and $F$ is the feature dimension per vehicle.
Each vehicle is described by four features: position $(x, y)$ in meters and velocity $(v_x, v_y)$ in $m/s$.
And the action space includes five discrete meta-actions: switch to the left lane, switch to the right lane, accelerate, decelerate, and stay idle.

As mentioned in ~\S\ref{ssec:cps_alg}, MACS~\cite{kang2024macs} adopts the MARL framework. Specifically, it models the problem as a partially observable Markov decision process (POMDP), where each agent has its own local observation $O_i$, which includes the initial and destination positions. 
The joint observation of all agents constitutes the global state space.
For the action space, it comprises four discrete values, which can be summarized into four actions:
keep lane, slow down, change left lane, and change right lane.

\begin{tcolorbox}

As summarized in Table~\ref{tab:robustness}, in classic CPS cases~\cite{yamagata2020falsification, zhang2021figcps}, the state typically comprises sensor readings obtained directly from CPS simulations (i.e., $S_{SUT}$), while the action corresponds to the SUT input parameter. 
Moreover, some studies also consider the environment state $S_{env}$, in which case the action involves changes or disturbances to the environment. 
In the context of autonomous driving robustness testing, three studies employing adversarial vehicle training~\cite{qin2023robust,doreste2024adversarial,kang2024macs} define the state as ($S_{EV}, S_{AV(s)}$), incorporating position and/or velocity information, whereas the action space is based on vehicle controls and varies across different cases.

\end{tcolorbox}

\subsection{Design of Reward Functions}
\label{ssec:cps_reward}

Reward functions in RL for robustness testing are designed to guide agents toward scenarios that challenge the robustness of the SUT and expose unsafe behaviors. 
We summarize five main categories of reward functions:

\textbf{\ding{172} Failure/Violation Rewards}.
A common component in reward design is to consider whether the testing agent can trigger a failure.
In the domain of autonomous driving, this typically means exposing
the SUT (i.e., the ego vehicle) to unsafe situations such as collisions~\cite{qin2023robust, doreste2024adversarial, kang2024macs, haq2023many, lu2022learning}.
For example, Doreste et al.~\cite{doreste2024adversarial} design the adversarial reward as $R_{adv} = R_{diff} + R_{ep}$, where $R_{ep}$ provides additional reward upon collision. 
Similarly, DAST~\cite{lee2020adaptive} assigns a constant non-negative reward $R_E$ when the simulation terminates in a failure event.

Such rewards directly reflect the testing objective but are often sparse, since failure states occur rarely. 
They are therefore commonly complemented by denser feedback, which we summarize in the following categories.

\textbf{\ding{173} Safety/Risk-Based Rewards}.
To address the sparsity of failure-based rewards, another common design provides denser feedback by directly evaluating the safety or risk level of the system’s current condition.
For example, Yamagata et al.~\cite{yamagata2020falsification} define rewards based on the robustness value of MTL specifications, incentivizing inputs that reduce robustness values and thus approach safety violations. 
FIGCPS~\cite{zhang2021figcps} computes rewards from sensor deviations against predefined safety thresholds, assigning large positive rewards to significant deviations such as water overflow or underflow, while also integrating an internal reward from Random Network Distillation (RND) to encourage novel state exploration. 
Le et al.~\cite{le2024exploration} use the disagreement between the COM and MON units as the reward, with the test goal of maximizing it.

In autonomous driving, as mentioned above, Doreste et al.~\cite{doreste2024adversarial} employ $R_{adv} = R_{diff} + R_{ep}$, where $R_{diff}$ encourages the adversarial vehicle to approach the ego vehicle.
Furthermore, DeepCollision~\cite{lu2022learning} incorporates collision probability into the reward, computed from the safety distance and the current distance between the ego vehicle and surrounding obstacles. 

Besides, \rev{DAST}~\cite{lee2020adaptive} penalizes the learner by assigning the negative of the miss distance, a user-defined measure indicating how close the simulation came to a failure event.

\textbf{\ding{174} Exploration Rewards.}  
Some studies encourage agents to explore previously unseen states or behaviors. 
For example, Le et al.~\cite{le2024exploration} employ the Curiosity-ES algorithm, rewarding driving agents for visiting unseen areas. 
Another approach, \rev{DAST}~\cite{lee2020adaptive}, incorporates a reward based on the log-likelihood of each transition, $\log(p(x|s))$.
Once a failure event is found, the RL agent focuses on maximizing the cumulative path likelihood.

\textbf{\ding{175} Normal-Driving Rewards.}
This reward design appears when the testing agent plays the role of adversarial vehicles~\cite{qin2023robust,doreste2024adversarial,kang2024macs}.
For example, Qin et al. consider that the AVs need to satisfy adversarial constraints, which are implemented as one component of the reward function, alongside an EV violation reward.
Similarly, Doreste et al.~\cite{doreste2024adversarial} modify the QoD (Quality of Driving) reward to encourage high speed and preference for the rightmost lane, without considering collisions.

\textbf{\ding{176} Attack Rewards (for PLMs).}
CARL employs a suite of reward functions to balance two key objectives: \textit{Attack Quality} and \textit{Attack Effectiveness}. The former encompasses Code Consistency, Code Fluency, and a soft penalty on the Change Ratio; the latter includes the Performance Drop on the victim model and a constraint for Attack Diversity.

\begin{tcolorbox}
Failure/violation rewards directly encourage the agent to reach unsafe or failure states, providing clear but often sparse signals, while safety/risk-based rewards offer denser, continuous feedback on the system’s current safety or risk level, allowing the agent to explore risky conditions while monitoring intermediate states. 
Besides, exploration rewards encourage agents to visit novel states or follow statistically likely paths. 
Additionally, when the adversarial vehicle acts as the RL agent, normal-driving rewards maintain desirable driving behaviors, ensuring realistic interactions and stable scenarios.

\end{tcolorbox}

\subsection{Existing Empirical Studies}
\label{ssec:CPS_empirical}

Ma et al.~\cite{ma2021testing} conduct an empirical study on robustness testing to examine how different RL algorithms support failure detection in self-healing CPSs under uncertainties. 
For determining test interface invocation sequences (discrete action space), two value-function-based algorithms (SARSA and Q-learning) are used, while for selecting uncertainty parameter values (continuous action space), seven policy optimization algorithms (e.g., A3C, PPO, UPO) are employed, forming a total of fourteen algorithm combinations. 
\rev{Their results show that the combination of Q-learning and UPO detected roughly twice as many failures on average as the other evaluated combinations.}

Giamattei et al.~\cite{giamattei2025reinforcement} replicated MORLOT and found that ``\textit{RL does not outperform pure random test generation in a comparison conducted under the same settings of the original study.}'' 
In their extension study, the authors simplified the problem to a single‑objective RL problem, using DQN as the agent to focus on triggering a single safety‑requirement violation (e.g., collision with the vehicle in front). 
The results show that DQN significantly outperforms both Q-learning and the random strategy in most scenarios.

\subsection{Challenges and Opportunities}
\label{ssec:CPS_opportunities_challenges}

\subsubsection{Challenges.}
\textbf{Environment modeling and scenario diversity.} Several studies emphasize extending testing scenarios to include more complex, realistic, or diverse environmental conditions. For instance, Kang et al.'s work~\cite{kang2024macs} highlights plans to incorporate more traffic participants and complex traffic light networks. 
Similarly, Doreste et al.~\cite{doreste2024adversarial}
propose exploring multi-agent cooperation strategies, and DAST~\cite{lee2020adaptive} suggests modeling stochastic sensor and pilot behaviors.
\textbf{Efficiency and scalability.} Challenges related to scalability and runtime efficiency are frequently noted.~\cite{zhang2021figcps} identifies the need for faster failure input generation and broader validation across real-world CPS. Likewise,~\cite{haq2023many} discusses the potential of reusing Q-tables across system versions to improve efficiency.

\subsubsection{Opportunities.}
\textbf{Formal Properties and Safety Criteria.} 
Several papers identify opportunities to better integrate or generalize formal specifications and safety logic.~\cite{qin2023robust} mentions refining the encoding of Signal Temporal Logic (STL) constraints, while~\cite{yamagata2020falsification} proposes extending their method to handle non-safety properties and examining when RL outperforms random baselines.

%% file: table/Robustness_2025.tex
\begin{tabular}{|c|c|l|c|c|l|l|l|}
\hline
\textbf{Paper}                                            & \textbf{Scenario}                                                              & \multicolumn{1}{c|}{\textbf{Target System/Simulator}}                                                                                                                            & \textbf{Agent role}                                                                                   & \textbf{RL algorithm(s)}                                                              & \multicolumn{1}{c|}{\textbf{State}}                                                                                                                                   & \multicolumn{1}{c|}{\textbf{Action}}                                                        & \multicolumn{1}{c|}{\textbf{Reward}}                                                                                                                                            \\ \hline
\begin{tabular}[c]{@{}c@{}}Yamagata et al.\\ ~\cite{yamagata2020falsification}\end{tabular}         & \multirow{2}{*}{CPS case}                                                      & \begin{tabular}[c]{@{}l@{}}Three CPS simulators:\\ CARS (contains five cars), \\ Automatic Transmission \\ Controller (AT), and \\ Power Train Controller (PTC)\end{tabular} & \multirow{2}{*}{\begin{tabular}[c]{@{}c@{}}Change input\\ parameters\end{tabular}} & A3C, DDQN                                                                             & \multirow{2}{*}{\begin{tabular}[c]{@{}l@{}}$S_\text{SUT}$: sensor readings \\ from CPS simulator\end{tabular}}                                                                 & \multirow{2}{*}{SUT input \textit{param}}                & \begin{tabular}[c]{@{}l@{}}Negative robustness \\ increment\end{tabular}                                                                                                                                                                             \\ \cline{1-1} \cline{3-3} \cline{5-5} \cline{8-8} 
FIGCPS~\cite{zhang2021figcps}      &                                                                                & \begin{tabular}[c]{@{}l@{}}Three CPS simulators:\\ Secure Water Treatment \\ (SWAT), AT and PTC\end{tabular}                                                                  &                                                                                                       & DDPG                                                                                  &                                                                                                                                                                       &                                                                                             & \begin{tabular}[c]{@{}l@{}}For SWAT: \\ 1. Unsafe change\\ For the AT and PTC: \\ follow~\cite{yamagata2020falsification}\end{tabular}            \\ \hline
Qin et al.~\cite{qin2023robust}                     & \multirow{5}{*}{\begin{tabular}[c]{@{}c@{}}Autonomous \\ driving\end{tabular}} & \begin{tabular}[c]{@{}l@{}}Three case studies with \\ CARLA driving simulator:\\ Adaptive Cruise Control,\\ Lane Change Maneuvers,\\ and Yellow Light\end{tabular}              & \multirow{3}{*}{\begin{tabular}[c]{@{}c@{}}As adversarial \\ vehicles (AVs)\end{tabular}}                   & \begin{tabular}[c]{@{}c@{}}PPO, \\ Q-learning \\ and DQN\end{tabular}                 & \multirow{3}{*}{\begin{tabular}[c]{@{}l@{}}$S_\text{AV}$, $S_\text{EV}$:\\ positions, velocities\\ (EV, ego vehicle)\end{tabular}}           & \multirow{3}{*}{Vehicle Controls}                                                           & \begin{tabular}[c]{@{}l@{}}1. EV violation reward,\\ 2. Constraint-satisfying\end{tabular}                                                                        \\ \cline{1-1} \cline{3-3} \cline{5-5} \cline{8-8} 
\begin{tabular}[c]{@{}c@{}}Doreste et al.\\ ~\cite{doreste2024adversarial}\end{tabular}            &                                                                                & \begin{tabular}[c]{@{}l@{}}Driving simulator: \\ HighwayEnv\end{tabular}                                                                                                        &                                                                                                       & DQN                                                                                   &                                                                                                                                                                       &                                                                                             & \begin{tabular}[c]{@{}l@{}}1. Adversarial reward: close\\ \quad  to EV, collides with EV,\\ 2. Normal driving: \\ \quad encourages high speed, \\ \quad privileges rightmost lane\end{tabular} \\ \cline{1-1} \cline{3-3} \cline{5-5} \cline{8-8}
MACS~\cite{kang2024macs}            &                                                                                & \begin{tabular}[c]{@{}l@{}}Driving simulator: SMARTS\end{tabular}                                                                                                            &                                                                                                       & MADDPG                                                                                &                                                                                                                                                                       &                                                                                             & \begin{tabular}[c]{@{}l@{}}1. Collision reward,\\ 2. Normal driving: driving\\ \quad  distance, arrival\end{tabular}                                   \\ \cline{1-1} \cline{3-8} 
MORLOT~\cite{haq2023many}           &                                                                                & \begin{tabular}[c]{@{}l@{}}Driving simulator: CARLA\\ Autonomous Driving AI: \\ TransFuser\end{tabular}                                                                      & \multirow{4}{*}{\begin{tabular}[c]{@{}c@{}}Change\\ environment\\ or input\\ parameters\end{tabular}} & Q-learning                                                                            & \begin{tabular}[c]{@{}l@{}}$S_\text{EV}$, $S_\text{env}$:  non-EVs,\\ pedestrian, fog,  \\ weather and lighting \end{tabular} & \begin{tabular}[c]{@{}l@{}}Vehicle controls\\ (non-EVs), unit cha- \\ nges to environment\end{tabular} & \begin{tabular}[c]{@{}l@{}}1. EV violation reward,\\ 2. Distance between the \\ \quad EV and the object ($1/d_i$)\end{tabular}                                                         \\ \cline{1-1} \cline{3-3} \cline{5-8} 
\begin{tabular}[c]{@{}c@{}}DeepCollision\\~\cite{lu2022learning}\end{tabular} &                                                                                & \begin{tabular}[c]{@{}l@{}}Driving simulator: \\ LGSVL\end{tabular}                                                                                                             &                                                                                                       & DQN                                                                                   & \begin{tabular}[c]{@{}l@{}}$S_\text{EV}$, $S_\text{env}$\end{tabular}                                                                                                      & \begin{tabular}[c]{@{}l@{}}Environment \textit{param} \\ (via REST API)\end{tabular}            & \begin{tabular}[c]{@{}l@{}}Collision occurred reward\\ (or collision probability)\end{tabular}                                                                                  \\ \cline{1-3} \cline{5-8} 
DAST~\cite{lee2020adaptive}                   & \begin{tabular}[c]{@{}c@{}}Safety-critical \\ systems\end{tabular}             & \begin{tabular}[c]{@{}l@{}}Aircraft collision \\ avoidance systems \\ (ACAS X)\end{tabular}                                                                                     &                                                                                                       & MCTS                                                                                  & \begin{tabular}[c]{@{}l@{}}Fully observed:\\ $S_\text{SUT}$, $S_\text{env}$;\\ Partially observed: \\ pseudorandom seeds\end{tabular}                          & \begin{tabular}[c]{@{}l@{}}Disturbances to \\ environment\end{tabular}                      & \begin{tabular}[c]{@{}l@{}}1. Failure state\\ 2. Miss distance\\ 3. Log likelihood of  \\ \quad transition\end{tabular}                                                          \\ \cline{1-3} \cline{5-8} 
Le et al.~\cite{le2024exploration}                 & \begin{tabular}[c]{@{}c@{}}COM/MON\\ (in avionic\\ system)\end{tabular}        & \begin{tabular}[c]{@{}l@{}}Command and monitoring \\ (COM/MON) architecture \\ typical of Airbus systems\end{tabular}                                                           &                                                                                                       & \begin{tabular}[c]{@{}c@{}}Curiosity-ES\\ ~\cite{le2023curiosity}\end{tabular} & \begin{tabular}[c]{@{}l@{}}$S_\text{SUT}$, $S_\text{env}$\end{tabular}                                                                                                      & \begin{tabular}[c]{@{}l@{}}SUT input \textit{param},\\ environment \textit{param}\end{tabular}                    & \begin{tabular}[c]{@{}l@{}}1. Disagreement between \\ \quad two COM/MON units \\ \quad (GOAL: maximizing it)\\ 2. Unseen areas\end{tabular}                                             \\ \hline
CARL~\cite{yao2024carl} & 
\begin{tabular}[c]{@{}l@{}}PLMs \end{tabular} &
\begin{tabular}[c]{@{}l@{}} CodeBERT, CodeT5 \\ UniXcoder, CodeGeeX2 \\ and GraphCodeBERT\end{tabular} &
Change input &
PG  &
Input code tokens&
\begin{tabular}[c]{@{}l@{}} \{Retainment, \\Deletion, \\ Substitution\}\end{tabular} &
\begin{tabular}[c]{@{}l@{}} 
Code consistency and fluen\\-cy, change ratio, performa\\-nce drop, attack diversity
\end{tabular}
\\ \hline

GARL~\cite{liang2025garl} &
UAV &
\begin{tabular}[c]{@{}l@{}} 
OpenCV-MLS, TPHYolo\\-MLS, MM-MLS\end{tabular}    &
\begin{tabular}[c]{@{}l@{}}Change NPCs \\in environment\end{tabular} &
DQN &
$S_\text{env}$: relative positions   &
\begin{tabular}[c]{@{}l@{}} NPCs' movement\\
$\{U/D/L/R/S\}$\end{tabular}    &
\begin{tabular}[c]{@{}l@{}}1. Obstruct reward\\2. Collision reward\end{tabular}

\\ \hline

\begin{tabular}[c]{@{}c@{}}\rev{Lipkis et al.}\\ \rev{\cite{lipkis2022adaptive}}\end{tabular} &
\begin{tabular}[c]{@{}l@{}}\rev{Small-UAS collision}\\ \rev{avoidance}\end{tabular} &
\begin{tabular}[c]{@{}l@{}}\rev{Prototype ACAS sXu;}\\ \rev{two-multirotor}\\ \rev{airspace simulation}\end{tabular} &
\begin{tabular}[c]{@{}l@{}}\rev{Perturb simulated}\\ \rev{aircraft encounters}\end{tabular} &
\rev{PPO} &
\begin{tabular}[c]{@{}l@{}}\rev{12-D aircraft positions}\\ \rev{and velocities}\end{tabular} &
\begin{tabular}[c]{@{}l@{}}\rev{Pilot commands: turn rate,}\\ \rev{vertical rate, acceleration}\end{tabular} &
\begin{tabular}[c]{@{}l@{}}\rev{1. sNMAC failure bonus}\\ \rev{2. Miss-distance penalty}\\ \rev{3. Transition log likelihood}\end{tabular}
\\ \hline

\begin{tabular}[c]{@{}c@{}}\rev{Antonakis}\\ \rev{\cite{antonakis2025reinforcement}}\end{tabular} &
\begin{tabular}[c]{@{}l@{}}\rev{Aircraft handling-}\\ \rev{qualities testing}\end{tabular} &
\begin{tabular}[c]{@{}l@{}}\rev{Aircraft longitudinal-}\\ \rev{dynamics model}\end{tabular} &
\begin{tabular}[c]{@{}l@{}}\rev{Optimize test-control}\\ \rev{sequences}\end{tabular} &
\begin{tabular}[c]{@{}c@{}}\rev{Custom RL}\\ \rev{(BPTT)}\end{tabular} &
\begin{tabular}[c]{@{}l@{}}\rev{Aircraft states and}\\ \rev{propagated uncertainty}\end{tabular} &
\begin{tabular}[c]{@{}l@{}}\rev{High-dimensional}\\ \rev{control sequences}\end{tabular} &
\begin{tabular}[c]{@{}l@{}}\rev{Input/output costs and}\\ \rev{probabilistic constraint}\\ \rev{satisfaction or violation}\end{tabular}
\\ \hline

\begin{tabular}[c]{@{}c@{}}\rev{Laursen and}\\ \rev{Mengshoel}\\ \rev{\cite{laursen2025reinforcement}}\end{tabular} &
\begin{tabular}[c]{@{}l@{}}\rev{Autonomous maritime}\\ \rev{transportation}\end{tabular} &
\begin{tabular}[c]{@{}l@{}}\rev{Autonomous electric-}\\ \rev{ferry simulation}\end{tabular} &
\begin{tabular}[c]{@{}l@{}}\rev{Adversarial vessels}\end{tabular} &
\begin{tabular}[c]{@{}c@{}}\rev{MCTS-based}\\ \rev{AST}\end{tabular} &
\begin{tabular}[c]{@{}l@{}}\rev{Ferry and adversary-}\\ \rev{vessel states}\end{tabular} &
\begin{tabular}[c]{@{}l@{}}\rev{Rate-limited adversary}\\ \rev{vessel maneuvers}\end{tabular} &
\begin{tabular}[c]{@{}l@{}}\rev{AST failure objective;}\\ \rev{penalty for turning away}\\ \rev{from planned heading}\end{tabular}
\\ \hline

\begin{tabular}[c]{@{}c@{}}\rev{Delmas et al.}\\ \rev{\cite{delmas2019evaluation}}\end{tabular} &
\begin{tabular}[c]{@{}l@{}}\rev{Flight-control}\\ \rev{property falsification}\end{tabular} &
\begin{tabular}[c]{@{}l@{}}\rev{Longitudinal hybrid}\\ \rev{flight-control law}\end{tabular} &
\begin{tabular}[c]{@{}l@{}}\rev{Search for falsifying}\\ \rev{input sequences}\end{tabular} &
\rev{MCTS} &
\begin{tabular}[c]{@{}l@{}}\rev{Deterministic finite-}\\ \rev{horizon simulation state}\end{tabular} &
\begin{tabular}[c]{@{}l@{}}\rev{Next control input in}\\ \rev{the search horizon}\end{tabular} &
\begin{tabular}[c]{@{}l@{}}\rev{Property-robustness}\\ \rev{margin for falsification}\end{tabular}
\\ \hline
\end{tabular}

%% file: content/other_task.tex
\section{RL for Other Software Engineering Tasks}
\label{sec:other}

In addition to the SE tasks discussed in previous sections, RL has also been used to facilitate many other SE tasks. 
In this section, we focus on discussing the tasks for which we collected more than one paper.
For those tasks where there is only one relevant paper, we skip the discussion.

\subsection{Class Integration Test Ordering (5 Papers)}
RL has recently been explored for deciding class integration test order (CITO), a task aimed at arranging classes to minimize stubbing cost during integration testing~\cite{ding2023integration, li2024class, czibula2018effective, ding2023reinforcement, ding2025optimizing}.
Because CITO naturally forms a sequential decision problem where an agent incrementally selects the next class to integrate, RL provides an appropriate framework.

\textbf{\rev{RL algorithms.}}
Czibula et al.~\cite{czibula2018effective} are the first to apply Q-learning to this problem, showing that RL can effectively reduce overall stubbing complexity. 
Subsequent research further refines Q-learning–based solutions. For example, Ding et al.~\cite{ding2023integration, ding2023reinforcement} incorporate entropy-based complexity weighting and improved action-selection strategies.
\rev{Li et al.~\cite{li2024class} evaluate SARSA for CITO and report that its on-policy updates can use stubbing complexity as a cost signal.}
\rev{Ding et al.~\cite{ding2025optimizing} subsequently evaluate A2C to address the growth of the state and action spaces. These study-specific choices do not establish a general advantage of SARSA or A2C.}

\begin{figure}[t]
    \centering
    \includegraphics[width=0.8\linewidth]{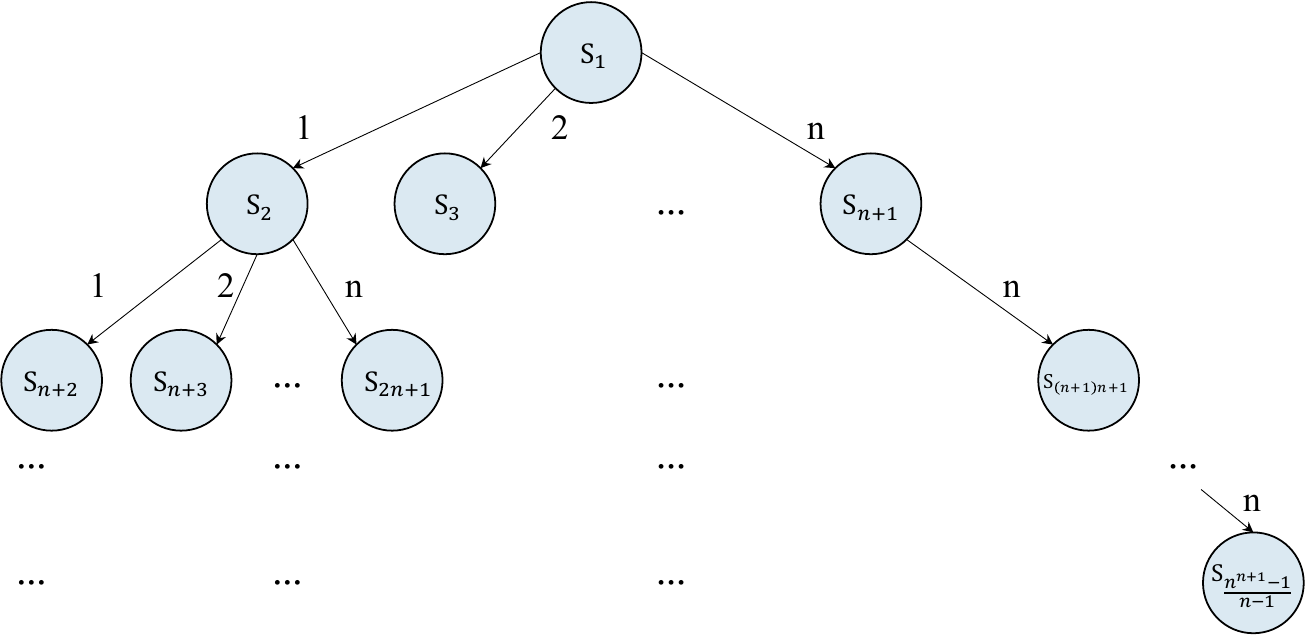}
    \caption{The environment of the CITO agent, with directed edges indicating state transitions~\cite{li2024class}}
    \label{fig:CITO}
\end{figure}

\textbf{Definitions of state and action space.}
CITO is typically modeled as a sequential decision process in which a state corresponds to a \textit{partially} constructed class order and an action selects the next class to integrate.
As shown in Fig.~\ref{fig:CITO}, with $n$ classes, each decision step offers $n$ possible choices.
When $n$ actions have been selected, the state space $\mathcal{S}$ is presented as a tree diagram, which stores a maximum of $\frac{n^{n+1}-1}{n-1}$ states.
The full action sequence forms a candidate CITO.

\textbf{Design of reward functions.}
Reward design in existing RL-based approaches primarily centers on stubbing complexity, encouraging the agent to choose classes that minimize the required stubs~\cite{czibula2018effective, ding2023integration}.
Li et al.~\cite{li2024class} further enrich the reward function by incorporating additional factors such as test return, cycle count, and dependency complexity under the current integration order.
Building on these, Ding et al.~\cite{ding2025optimizing} introduce a criticality-driven reward mechanism that integrates historical bug data, ensuring that the RL agent effectively prioritizes highly critical classes while minimizing stubbing costs.

\subsection{Content Personalization (4 Papers)}

Content personalization delivers content that aligns with individual user preferences and is essential in user-centric software systems~\cite{ferretti2016automatic,ferretti2014exploiting,silva2021dynamic,benramdane2024reinforcement}. 
Its main challenge is the dynamic nature of user interests and the diversity of available content, which demand adaptive rather than static decision-making.
RL addresses this challenge by enabling models to learn from real-time feedback and adjust their policies over time, with the overarching goal of \textit{maximizing long-term user satisfaction}.

\textbf{Definitions of state and action space.}
The state definitions differ slightly based on the platform.
For web scenarios, it captures webpage structure, textual content, and user interaction patterns~\cite{ferretti2016automatic,ferretti2014exploiting}. 
For mobile scenarios, it shifts toward layout-related information from home screens and mobile webpages, incorporating UI design factors and user experience considerations~\cite{silva2021dynamic}.
The actions in content personalization differ from traditional GUI exploration (\S\ref{sec:GUI}), focusing on dynamically adjusting UI parameters such as font size, zoom, and style to align with individual user preferences.

\textbf{Design of reward functions.}
Most studies rely on direct user feedback as the primary reward, assigning positive rewards when users accept recommended content and negative rewards when they reject it.
Ferretti et al.~\cite{ferretti2016automatic,ferretti2014exploiting} derive rewards by aligning webpage feature vectors with user ratings through a threshold-based comparison.
Silva et al.~\cite{silva2021dynamic} compute rewards from interaction efficiency metrics, such as selection time and click frequency.

\subsection{\rev{Verification (5 Papers)}}

\subsubsection{Formal Verification (\rev{2 Papers})}

Sanchez-Stern et al.~\cite{sanchez2025qedcartographer} proposed QEDCartographer, a tool designed for formal verification that focuses on the proof synthesis task.
It aims to automate the generation of proof scripts to overcome the limitations of existing tools, which rely on largely undirected search due to the lack of progress estimation.
In their MDP modeling, the state is represented as hyperstates, i.e., sets of individual obligations that capture the branching structure of a proof.
The action space consists of selecting a tactic to advance the proof.
To address the infinite action space, QEDCartographer restricts the agent to a set of promising actions provided by a supervised tactic predictor.
The reward is sparse, with positive feedback given only when a proof is completed (i.e., upon reaching ``Qed'').

Liu et al.~\cite{liu2022learning} focus on the formal verification of smart contracts, aiming to prove arithmetic safety by automatically learning contract invariants.
They adopt a policy-gradient–based approach, modeling invariant construction as an MDP in which the state is a pair $(P, \Phi)$ representing a Solidity program and its partial invariant, and the action expands a hole in the invariant using a grammar production (e.g., an operator, variable, or function).
The reward encourages actions that yield effective invariants by enforcing hard typing constraints (the inferred invariant must be valid) and maximizing the satisfaction of soft constraints, such as proving as many arithmetic-safety properties as possible.

\subsubsection{\rev{Program Verification (2 Papers)}}

Yu et al.~\cite{yu2023loop} tackle loop invariant inference in program verification, an undecidable problem where traditional methods suffer from inefficiency and severely limited search spaces.
Their key insight is that RL can exploit soft constraints like program syntactic features to learn a heuristic pruning policy that narrows the massive hypothesis space of invariants to a sub-template manageable by SMT solvers.
Specifically, they adopt the A2C algorithm.
In MDP modeling, actions progressively prune a generic invariant template  (e.g., selecting predicates, logical connectives, functions, or constants), transforming it into a sub-template. 
The state can be inferred to encode the current template structure, program's source code features, the verification conditions, and the counterexamples returned by the SMT solver.
To address the sparse reward problem, they introduce a two-dimensional reward mechanism.
The first dimension provides a standard binary signal indicating whether the inferred invariant succeeds or fails.
The second dimension, which is the key innovation, is based on a case-by-case analysis of all kinds of results from the SMT solver and provides instructions for the next search direction.

\rev{Si et al.~\cite{si2018learning} formulate loop-invariant inference as multi-step decision making over program representations. Their Code2Inv model uses policy-gradient learning and receives a sparse terminal reward from an automated theorem prover after proposing a complete invariant.}

\subsubsection{Relational Verification (1 Paper)}

Chen et al.~\cite{chen2019relational} propose an RL-based approach for relational verification, a task aimed at proving mathematical relationships (such as equivalence) between two programs. 
The study addresses the challenge where traditional tools require significant manual effort to provide relational invariants. 
In their MDP modeling, the state is defined as the current verification goal, which includes the programs and their associated verification conditions. 
The action space consists of applying various proof rules, such as unrolling a loop or calling a procedure, to simplify or decompose the goal. 
The reward is tied to the verification outcome, where a positive signal is granted upon a successful proof. 
They utilize policy gradient algorithms to enable the agent to learn effective proof strategies, automatically searching for the optimal sequence of rule applications to complete complex formal proofs without human-provided invariants.

\subsection{\rev{Program Synthesis (8 Papers)}}

Yang et al.~\cite{yang2023deep} address program synthesis by improving decision tree learning within the Syntax-Guided Synthesis (SyGuS) framework.
Traditional methods use a greedy strategy, optimizing immediate gains, which often leads to sub-optimal solutions due to local optima and uncertainties in sample labels and attributes. 
\rev{They model decision-tree construction as an MDP and use DQN to optimize long-term expected return rather than selecting predicates solely by immediate gain.}
In MDP modeling, the state is the current set of unresolved examples (or a partition thereof) represented by the decision tree node under consideration. 
\rev{An action selects a candidate predicate for splitting the unresolved examples. This formulation seeks to avoid some locally greedy decisions; it does not guarantee global optimality.}
The reward evaluates the global expected return of the chosen action, incorporating an attribute gain coefficient to measure the predicate's classification capability and address uncertainties inherent in program synthesis.

Hu et al.~\cite{hu2022accelerating} propose an RL-based method to accelerate Clock Constraint Specification Language (CCSL) specification synthesis.
For complex CCSL specifications with multiple holes, prior methods incur substantial time and resource overhead.
To reduce this cost, the authors employ RL and deduction techniques to prune unproductive search spaces during enumeration, and further enhance Q-learning with curiosity-driven exploration and a deductive reasoning mechanism.
In their MDP formulation, the state is a list representing the current partial CCSL specification, indicating which holes are filled or unfilled, and the action assigns a specific value (e.g., a clock or operator) to a selected hole.
The reward measures the quality (tightness) of the synthesized specification: valid constructions receive positive rewards, while invalid ones incur penalties.

Wu et al.~\cite{wu2019reinam} introduced REINAM, an RL-based approach for Input-Grammar Inference. 
REINAM first generates an initial Probabilistic Context-Free Grammar (PCFG) based on seed inputs produced by symbolic execution, and then uses RL, specifically policy gradient methods, to refine the PCFG. 
In MDP modeling, the state is the current partial input derivation (i.e., the current sequence of terminals and non-terminals), and the action is the selection of a grammar production rule to construct the input. 
The reward is 1 if the program accepts the generated complete input and 0 otherwise.

\rev{Besides, Chen et al.~\cite{chen2018towards} and Bunel et al.~\cite{bunel2018leveraging} use policy-gradient learning to synthesize programs from input--output examples while incorporating execution or grammar constraints. CodeRL~\cite{le2022coderl} uses an actor--critic formulation with unit-test feedback, Parsert and Polgreen~\cite{parsert2024reinforcement} guide SyGuS search with learned policy and value functions in MCTS, and B-Coder~\cite{yu2024bcoder} applies value-based RL to optimize functional correctness. Together, the eight studies cover policy-gradient, actor--critic, Q-learning and DQN variants, and MCTS-based synthesis.}

\subsection{\rev{Code Summarization} (3 Papers)}

Code summarization aims to produce high-level natural language descriptions of a code snippet, benefiting software maintenance, code categorization, and code retrieval.
The standard maximum-likelihood-based encoder–decoder framework, however, suffers from exposure bias, motivating the introduction of RL to improve the decoding process.

\textbf{\rev{RL algorithms.}}
Across the three collected papers, A2C is used as the RL algorithm. 
This choice is motivated by the observation that policy-based methods often suffer from high variance whereas value-based methods may suffer from bias, and A2C provides a balanced compromise between the two.

\textbf{Definitions of state and action space.}
Across the three collected papers, the definition of state and action follows the same formulation.
The state $s_t$ at time $t$ consists of the code snippet $x$ and the sequence of generated words $(y_0, y_1, \ldots, y_t)$~\cite{wan2018improving,wang2020reinforcement}, or $(y_{1 \dots t-1})$ ~\cite{yao2019coacor}.
The action space is defined as the vocabulary $\mathcal{Y}$ from which the words are drawn, i.e., $y_t\in\mathcal{Y}$. 
Correspondingly, the state transition function is defined as $s_{t+1} = \{s_t,y_t\}$, where the action (i.e., chosen word) $y_t$ becomes a part of the subsequent state $s_{t+1}$.

\textbf{Design of reward functions.}
The goal across these methods is to maximize the quality of the generated summary $\hat{y}$ relative to the ground-truth $y$.
In both studies~\cite{wan2018improving,wang2020reinforcement}, the reward is based on the BLEU score, a common metric for measuring text similarity.
A terminal reward is given only when the episode ends, either by reaching the maximum length $T$ or by producing an end-of-sequence token, and is defined as the BLEU score between the $\hat{y}$ and $y$.
In contrast, Yao et al.~\cite{yao2019coacor} replace BLEU with a task-oriented reward, aiming to generate annotations that improve code retrieval performance. 
They use the mean reciprocal rank as the reward signal, assigning the reciprocal rank of the original code when the generated annotation is used as a query in a pretrained retrieval system. 
This shifts the optimization target from textual similarity to retrieval utility.

\subsection{Program Repair (\rev{2 Papers})}

In heuristic-based automated program repair (APR), program variants are generated by applying mutation operators. 
Hanna et al.~\cite{hanna2025reinforcement} treat the mutation selection process as a Multi-Armed Bandit (MAB) problem, where each "arm" represents a distinct mutation operator. 
To guide the RL agent, they utilize two types of rewards: raw fitness, which is based on the absolute number of passing test cases, and relative fitness, which is calculated relative to the fitness of the parent variant to reward operators that specifically improve the code's performance compared to its predecessor.

Guo et al.~\cite{guo2024smart} propose RLRep, an RL-based repair recommendation approach for smart contracts.
Unlike heuristic-based APR, \textit{RLRep} does not directly generate patches but formulates repair recommendation as a sequential decision-making problem, where an RL agent learns to suggest repair action sequences without direct supervision, alleviating the issue of \textit{missing labeled data}.
The method adopts a \rev{policy-gradient} algorithm integrated within an encoder-decoder model framework, which guides the generation of an optimal repair action sequence.
The state integrates the vulnerable code line with its surrounding context and the AST sequence of the vulnerable function, while the action corresponds to a sequence of predefined rule-based repair operations.
To effectively guide the agent's learning, the reward function is designed based on several metrics, including successful compilation, vulnerability detection results, code similarity, and code entropy, thereby ensuring that the smart contract repair recommendation is optimized across multiple quality dimensions.

\subsection{Code Completion (\rev{2 Papers})}

Li et al.~\cite{li2024ircoco} propose IRCoCo, a framework for \textbf{line-level} code completion that aims to predict the subsequent code snippets given the incomplete code context. 
In their method, the state is defined as the current code state consisting of the context and the already generated tokens, while the action involves selecting a token from the vocabulary. 
To address exposure bias, IRCoCo utilizes a quality evaluator as a critic to provide immediate rewards based on the expected quality improvement measured by Edit Similarity (Edit-Sim) or BLEU score, thereby guiding the actor to generate more accurate code completions.

On the other hand, Wang et al.~\cite{wang2025rlcoder} developed RLCoder to address \textbf{repository-level} code completion by employing a retrieval-augmented generation strategy to fetch useful cross-file context from the entire repository. 
Within its RL framework, the state is represented by the query (the unfinished code) and a pool of candidate code snippets, and the action is performed by the RLRetriever (an agent learned to retrieve relevant code) by selecting a candidate code snippet or issuing a stop signal to avoid irrelevant noise. 
The RLRetriever is trained using a weighted perplexity reward, where a positive reward is assigned if the retrieved content significantly reduces the perplexity of the target code as measured by an evaluator.

%% file: content/conclusion.tex
\section{Discussion and Future work}
\label{sec:discussion}

\subsection{\rev{Understanding the Testing-Dominated RL4SE Landscape}}

\rev{
Our overview reveals a pronounced concentration of RL4SE research on software testing: the four most common testing-related tasks account for \textbf{105 of the 146 surveyed studies}.
This concentration may be partly explained by three factors.
First, testing often requires an iterative search for failure-inducing inputs in a vast input space, making it a \textbf{sequential decision-making} problem well suited to RL.
Second, testing tasks often produce explicit outcomes, such as coverage gains, detected failures, and crashes, that can be directly encoded as \textbf{reward signals} for training RL agents.
Third, early studies established \textbf{RL modeling frameworks} for tasks such as GUI testing and test case prioritization.
These frameworks provide a basis for subsequent studies to explore more advanced RL algorithms, refine reward functions, and design state representations.}

\rev{
This concentration points to research opportunities beyond software testing.
Future studies can investigate which tasks in requirements, development, and maintenance involve sequential decision-making and may therefore benefit from RL.
For such tasks, a central research challenge is to develop task-specific RL formulations by defining appropriate states, actions, and rewards.
}

\subsection{\rev{Complementing Task-Oriented Analysis with Application Contexts}}

\rev{This survey uses the primary SE task as its organizing unit because the type of software under test does not by itself determine the activity performed by RL. For example, studies conducted in game or virtual-reality environments span sequence-based test generation, game design, and test-oracle support. Treating the application as context therefore avoids grouping studies that use RL for different SE purposes.}

\rev{Application context can nevertheless provide a complementary perspective for future research. Cross-task analyses within a context such as games could examine shared challenges including partial observability, visual or multimodal state representations, continuous interaction, the need for effective gameplay before testing objectives can be reached, and the balance between progression and testing rewards. Such analyses could also evaluate whether techniques, benchmarks, and oracles transfer across systems in the same application domain, while retaining the primary SE task as the basis for task-level comparison.}

\subsection{\rev{The Integration of RL and LLMs}}

\subsubsection{\rev{LLMs for Enhancing RL-Based SE Solutions}}

\rev{As LLMs continue to demonstrate strong capabilities in semantic understanding and reasoning, recent studies have explored their integration into RL systems to improve learning and decision making~\cite{du2023guiding, brohan2023can, ma2024eureka}.
As summarized by Cao et al.~\cite{cao2024survey}, existing studies mainly leverage LLMs in four functional roles within the RL framework: information processor, reward designer, decision-maker, and generator.
For example, in reward design, LLMs can leverage their pre-trained common-sense knowledge and reasoning abilities to directly provide reward values based on task objectives and environment observations, or construct rewards by scoring the alignment between language-based instructions and visual observations. 
In addition, they can exploit their code generation capabilities to generate executable reward-function code and iteratively refine it based on evaluation results.
Similarly, for decision making, LLMs can either generate actions within offline RL formulations that treat decision making as a sequence modeling problem, or guide RL agents by providing action candidates or expert actions to improve exploration and sample efficiency.
}

\rev{However, the studies synthesized by Cao et al. mainly investigate LLM-enhanced RL in general-purpose application settings, such as robotic control and embodied decision making, rather than examining the specific characteristics of SE tasks.
Translating these integration patterns into RL-based SE solutions raises several research questions.
First, how can LLMs provide semantically informed rewards based on requirements, bug reports, API documentation, or other SE artifacts to complement conventional structural signals such as code coverage?
Second, how can historical execution traces, testing logs, and failure records be transformed into reliable offline RL datasets, particularly when these artifacts contain sparse feedback, noise, or behavioral distributions that differ from the target environment?
Third, how can LLM-generated action candidates or prior knowledge reduce the number of interactions required to train RL agents, while avoiding unreliable guidance, restricted exploration, and excessive inference costs?
Addressing these questions could improve the semantic awareness, data utilization, and sample efficiency of future RL-based SE solutions.}

\subsubsection{\rev{RL as an Optimization Mechanism for LLMs}}

\rev{As we scope this survey to studies in which RL serves as the primary mechanism for solving a software engineering task, we do not include studies that primarily employ RL to align or optimize LLMs. 
Nevertheless, research on RL for LLM optimization has attracted increasing attention. 
For example, InstructGPT~\cite{ouyang2022training} uses RL from human feedback to fine-tune GPT-3 to follow a broad class of written instructions and align its behavior with user intent.
More recently, DeepSeek-R1~\cite{guo2025deepseek} demonstrated that RL can incentivize reasoning capabilities in LLMs, including self-reflection, verification, and dynamic strategy adaptation.}

\rev{RL for LLM optimization represents a distinct research scope from the task-oriented RL4SE literature covered in this survey. 
Zhang et al.~\cite{zhang2025landscape} recently surveyed this emerging area, characterizing agentic RL as a shift from conventional single-step LLM optimization to autonomous LLM agents that make temporally extended decisions in complex and dynamic environments.
}

\subsection{\rev{Replicability and Generalizability of RL for Specific SE Tasks}}
\rev{Replicability also depends on the accessibility of the experimental context, particularly in industrial evaluations.
For example, Hawkeye was evaluated on ByteDance's commercial application Feishu to assess its practicality on a large-scale, complex application, while code instrumentation and APK construction were conducted by the application development team~\cite{peng2024hawkeye}.
This industrial evaluation strengthens the practical relevance of the study.
At the same time, reproducing it exactly would require access to the same application versions, code changes, and developer-side instrumentation and build procedures, which may not be available to researchers outside the original organization.
This represents an inherent trade-off between evaluating techniques in realistic industrial settings and enabling fully independent replication, rather than a methodological shortcoming of the individual study.
}

\rev{More broadly, when organization-specific systems or procedures are required, the body of evidence that can be independently re-examined may become weighted toward studies using open and accessible artifacts.
Results obtained in an individual industrial context may also reflect characteristics of that system or environment, so their transferability to other systems should be assessed cautiously.
These concerns are compounded by the use of small-scale benchmarks, narrow task settings, and comparisons against limited baselines in many surveyed studies.
Small-scale and narrowly scoped evaluations limit the extent to which the reported findings can be generalized across systems and application settings, while comparisons against limited baselines make it difficult to determine whether the observed improvements persist against stronger alternatives.
}

\rev{Future research should therefore establish open, task-specific benchmarks that provide reusable target systems, datasets, and simulators, together with standardized evaluation protocols and representative baselines.
Such a foundation would support independent replication and fair comparison, enabling researchers to determine which combinations of RL algorithms and state, action, and reward designs are most appropriate for each SE task and under which conditions they provide meaningful advantages.
}

\section{Threats to Validity}
\label{sec:threats-to-validity}

\subsection{\rev{Study Identification and Selection}}

\rev{
Our venue and keyword selection may affect the completeness of the paper collection.
Our primary venue-based search focused mainly on SE-related venues and did not directly cover general AI/ML venues, where relevant studies may be framed around specific application tasks rather than broad SE terminology.
}

\rev{
To mitigate this risk, we used bidirectional snowballing to extend the search beyond the selected venues.
We also introduced Stage~III, which searched the main conference tracks of NeurIPS, ICLR, AAAI, IJCAI, and ICML from January 2006 through 30 June 2025 using the RL keyword family employed in the Query branch and the SE-task vocabulary consolidated from the studies included through the Query and Snowballing branches.
The search produced 44 new candidates for independent screening by two experts and third-expert adjudication where needed, resulting in six additional studies.
}

\rev{
Nevertheless, manual citation tracing may still miss individual studies, and Stage~III remains bounded by its selected venues and terminology.
Consequently, the final paper collection may still omit individual RL4SE studies published outside the selected venues or described using terminology not covered by our search process.
}

\subsection{\rev{Reliability of Task Classification}}

\rev{
Classifying the surveyed studies by SE task involves interpretive judgment because a paper's stated application goal may differ from the activity for which RL is primarily used.
We mitigated this risk by defining each task according to the activity directly controlled or optimized by RL, having two authors independently describe the tasks, consolidating semantically equivalent labels through discussion, and involving a third author when conflicts remained.
Because the initial stage used open-ended task descriptions rather than a predefined categorical codebook, the exact-match count for the initial labels should not be interpreted as a categorical agreement statistic.
Nevertheless, consensus does not eliminate the subjectivity of the resulting labels, and the reported task distribution and task-based synthesis should be interpreted with this limitation in mind.
}

\subsection{\rev{Subjectivity in Framework Construction}}

\rev{
The task-based RL frameworks presented in this survey are analytical syntheses rather than structures reported uniformly by the primary studies.
We constructed each framework by comparing the extracted modeling elements across all included papers for the corresponding task and identifying their common workflow.
When an important modeling element or interaction pattern could not be represented, the framework was extended; design alternatives that could not be meaningfully unified were retained in the corresponding classifications and discussion.
The author team then checked the resulting framework against all included papers for that task.
Nevertheless, decisions about which heterogeneous concepts to merge, separate, or omit necessarily involve author judgment.
Even with these checks, the resulting frameworks should be understood as organizing abstractions that support comparison across studies, rather than as the only possible or definitive formulations of the corresponding tasks.
}

\subsection{\rev{Reliability of Data Extraction and Coding}}

\rev{
Extracting and coding RL design choices may introduce errors or subjective judgments because primary studies vary in terminology and in the level of detail used to describe their states, actions, and rewards.
In particular, semantically similar design choices may be described at different levels of granularity, while distinct choices may use overlapping terms, making their mapping to the synthesized design categories nontrivial.
We used a standardized extraction schema with separate fields for states, actions, rewards, and related design elements to improve consistency.
Every final extracted value and label was checked and determined by an author, and uncertainties were discussed within the author team.
Residual misclassification or omission may consequently affect individual entries and aggregate observations in the corresponding tables and analyses.
}

\section{Conclusion}
\label{sec:conclusion}

RL is a powerful paradigm for addressing a wide range of challenges in SE.
By leveraging its sequential decision-making capability, RL naturally fits many SE problems that require long-term optimization and interaction-driven learning.
In this SLR, we systematically analyzed research on RL4SE published between 2006 and June 2025, providing a comprehensive overview of how RL techniques have been adopted across the software development lifecycle.
From an algorithmic perspective, most existing studies rely on single-agent RL formulations, while some recent work explores multi-agent collaboration, indicating an important opportunity for future research.
Moreover, value-based methods are more prevalent than policy-based ones, with Q-learning and DQN being the most widely adopted approaches.
We further conduct a fine-grained methodological analysis of commonly studied subtasks, systematically summarizing how RL is instantiated to address specific SE problems. 
Our analysis shows that quality assurance tasks dominate existing studies, highlighting RL’s particular suitability for testing scenarios.
This analysis emphasizes modeling choices and design patterns, enabling readers to quickly understand how RL can be adapted to different SE contexts.
Beyond methodological observations, we identify several key challenges shared across prevalent RL4SE subtasks.
By summarizing common RL4SE subtasks and their modeling practices, this SLR provides a practical guide that helps researchers quickly get started and supports the reuse, comparison, and extension of existing methods.